\documentclass[a4paper,fleqn]{cas-sc}

\usepackage[numbers]{natbib}
\usepackage{subcaption}
\usepackage{amsmath,array,graphicx}
\usepackage{placeins}
\usepackage{lineno}

\def\tsc#1{\csdef{#1}{\textsc{\lowercase{#1}}\xspace}}
\tsc{WGM}
\tsc{QE}
\tsc{EP}
\tsc{PMS}
\tsc{BEC}
\tsc{DE}

\begin{document}
\onecolumn
\let\WriteBookmarks\relax
\def\floatpagepagefraction{1}
\def\textpagefraction{.001}

\shorttitle{HetWECs}

\shortauthors{O Vitale et~al.}

\title [mode = title]{HetWECs: Experimental Heterogeneous Wave Energy Converter Arrays}                      

%
\author[1]{O. Vitale}[type=editor,
                        orcid=0000-0003-3358-4340]

\cormark[1]

\ead{ov35@cornell.edu}

\ead[url]{https://ovitale35.wordpress.com/}

\credit{Conceptualization of this study, Methodology, Hardware, Software, Data collection, Data analysis}

\affiliation[1]{organization={Cornell University Sibley School of Mechanical and Aerospace Engineering},
    city={Ithaca},
    state={NY}
    }

\author[1]{Alaa Ahmed}

\credit{Assisted in conducting experimental campaign, Post-proccessed data}
    
\author[2]{Pedro Lomonaco}

\credit{Assisting in developing experimental test plan, Data collection}

\affiliation[3]{organization={Oregon State University},
    city={Corvallis},
    state={OR}
    }

\author[3]
{Maha N. Haji}
\ead{mhaji@umich.edu}

\affiliation[4]{organization={University of Michigan Department of Mechanical Engineering},
    city={Ann Arbor},
    state={MI}}

\cortext[cor1]{Corresponding author}

\begin{abstract}
Wave energy converter arrays are necessary to provide grid-scale power production. However, array hydrodynamic interactions are commonly ignored and rarely experimentally investigated, leaving a gap in numerical multi-body model validation. Additionally, no previous work has evaluated a multi-architecture (heterogeneous) array to quantify the potential power extraction symbioses and increase in array response bandwidth. This study provides a rigorous experimental dataset for system identification of a heterogeneous wave energy converter array consisting of both heaving point absorbers and oscillating surge wave energy converters. Heterogeneous array interactions increased the point absorber heave response by up to 30\% compared to their homogeneous counterparts while the oscillating surge device response remained relatively unchanged. Additionally, the heterogeneous array interactions smoothed the point absorber heave response, providing consistent dynamic responses across a range of regular wave frequencies. Traditional theoretical estimations of viscous damping for oscillating surge devices produce a trend line slope opposite of the observed viscous damping, pointing to a need for improved linearization of this term. The boundary element method solver over-predicts excitation force and does a poor job predicting the off-diagonals of the radiation force interaction matrix. Superimposing the empirical isolated radiated, diffracted, and incident wave fields over-predicts wave elevation between 2 and 25\%, and the boundary element method solver produced 10-15\% error in wave elevation prediction nearest to the array. Overall, heterogeneous arrays show complimentary response and power extraction trends, suggesting they may enable developers to broaden the bandwidth of wave energy converter arrays.
\end{abstract}


\begin{highlights}
\item First experimental dataset of architecturally heterogeneous WEC arrays
\item Hydrodynamic interactions quantified for mixed WEC architecture arrays
\item Experimental validation of BEM predictions in heterogeneous arrays
\item PAWEC performance enhanced by heterogeneous array configuration
\item Radiation interaction matrix errors identified in BEM modeling
\end{highlights}

\begin{keywords}
heterogeneous arrays \sep experimental WEC arrays \sep BEM validation \sep open-source WEC array data
\end{keywords}

\maketitle

\section{Introduction}
Ocean wave energy conversion is an up-and-coming technology, with dozens of potential architectures to extract wave power, such as heaving point absorbers \cite{Fard-2025-}, oscillating surge devices \cite{Mi-2024-22547}, swing-wing devices \cite{Liu-2025-}, and over-topping devices \cite{pr12091940}. However, each potential architecture is typically only effective for a narrow band of sea states, limiting its global applicability. Additionally, wave energy converters (WECs) are frequently designed in isolation, though for many applications, an array of WECs is necessary. 

When placed in an array, WECs hydrodynamically interact, altering their individual responses \cite{BABARIT201368}. If strategically designed, these interactions can amplify device motion and increase overall farm production. Several studies have investigated this amplification potential through array controls \cite{ERMAKOV2025122637}, machine learning approaches \cite{SARKAR2016504}, array layout optimization \cite{en10091262}, and device geometry \cite{ABDULKADIR2023113818}. However, the benefit of array power production enhancement from hydrodynamic interactions is still somewhat uncertain. \citet{ZHONG2022110863} investigated two-, three-, and four-body arrays of heaving point absorber WECs (PAWECs), which oscillate vertically in heave with the wave motion. They found that linear potential flow models over-predict device motion, violating physical constraints. To address this, the authors implemented a model predictive control scheme and concluded that PAWEC interactions were destructive to power production in irregular waves. However, \citet{RENZI201331} analyzed a linear array of three oscillating surge WECs (OSWECs), which rotate about a hinge and extract power from the surge motion of waves, and found that "trapping" array modes due to hydrodynamic interactions can maximize power-capture efficiency. Further, \citet{SHARP2018148} optimized the layout of five-body PAWEC array with separation distance constraints and found that configurations which maximized hydrodynamic interactions increased farm power capture relative to the same number of isolated WEC devices. 

\citet{GOTEMAN2017142} introduced the concept of single-architecture heterogeneous array design, combining PAWECs with and without moonpools in one array. They found that power absorption and power-to-mass ratios can be improved by altering outer radius, inner radius, draft, and mass of each device in the array. \citet{LYU2019106543} performed a joint dimension and layout optimization of three-, five-, and seven-body PAWEC arrays under both optimal and derivative control. Their framework allowed each device to have a different diameter, representing a single-architecture heterogeneous array design. The optimized arrays increased power production by 8.87\%-39.21\%, depending on control scheme. However, these approaches require slight geometric variations of the same architecture for every device, which is impractical from a mass-manufacturing standpoint.

However, the single-architecture heterogeneous array approach has continued to be studied. \citet{ERMAKOV2025122637} employed control co-design and ocean site optimization for three-, four-, and five-body PAWEC arrays, presenting optimal designs for the Irish and Portuguese coasts. \citet{ABDULKADIR2023113818} optimized PAWEC arrays where each device is allowed different drafts and radii, resulting is single-architecture heterogeneous designs where PAWEC devices are still extremely dimensionally similar with only small deviations. 

In 2025, \citet{vaibhav} presented an investigation on multi-architecture heterogeneous array designs in a numerical optimization framework. In addition to our present study, this represents some of the first work on multi-architecture arrays, showing promise in complimentary power extraction capabilities. However, all of the aforementioned array studies have been conducted numerically, without an experimental validation of the heterogeneous concept. 

All of these studies used linear potential flow theory to model hydrodynamic interactions within WEC arrays, as such solvers balance computational efficiency with moderate accuracy \cite{folleybabs}. However, linear potential flow neglects nonlinear effects, particularly viscous drag, which can influence device hydrodynamic performance. \citet{NADER2017109} experimentally investigated PAWEC arrays operating either entirely in heave or surge. While multiple configurations were tested, device interactions were quantified only for the two-body case. The study also reported performance metrics and proposed a model validation methodology, though validation results were not reported. \citet{su9010115} studied a five-body PAWEC array with devices pitching about the horizontal axis and compared their results to the BEM solver DTOcean. The solver showed errors of 5.93-23.30\% in both the radiation and diffraction problems, with larger error for devices in the first row of the array. \citet{OKUSHEMIYA2026104921} developed a multi-fidelity hydrodynamic model for a single PAWEC that combines a boundary element method (BEM) solver, capturing wave scattering (diffraction) and oscillatory radiation, with additional nonlinear parameters. Comparison with field deployment data showed good overall agreement, though nonlinearities in the physical PTO were a major source of model discrepancy.

Some experimental datasets have sought to provide detailed empirical data for model comparison and validation. \citet{FAEDO2023699} developed the SWELL experimental dataset for heaving, bridge-integrated PAWECs. Though SWELL provides a professionally executed and well-documented dataset, the tests required to quantify the radiation force interaction matrix were not conducted, limiting the applicability of the dataset for investigating array model shortcomings. The WECfarm project \cite{VERVAET2024118399} conducted the required radiation tests to quantify the interaction matrix between two heaving point absorbers. Though this is a step towards rigorous model comparison, it is limited to only two devices, both of which are PAWECs. WEC array experiments are becoming more common and increasing in their applicability; however, the marine energy sector still lacks high-quality, \textit{open-source} experimental WEC array datasets to fully assess model limitations \cite{veravet2022}.

Most WEC array studies, including those discussed above, focus exclusively on PAWECs. While PAWECs are widely studied due to their simple geometry and modeling framework, their natural frequency is typically higher than dominant offshore wave frequencies \cite{falnesPAS}. Consequently, maximizing power absorption often requires reactive control, which involves large bidirectional power flows and high actuator forces, increasing system complexity and limiting practical feasibility. Other architectures, such as OSWECs, typically exhibit slower natural frequencies that better align with dominant ocean wave frequencies, as demonstrated by the adjustable OSWEC of \citet{CAI2022112128} and the panel-type OSWEC of \citet{nrelOSWEC}. This alignment may reduce the reactive control required for optimal power extraction. Despite these differing dynamic characteristics, most array studies consider only a single device architecture, providing limited insight into how WECs operating in different motion modes, such as heave-dominated PAWECs and surge-dominated OSWECs, may interact within the same array.

Heterogeneous WEC arrays composed of multiple device architectures have received very limited attention in the literature, and experimental investigations of such systems are particularly scarce. As a result, the hydrodynamic behavior of mixed-architecture arrays and the ability of numerical models to predict their interactions remain largely unknown.

To address this gap, this study investigates a heterogeneous WEC array composed of both PAWEC and OSWECs. By combining devices with distinct natural frequencies and dynamic responses, the heterogeneous array concept aims to broaden the spectral bandwidth of energy capture while leveraging hydrodynamic interactions between devices. In addition to exploring the performance of this mixed-architecture farm, the study also evaluates the ability of linear potential flow models to predict the hydrodynamic interactions of multi-architecture heterogeneous arrays. 

The primary contributions of this work are:
\begin{enumerate}
    \item Experimental investigation of a heterogeneous WEC array combining PAWEC and OSWEC architectures to broaden the spectral bandwidth of energy capture.
    \item Hydrodynamic system identification of excitation forces, radiation interaction terms, and device response within a multi-architecture WEC array.
    \item Experimental validation of linear potential-flow BEM predictions for heterogeneous WEC arrays.
    \item Open-source publication of the complete experimental dataset and post-processing scripts to support future validation of WEC array models.
\end{enumerate}

To experimentally test the multi-architecture hypothesis, a four-body WEC array consisting of two PAWECs and two OSWECs was designed, constructed, and deployed in the O.H. Hinsdale Directional Wave Basin at Oregon State University. For comparison, homogeneous array configurations composed of a single architecture were also tested. The devices were built at a 1:50 Froude scale, and experiments were conducted in a deep water, non-breaking wave regime consistent with Airy wave theory. The resulting dataset was used to evaluate hydrodynamic interactions between devices and to assess the predictive capability of a BEM model. To our knowledge, this represents one of the first experimental investigations of heterogeneous WEC arrays combining PAWEC and OSWEC architectures.

The remainder of this paper is organized as follows. Section \ref{methods_section} describes the numerical BEM modeling approach and array optimization methodology. Section \ref{expcampaign} presents the experimental setup and wave basin testing procedures. Section \ref{results_section} compares experimental results with numerical predictions. Section \ref{discussion_section} discusses discrepancies and modeling limitations. Finally, Section \ref{conclusions} summarizes the main conclusions and implications for heterogeneous WEC farm design.

\section{Methods}\label{methods_section}

\subsection{WEC device design}
Two WEC architectures were developed for this study: a heaving PAWEC and an OSWEC. The initial full-scale device geometries were based on the Reference Model 3 heaving PAWEC developed by Sandia National Labs and the National Lab of the Rockies \cite{refmodeproject} and the example WEC-Sim OSWEC developed by Sandia National Labs \cite{WECSIMtutorial}. These architectures were selected because they extract energy from different wave-induced motions, enabling investigation of hydrodynamic interactions between devices operating in distinct dynamic modes. 

\begin{figure}
    \begin{subfigure}[b]{0.45\textwidth}
    \centering{\includegraphics[width=\linewidth]{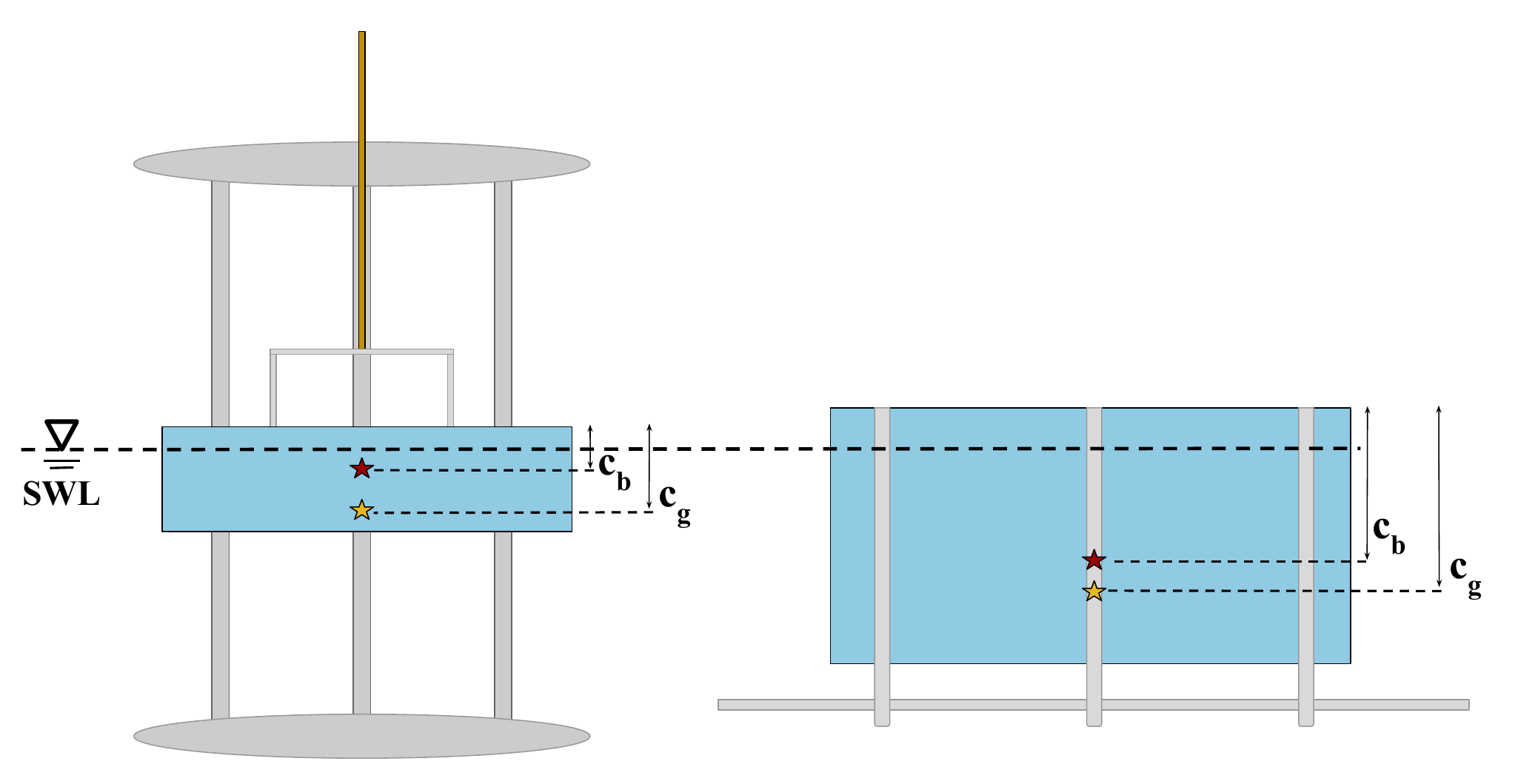}
    }
    \subcaption{\label{fig:wecarchitectures}}
    \end{subfigure}
    \hfill
    \begin{subfigure}[b]{0.45\textwidth}
    \centering{\includegraphics[width=\linewidth]{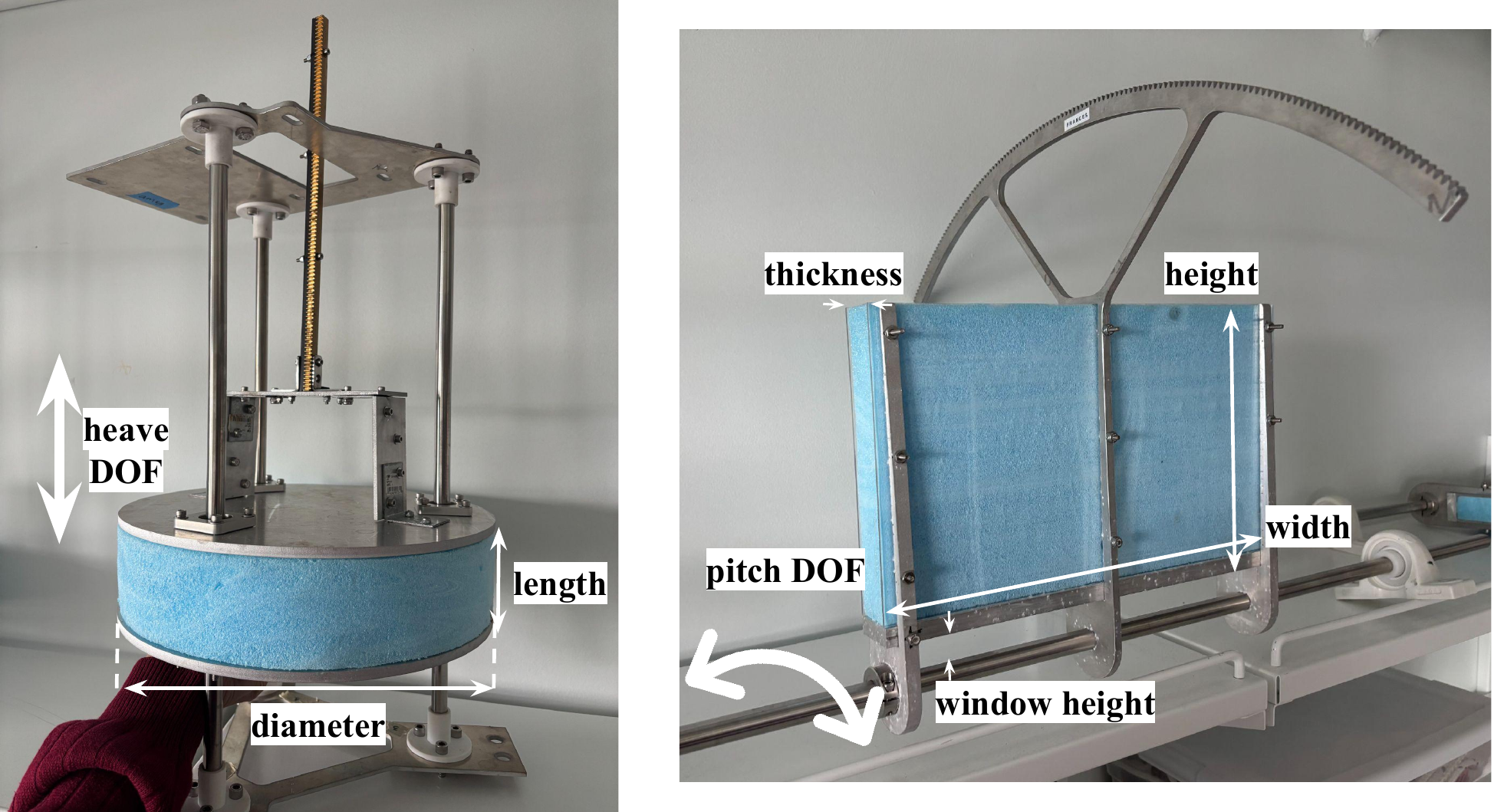}}
    \subcaption{\label{dofsofwecs}}
    \end{subfigure}
    \caption{(a) Heaving PA (left) and OSWEC (right) with respect to the still water line (SWL). Centers of gravity and buoyancy are denoted for each device. (b) shows other relevant dimensions and the degree of freedom (DOF) in which the devices oscillate.}
\end{figure}

The final device geometries are shown in Fig.~\ref{fig:wecarchitectures}. The locations of the centers of gravity ($c_g$) and buoyancy ($c_b$) are indicated for each device. Key physical parameters used in the hydrodynamic modeling are summarized in Table~\ref{tab:wecparams}. The natural periods provided were determined experimentally with the power take-off (PTO) disengaged. Both devices employ a rack-and-pinion PTO mechanism. The PAWEC uses a linear rack to convert vertical motion into rotational shaft motion, while the OSWEC employs curved rack to accommodate its rotational degree of freedom. The PTO system is driven by a brushless DC motor operating in generator mode. Additional details on the prototype design can be found in Appendix \ref{wecdesignsupp}.

\begin{table*}
\caption[Table]{Physical parameters needed for modeling of the two WEC architectures. The experimental water depth was 1.37~m.}\label{tab:wecparams}
\centering{%
\begin{tabular}{llllrrrrr}
\toprule
Device & Mass [kg] & Height [m] & Width [m] & Draft [m] & Thickness [m] & $c_g$ [m] & $c_b$ [m] & Natural Period [s]\\
\midrule
PA & 3.462 & 0.0889 & 0.2921 & 0.0667 & - & 0.0647 & 0.0258 & 0.72 \\
OSWEC & 1.625 & 0.216 & 0.36 & 0.184 & 0.0381 & 0.1338 & 0.1223 & 3.03 \\
\bottomrule
\end{tabular}
}
\end{table*}

\subsection{Numerical hydrodynamic model}\label{bemsection}

Hydrodynamic interactions between the WEC devices were modeled using the open-source BEM solver Capytaine \cite{ancellin_capytaine_2019}. The PAWEC and OSWEC geometries were discretized into surface meshes (shown in the Appendix \ref{device_meshes} in Fig.~\ref{meshes}), which were used to compute frequency-domain hydrodynamic coefficients.

Capytaine is based on linear potential flow theory and assumes inviscid, incompressible, and irrotational flow. Under these assumptions, wave-body interactions are governed by Laplace's equation with linearized free-surface boundary conditions. The method is valid when wave amplitudes and device motions remain small relative to characteristic device dimensions, and when wavelengths are large compared to the body geometry. 

The device dynamics can be described using the intrinsic impedance transfer function $\hat{Z}_{ij}(\omega)$,
\begin{equation}\label{impedance}
    i \omega \hat{Z}_{ij}(\omega) = -\omega^2(M_{ij} + A_{ij}(\omega)) - i\omega B_{ij}(\omega) + K_{ij}
\end{equation}
where indices $i$ and $j$ denote degree of freedom, ranging from 1 to 6, $M_{ij}$ [kg and and kg-m$^2$] is the mass (or inertia) matrix, $A_{ij}$ [kg and kg-m$^2$] is the added mass matrix, $B_{ij}$ [kg/s and kg-m$^2$/s] is the radiation damping matrix, and $K_{ij}$ [kg/s$^2$ and kg-m$^2$/s$^2$] is the hydrostatic stiffness matrix. The added mass is the additional mass that is accelerated with the device as it oscillates. The radiation damping is the reaction force due to the device oscillating in the fluid. The negative sign in front of the damping term is a convention of the Capytaine solver. 

The excitation force acting on device $i$, $F_{ex,i}$, can then be expressed as
\begin{equation}
    F_{ex,i}(\omega) = \mathbb{R}e\{ \eta_0 \hat{X_i}(\omega)\}
\end{equation}
where $\eta_0$ [m] is the incident wave amplitude and $\hat{X_i}(\omega)$ is the complex excitation force coefficient. The resulting complex device motion $\hat{E}_i$ is then given by
\begin{equation}
    \hat{E}_i = \frac{\eta_0 \hat{X_i}(\omega)}{\displaystyle \sum_{j=1} ^6 i \omega \hat{Z}_{ij}(\omega)}
\end{equation}

Although the above formulation is commonly presented for isolated devices, it can be extended to multi-body systems by including hydrodynamic coupling terms in the matrices $A_{ij}$, $B_{ij}$, and $K_{ij}$. In this study, each device is assumed to move in a single dominant degree of freedom, simplifying the dynamics to a single equation of motion per device. The subscripts $i$ and $j$ then denote the device indices within the array rather than their degree of freedom. For example, $A_{12}$ represents the added mass acting on device~1 due to motion of device~2.


Because linear potential flow theory neglects viscous effects, phenomena such as viscous drag, flow separation, and wave breaking are not represented in the BEM model. This is problematic when viscous drag plays an important role in WEC dynamics, as shown by \citet{jmse7040120} in their domed cylindrical device, \citet{ALSHAMI2021983} in their two-body submerged device, and \citet{bhinderbabs} in their OSWEC device. The relevance of viscous drag for PAWECs can be determined through the ratio of the Keulegan-Carpenter and Reynold's numbers, becoming particularly relevant at large body motion displacements in faster wave frequencies \cite{jmse7040120, silva_viscous}. However, viscous drag is nearly always relevant for OSWEC architectures. Nevertheless, BEM remains widely used in WEC design due to its relatively low computational cost and moderate fidelity compared with high-resolution computational fluid dynamics (CFD) models \cite{folleybabs}. In this study, the numerical model was used both to estimate device performance and to evaluate the ability of linear hydrodynamic models to capture the interactions observed in experiments, particularly in multi-architecture arrays and for devices that are heavily affected by viscous drag. 

\subsection{Mechanical power model}\label{mechpowersection}
Mechanical power production was used as the performance metric to evaluate the configurations described in Section~\ref{configopt}. Mechanical power was used instead of electrical output in order to isolate hydrodynamic performance from PTO conversion efficiency and generator losses. This is common practice in the field, as demonstrated by optimization studies by \citet{LIU2024130322} for their mechanically tunable PAWECs and \citet{SHADMAN2018533} for their geometrically variable PAWEC. Evaluating mechanical power is particularly important for WEC development, as current off-the-shelf electrical generator systems are not optimized for the low-speed, high-torque motion WECs provide. Though some studies have begun to investigate the relationship between WEC mechanical and electrical power production, such as \citet{TRUONG2026125495}, mechanical power symbioses should be concretely identified first as electricity conversion technology is still under development.

The mechanical power production ($P_{mech}$ [W]) was estimated following the optimal control formulation presented by \citet{Falnes_Kurniawan_2020}. For a linear PTO, the absorbed mechanical power can be expressed as
\begin{equation}\label{mechpwreq}
    P_{mech} = \frac{1}{2}B_{PTO}|\dot{E}_i|^2
\end{equation}
where $B_{PTO}$ is the PTO damping coefficient, which is added to the damping term in Eq.~\ref{impedance}, and $\dot{E}_i$ is the velocity of the $i$-th device. Optimizing the PTO damping is important for optimizing mechanical power captured. In the numerical study, the PTO system was model as a reactive controller, with both a damping and stiffness ($K_{PTO}$) coefficient. These coefficients were determined based off the hydrodynamic properties of the devices in the array, corresponding to optimal control theory \cite{Falnes_Kurniawan_2020}, as
\begin{equation}
    B_{PTO} = B_{ij}
\end{equation}
and
\begin{equation}
    K_{PTO} = \omega^2 (M_{ij} + A_{ij}) - K_{ij}
\end{equation}

\noindent The PTO stiffness term $K_{PTO}$ is incorporated into the intrinsic impedance formulation of the device, defined in Eq.~\ref{impedance}.

In addition to estimating mechanical power produced, device performance was evaluated relative to theoretical power limits. WECs are subject to a theoretical upper bound on the absorbed power by their physical dimensions and wave conditions, commonly referred to as the Budal limit \cite{budallimit}, and device performance was expressed as the ratio between absorbed mechanical power and the theoretical limit:
\begin{equation}
    \varepsilon = \frac{P_{mech}}{P_B}
\end{equation}
where $P_B$ represents the appropriate Budal limit for the device type. For heaving, axisymmetric devices such as PAWECs, the Budal limit can be expressed as \cite{ZOU2023114303}
\begin{equation}
    P_{B,PA} = \frac{1}{4} \rho g \omega \eta_0 V
\end{equation}
where $\rho$ [kg/m$^3$] is the water density, $g$ [m/s$^2$] is gravitational acceleration, $\omega$ [rad/s] is wave frequency, $\eta_0$ [m] is the incident wave amplitude, and $V=\pi R^2 h$ [m$^3$] is the displaced volume of the cylindrical float. $R$ [m] is the radius of our PAWEC cylindrical float while $h$ [m] is the height. 

For the OSWEC, the theoretical limit was derived by \citet{TODALSHAUG2013e70}. Because the OSWEC considered in this study has a relatively large draft compared with its height, the formulation including this geometric correction was used:
\begin{equation}
    P_{B,OS} = \frac{hb}{t} \omega \rho g \eta_0 \left(\frac{kt^3}{6} + 2h^2 \sin{\left( \frac{kl}{2} \right)} \right)
\end{equation}
where $b$ [m] is the width of the OSWEC orthogonal to the incident wave (at 0\textdegree), $t$ [m] is the thickness of the device [m], $h$ [m] is the height of the device, and $k$ [m$^{-1}$] is the wave number.

This normalized performance metric was used to compare array configurations across different wave conditions.

\subsection{Array configuration optimization}\label{configopt}
\begin{figure}
    \begin{subfigure}[b]{0.45\textwidth}
    \centering{
    \includegraphics[width=\linewidth]{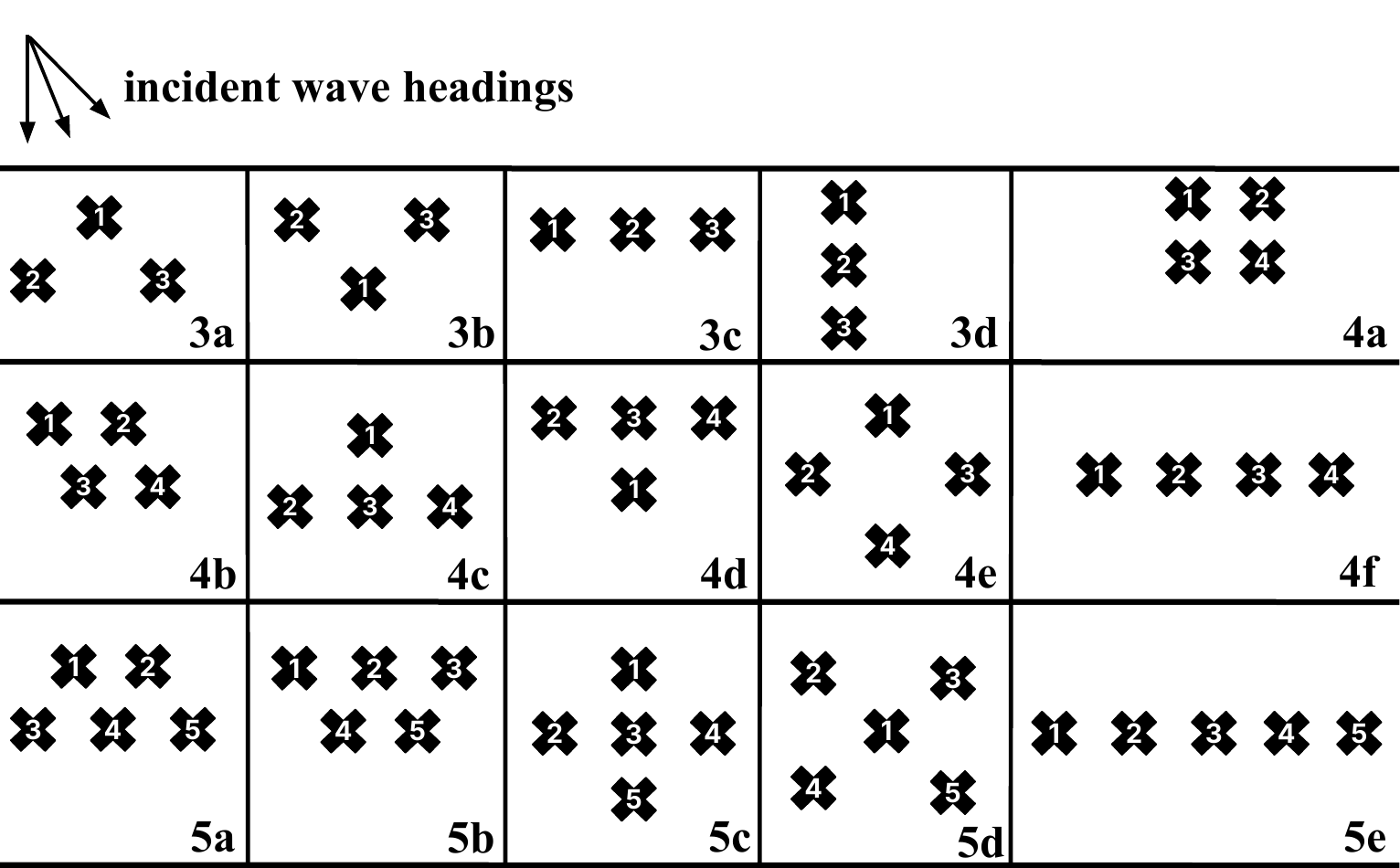}
    }
    \subcaption{}
    \label{fig:arrayconfigs}
    \end{subfigure}
    \hfill
    \begin{subfigure}[b]{0.45\textwidth}
    \centering{%
    \includegraphics[width=\linewidth]{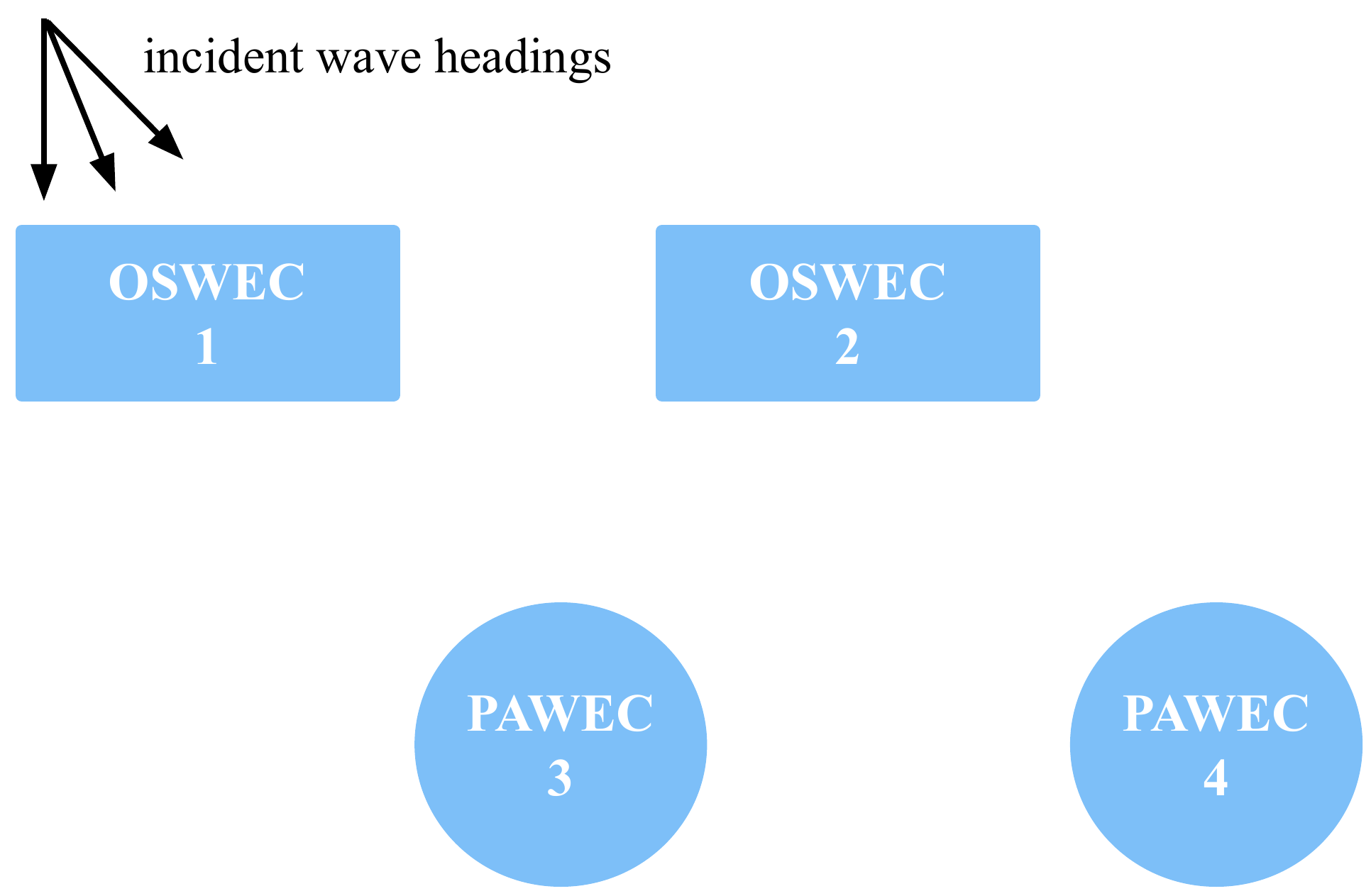}%
    }%
    \subcaption{\label{finalconfiglayouts}}
    \end{subfigure}
    \caption{(a) WEC array configurations used in brute force optimization. The "X's" indicate a WEC device, where an "X" can signify either an OSWEC or a PAWEC, as all possible combinations were evaluated. (b) Chosen WEC array configuration for experimentation.}
\end{figure}

To identify candidate heterogeneous array layouts for experimental testing, a numerical parametric study was conducted using the BEM model described in Section~\ref{bemsection}. A total of 15 WEC array configurations consisting of three-, four-, and five-bodies were evaluated, as illustrated in Fig.~\ref{fig:arrayconfigs}. Each array location could be occupied by either a PAWEC or an OSWEC, allowing both homogeneous and heterogeneous device combinations to be considered. 

The performance of each configuration was evaluated across 12 regular wave conditions. These sea states were defined by wave periods ranging from 7~s to 14~s and wave headings ranging from 0\textdegree to 45\textdegree. Four different device spacings were examined by varying x- and y-separation distances between devices. The complete numerical experimental matrix is provided in Table~\ref{bemmatrix} in the Appendix, resulting in a total of 4608 distinct simulation evaluations.

Array performance was assessed using the total mechanical power produced by the farm as described in Section~\ref{mechpowersection}. Across the range of simulated sea states, several heterogeneous configurations consistently produced higher total power output than their homogeneous counterparts. 

When running this brute force optimization for reactive control cases, the displacements of the devices become large enough to break BEM small body motion amplitude constraints. However, we impose a Budal upper bound on the PAWEC velocity in the optimization, limiting its motion to physical constraints. For the OSWEC, the theoretical quadratic drag term greatly increases with increased device displacement. This checks any overly large displacements for the OSWECs. Further details the quadratic drag term are provided in Sections \ref{sec:fricanddamp_model}.

Six heterogeneous configurations (3a, 3b, 4b, 4c, 5a, and 5d) were identified as high-performing layouts based on their performance across all simulated sea states. The device arrangements for these configurations are summarized in Table~\ref{tab:optarrays}. Among these, configurations 4b and 5a produced the highest average power across the evaluated sea states and were therefore selected for experimental testing.

Configuration 4b consists of two OSWECs positioned upstream of two PAWECs in a staggered arrangement. Configuration 5a places three OSWECs in a  central triangular cluster with two PAWECs devices located on the outer edges of the array. Both configurations were deployed during the experimental campaign; however, system identification experiments were conducted only for configuration 4b. Consequently, the results presented in this study focus on this 4-device heterogeneous array, shown in Fig.~\ref{finalconfiglayouts}. The test matrix used in the BEM brute force optimization is shown in Table \ref{bemmatrix} in Appendix \ref{supp_arrayopt}.

The final optimized configuration consists of two OSWECs positioned upstream of two PAWECs in a staggered arrangement, shown in Fig.~\ref{finalconfiglayouts}. The optimization found the most dense arrays, with separation distances around 2.5 times the device diameter, were the most optimal for maximizing power production, as is consistent with literature \cite{veravet2022, ZOU2024120719}. \citet{WOLGAMOT201685} explicitly studied the effect of second-order effects on WEC arrays. Firstly, they conclude that in deep water conditions, second-order effects are generally negligible. Additionally, they highlight that in their densest array, with separation of 2 diameters in shallow water conditions, second-order effects on power production were still small. \citet{VERVAET2024118399} found through their BEM studies that this dense spacing maximizes interaction effects and array power production. In his thesis, \citet{mcnatt} found that issues arise in BEM when devices are spaced closer than one panel apart, which would also effectively result in collision of the devices. Additionally, \citet{ZOU2024120719} advocates for dense WEC arrays and does not present problematic BEM considerations. BEM has also been used to model very densely packed floaters in \citet{WEI2019775}, though second-order effects are not mentioned.
We operate in a deep-water regime with spacing that is slightly larger than other WEC array studies that utilize BEM for analysis \cite{VERVAET2024118399, ZOU2024120719, WEI2019775}, therefore neglecting second-order effects in this study is acceptable. It should be noted, however, that for isolated OSWECs, second-order effects can become relevant for when wave amplitudes become high enough to break linear potential flow theory \cite{ahmed2024} as well as surge forces on bottom-fixed OSWEC foundations \cite{KELLY2021242}.

\begin{table*}[t]
\caption[Table]{Optimized WEC array configurations. Bolded rows indicated arrays chosen for deployment.}\label{tab:optarrays}
\centering{%
\begin{tabular}{llllrrrr}
\toprule
Configuration & X-distance [m] & Y-distance [m] & WEC 1 & WEC 2 & WEC 3 & WEC 4 & WEC 5 \\
\midrule
3a &0.81&0.81&OS&PA&PA&-&-  \\
3b& 0.81&0.81&OS&PA&PA&- &-  \\
\textbf{4b}&\textbf{0.81}&\textbf{0.81}&\textbf{OS}&\textbf{OS}&\textbf{PA}&\textbf{PA}&\textbf{-} \\
4c&0.81&0.81&OS&PA&PA&PA&-\\
\textbf{5a}&\textbf{0.81}&\textbf{0.81}&\textbf{OS}&\textbf{OS}&\textbf{PA}&\textbf{OS}&\textbf{PA} \\
5d&0.81&0.81&PA&PA&PA&OS&OS \\
\bottomrule
\end{tabular}
}
\end{table*}

\subsection{Experimental campaign}\label{expcampaign}
\begin{figure}
    \begin{subfigure}[b]{0.45\textwidth}
        \centering
        \includegraphics[width=\linewidth]{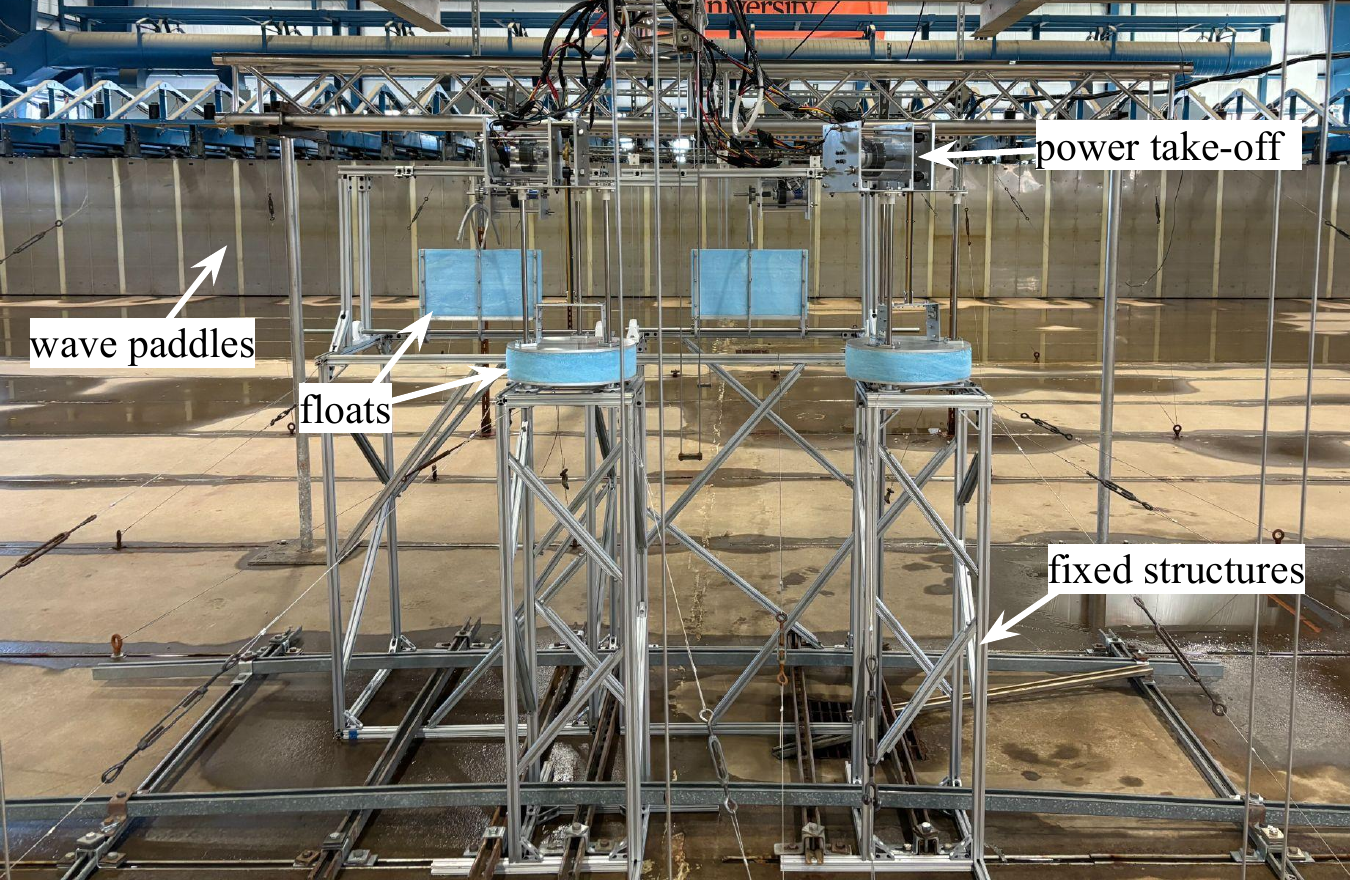}
        \subcaption{}
        \label{fig:mooreddevices}
    \end{subfigure}
    \hfill
        \begin{subfigure}[b]{0.45\textwidth}
        \includegraphics[width=\linewidth]{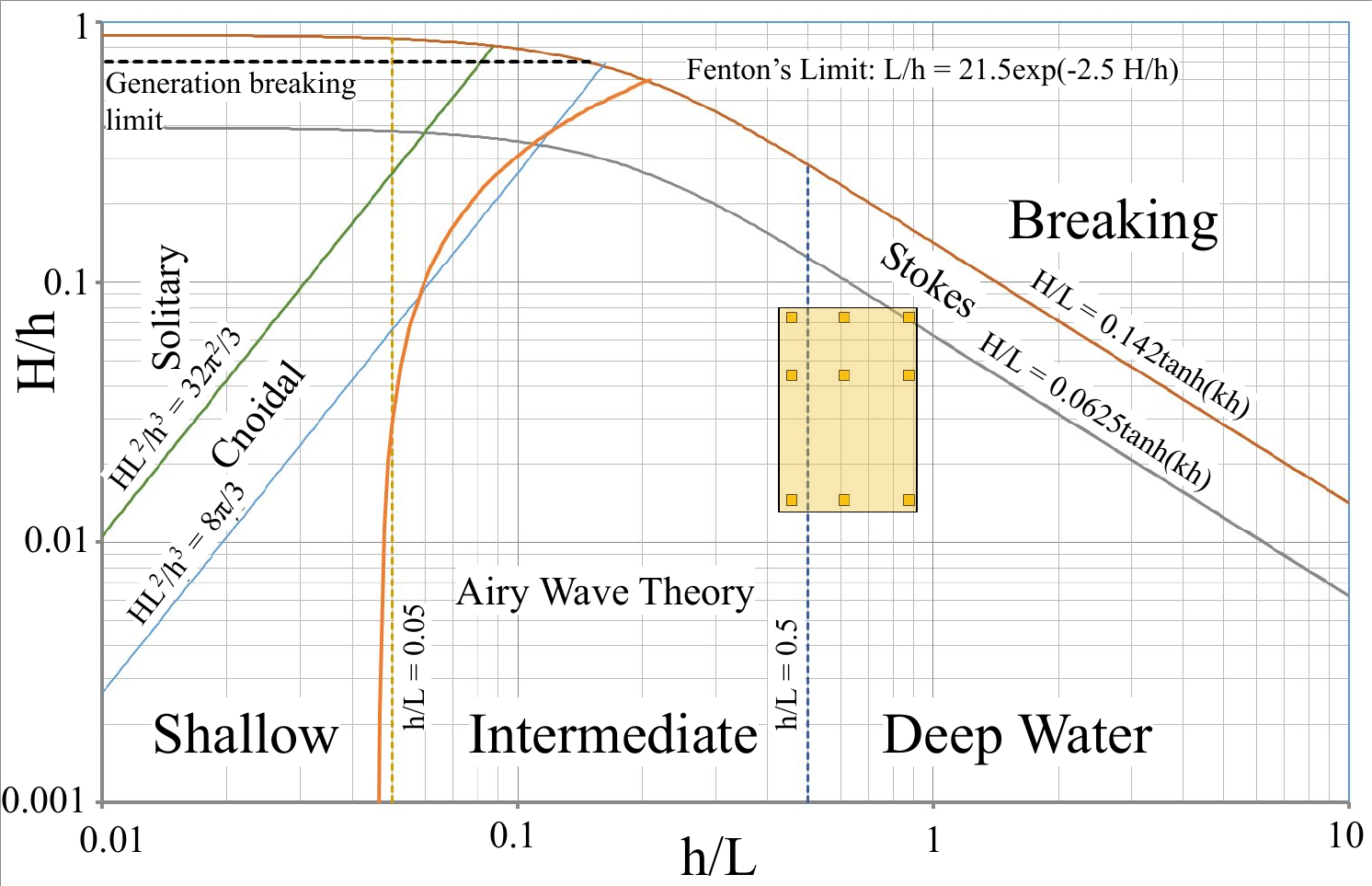}
        \subcaption{}
        \label{fig:fluid_regime}
    \end{subfigure}
    \hfill
    \begin{subfigure}[b]{0.45\textwidth}
        \centering
        \includegraphics[width=\linewidth]{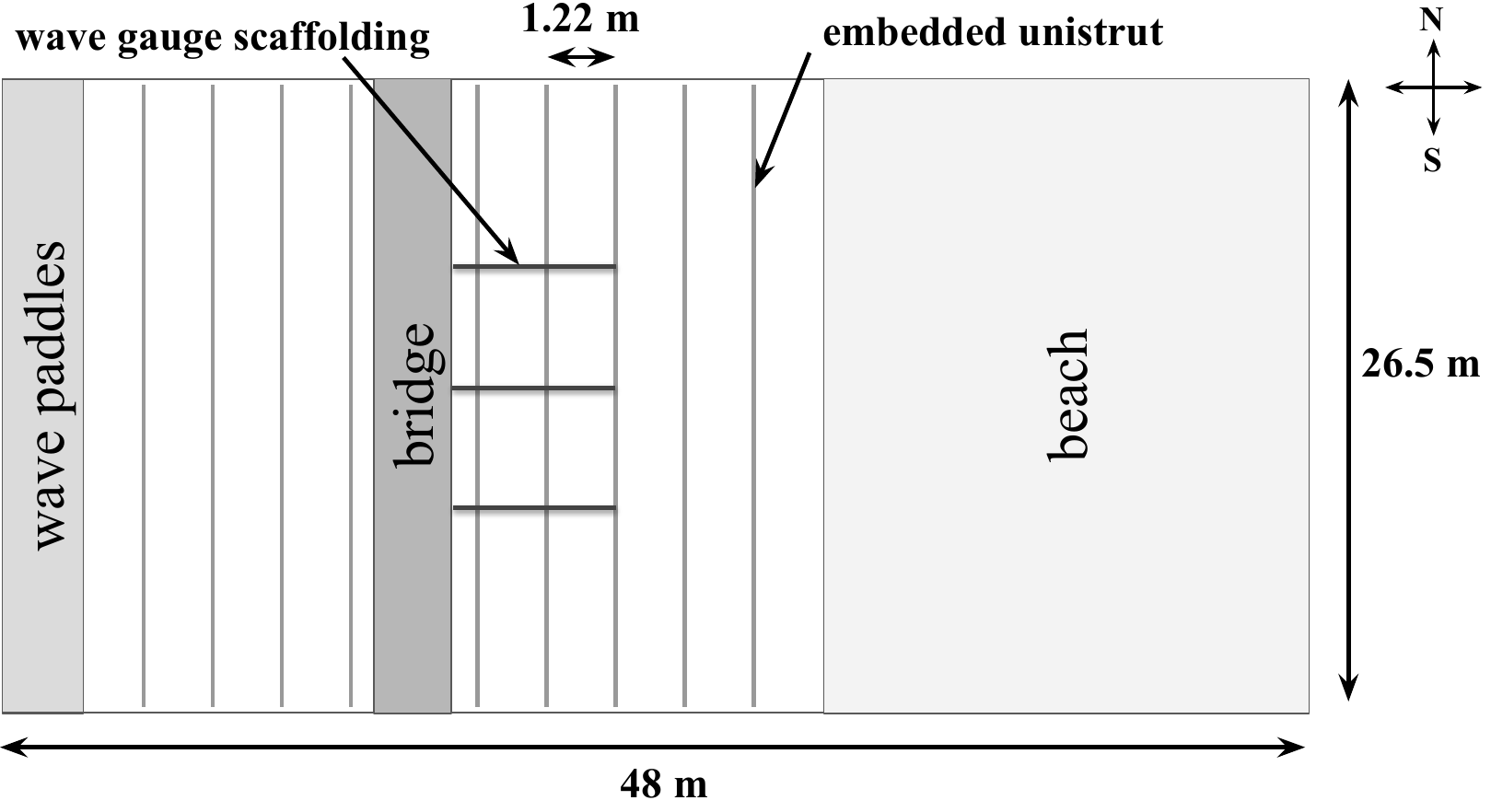}
        \subcaption{}
        \label{fig:basin}
    \end{subfigure}
    \hfill
    \begin{subfigure}[b]{0.5\textwidth}
        \centering
        \includegraphics[width=\linewidth]{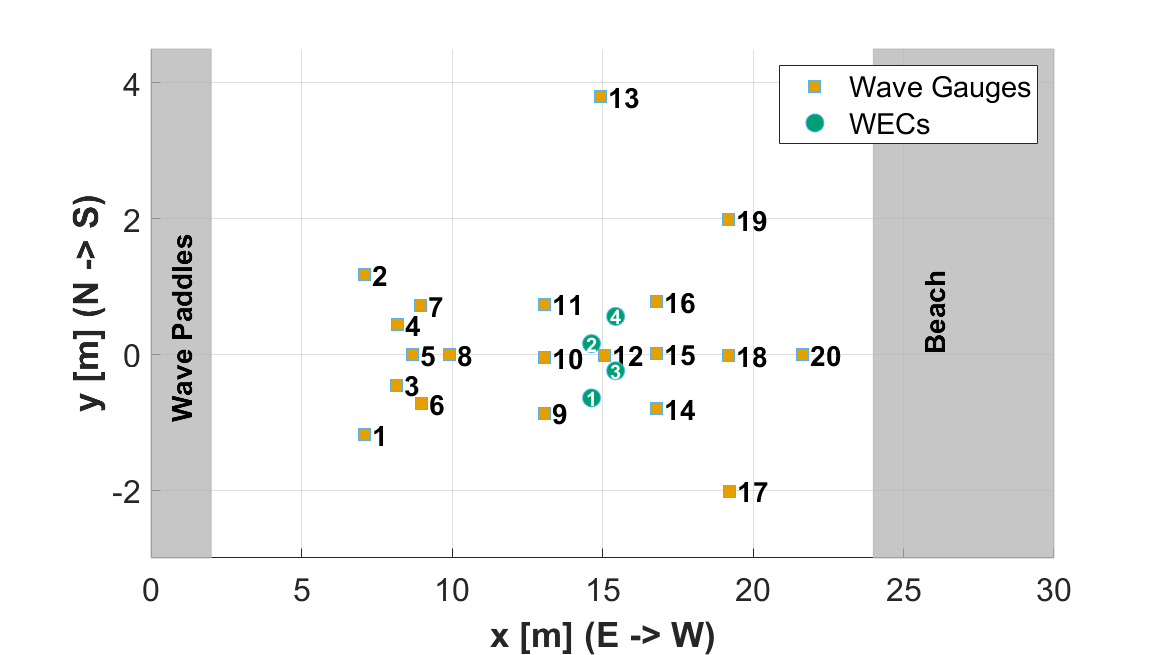}
        \subcaption{}
        \label{fig:wglocs}
    \end{subfigure}
    \caption{(a) Heterogeneous configuration 4b deployed in the Directional Wave Basin at Oregon State University. (b) Wave gauge and WEC locations in the basin. (c) Depiction of O.H. Hinsdale Directional Wave Basin. (d) Chart to identify fluid regime based on water depth, wave length, and wave height. The orange box denotes where our experiments fell.}
\end{figure}

The experimental campaign was conducted at the O.H. Hinsdale Directional Wave Basin (DWB) at Oregon State University, and the deployed devices are shown in Fig.~\ref{fig:mooreddevices}. The location of wave gauges throughout the basin is shown in Fig. \ref{fig:wglocs}. 

The basin is 48~m long, 26.5~m wide, and was filled to a 1.37~m depth (68.5~m at full-scale). The structure consists of a reinforced concrete reservoir with 2.1~m high walls and 15~cm thick walls and floor. Unistrut inserts are placed in rows at 1.22~m spacing to facilitate the mounting of experimental equipment and  instrumentation throughout the basin. This is demonstrated in Fig. \ref{fig:basin}.

Wave generation in the DWB is achieved using a 30-channel piston-type wavemaker driven by a belt-driven servo-motor system. The system is capable of generating repeatable regular, irregular, tsunami, and user-defined directional waves, and includes active wave absorption to minimize reflections. Opposite the wavemaker, a removable 1:10 steel beach is installed to dissipate incident wave energy. Under this configuration, the available undisturbed testing section with constant depth is about 26.5~m wide by 22~m long. Details of the Directional Wave Basin and instrumentation available from Hinsdale Wave Research Laboratory (HWRL) can be found at \href{https://engineering.oregonstate.edu/facilities/wave-lab/facilities}{HWRL Facilities}. 

To satisfy deep-water assumptions and maintain a non-breaking, linear wave regime consistent with Airy wave theory, the experiments were conducted at a 1:50 Froude scale. Wave periods were limited to 1.0-1.39~s (7.07-9.83~s at full-scale), while wave heights ranged from 0.02-0.10~m (1.0-5.0~m at full-scale). These conditions ensured operation within the desired fluid regime, illustrated in Fig.~\ref{fig:fluid_regime}. Due to basin filling limits, a small number of experiments fell within the intermediate water-depth regime. However, no erroneous data was produced by the intermediate water-depth experiments, indicating they fell close enough to the deep water regime for the impact of intermediate water-depth to be negligible.

Validation of the BEM model requires experimental identification of the key hydrodynamic quantities governing WEC dynamics, including the wave excitation force ($\hat{F}_{ex}$ [N and N-m]), radiation force ($\hat{F}_{rad}$ [N and N-m]), device motion response, and surrounding wave field. The experimental campaign was conducted under both regular and irregular wave conditions. Though irregular wave conditions were tested, it was not possible for the facility to produce an irregular wave spectrum that met the deep-water regime requirements at this scale. Because of this limitation, the irregular wave tests cannot be used for model validation and are not included in this report. Details on the irregular wave results can be found in the Post Access Report in the \href{https://mhkdr.openei.org/submissions/637}{Marine and Hydrokinetic Data Repository Submission} \cite{MHKDR_Dataset_637}. The complete experimental matrix for the deep-water tests is provided in Table~\ref{tab:testmatrix} in Appendix \ref{exp_testmatrix}. Four types of experiments were performed and are described in detail in the following sections.


\subsubsection*{Fixed wave excitation}
Fixed wave excitation tests were conducted to measure the wave excitation forces acting on the WEC devices. During these tests, all devices in the array were restrained using S-shaped load cells capable of measuring both tensile and compressive forces. Regular waves were generated by the wave paddles across all combinations of wave period and wave height defined in the experimental matrix. With the devices held stationary, the measured forces correspond to the incident-wave excitation forces acting on each device.

\subsubsection*{Forced oscillation}\label{forceoscsection}

Forced oscillation tests were conducted to identify the radiation-force matrix of the WEC array. During these experiments, one device was driven through its PTO system at prescribed oscillation frequencies while the remaining devices were restrained using their load measurement systems. These tests were performed without incident waves so that the measured forces were solely due to radiation generated by device motion.

The resulting hydrodynamic radiation forces can be decomposed into added mass ($A_{ij}$) and radiation damping ($B_{ij}$) matrices. These coefficient matrices are functions of oscillation frequency and describe the hydrodynamic interactions between devices in the array. While experimental studies typically identify only the diagonal terms of this matrix (i.e., isolated device radiation coefficients), the present experiments were designed to measure both the diagonal and off-diagonal interaction terms, similarly to \citet{VERVAET2024118399}. The full description and derivation of the added mass and damping matrices from the radiation force is described in Appendix \ref{add_damp_deriv}.

\subsubsection*{Free wave excitation}\label{freeexandfriction}
Free wave excitation tests were conducted to evaluate the hydrodynamic response of the devices. Experiments were performed both with and without the PTO engaged in order to separate the intrinsic hydrodynamic behavior of the devices from damping and nonlinear effects introduced by the PTO system. Tests without the PTO allowed direct comparison with the BEM hydrodynamic model, while tests with the PTO engaged provided insight into the influence of the PTO on the overall system dynamics.

The device motion ($\hat{E}(\omega)_i$) can be described by the device's intrinsic impedance ($\hat{Z}(\omega)_{ij}$) and the wave excitation force on the device ($\eta_0 \hat{X_i}(\omega)$). This is non-dimensionalized and represented as the response amplitude operator ($RAO$), defined as
\begin{equation}
    RAO = \left| \frac{\hat{E}_i}{\eta_0}\right|
\end{equation}
for the heaving PAWEC and
\begin{equation}\label{OSRAO_eq}
    RAO = \left|\frac{\hat{\theta}_i}{\eta_0k}\right|
\end{equation}
for the pitching OSWEC, where $\hat{E}_i$ [m] and $\hat{\theta}_i$ [rad] represent the complex body motion in linear and rotational degrees of freedom, respectively, $\eta_0$ is the incident wave amplitude [m], and $k$ [m$^{-1}$] is the wave number. 

\subsubsection*{Friction and damping modeling}\label{sec:fricanddamp_model}

In addition to wave excitation and radiation forces, additional damping contributions arise from viscous effects and the PTO system. These effects were incorporated into the device motion model as additional damping terms within the intrinsic impedance formulation.

Viscous drag is commonly modeled using a quadratic damping formulation \cite{ahmed2024}
\begin{equation}\label{quadterm}
    F_{viscous} = C_D \dot{\theta}(t) |\dot{\theta}(t)|,
\end{equation}
where $C_D$ is an estimated coefficient of viscous drag. Following the approach described by originally by Lorentz \cite{lorentz1926verslag} and further verified by \citet{TERRA2005175}, this nonlinear term can be linearized using a Fourier series expansion, yielding an equivalent linear damping term
\begin{equation}
    \dot{\theta}(t)|\dot{\theta}(t)|= \frac{8 \omega}{3 \pi} \theta(\omega) \dot{\theta}(\omega),
\end{equation}
which can be combined with Eq.~\ref{quadterm} and produce
\begin{equation}\label{bviscousEQ}
    B_{viscous} = C_D \frac{8 \omega}{3 \pi} \theta(\omega)^2,
\end{equation}
when taking $\dot{\theta}(\omega) = \theta(\omega)i\omega$. 

For the PAWECs used in this study, sliding friction in the linear bearing system was found to be more significant than fluid viscous drag. The PAWEC floats were constrained to heave motion using three linear bearings mounted on vertical shafts. The additional damping introduced by this sliding friction was modeled using the formulation proposed by~\citet{vitorino2017} for harmonic oscillators. 

In this method, one defines the additional damping in the equation of motion introduced by sliding friction ($B_{slide}$) as
\begin{equation}
    B_{slide} = \frac{4F_f}{\pi \omega R},
\end{equation}
where $F_f$ [N] is the friction force and $R=\sqrt{\gamma^2 + \alpha^2}$, where the $\gamma$ and $\alpha$ terms are further described in Appendix \ref{slidingfric}. For this case, the friction force is taken as the force normal to the bearing (i.e., the surge force in the incident wave with respect to wave frequency). 

In addition to mechanical friction, the PTO system introduces controllable damping ($B_{PTO}$ [kg/s and kg-m$^2$/s]) that enables energy extraction from the oscillating devices. Along with a damping coefficient, which can be tuned via controller, inherent nonlinearities and friction effects can be introduced from the PTO, particularly at the small-scale. Experiments were conducted both with and without the PTO engaged in order to isolate hydrodynamic behavior from PTO-induced damping and nonlinear effects. 

The total effective damping in the system is therefore represented as
\begin{equation}
    B_{tot} = B_{ij}+B_{friction}+B_{PTO},
\end{equation}
where $B_{friction}$ represents damping introduced by either viscous friction (OSWECs) or sliding friction (PAWECs). The presented equations are for an isolated body. To expand this to incorporate multiple devices, the process described in Section \ref{forceoscsection} is followed.

\subsubsection*{Wave field measurements}
Wave gauges distributed throughout the basin were used to measure free-surface elevation during all experimental trials. These measurements characterize the spatial wave field generated by the WEC array and to support comparison with BEM predictions.

During fixed wave excitation tests, the recorded wave field represented the combined incident and diffracted response of the array. During forced oscillation tests, the recorded wave field corresponded to the radiated wave field generated by device motion in the absence of incident waves.

In the BEM model, the total wave field is obtained through linear superposition of the incident, diffracted, and radiated wave components. Because the incident wave field cannot be experimentally removed, the fixed-body measurements represent the combined incident and diffracted field. The independently measured radiated wave field from the forced oscillation tests can then be combined with these measurements to evaluate the validity of the superposition assumption used in the numerical model.

Some studies use "diffracted" to denote the sum incident and scattered waves. In this study, "diffracted" and "scattered" are used synonymously and exclude incident waves. Methods to isolate the incident from the diffracted waves involve running the experimental matrix without the WEC array deployed. This incident wave field can be subtracted from the wave field measurements obtained during fixed wave excitation, where both the incident and diffracted waves are present. 

However, there is still no means to directly experimentally measure a diffracted wave environment without the presence of incident waves. Therefore, any experimental derivation of the diffracted wave field is inherently coupled to the incident, and true experimental superposition of three distinct, isolated wave patterns is not possible. 

The isolated incident wave field measurements (no WECs deployed) were not conducted in this campaign due to higher priority experiments and basin time constraints. 

\subsubsection*{Data acquisition and measurement uncertainty}
Four measurement systems were used to obtain the experimental data required to quantify device motion, wave elevation, and hydrodynamic forces.  A summary of the executed experiments, the measurement systems used, the collected data, and the derived metrics is provided in Table~\ref{tab:DAQ}. A full description of each measurement system methodology is provided in Appendix \ref{daq_app}.
\begin{table*}[t]
\caption[Table]{Summary of executed experiments, their data collection method, the type of data collected, and the output metric.}\label{tab:DAQ}
\centering{%
\begin{tabular}{p{3.5cm}p{3.5cm}p{4.0cm}p{4.0cm}}
\toprule
\textbf{Test Description} & \textbf{Collection Method} & \textbf{Data Collected} & \textbf{Output Metric} \\
\midrule
Regular wave excitation, random wave excitation	& Qualisys Motion Capture & Device float motion & Hydrodynamic performance (RAO) \\
 & Wave gauges &Wave height&Total wave field  \\
 \hline
Fixed wave excitation &S-shaped load cell&Wave excitation force&Wave excitation force \\
 & Wave Gauges&Wave height&Diffracted wave field \\
\hline
Forced oscillation &S-shaped load cell &Radiation force &Array radiation force matrix (off-diagonals)\\
 & Wave Gauges&Wave height&Radiated wave field\\
 & Vesc 6 75 &Motor current, motor angular velocity, input voltage	&Array radiation force matrix (diagonals)\\
\bottomrule
\end{tabular}
}
\end{table*}

The added mass and radiation damping matrices were resolved using three measured quantities. Quantifying uncertainty in the final derived quantity is important for evaluating the agreement between experimental results and numerical model predictions. The uncertainty propagation method developed by \citet{Kline1953DescribingUI} was followed, and one example of its implementation is described here. 

Let the derived quantity of interest be denoted by $R$, which is a function of several measured variables, $x_i$. In this example, $R$, represents a component of the added mass matrix, $A_{ij}$, defined in Eq.~\ref{addedmassEQ}. The contribution of the uncertainty in each measured variable ($\delta R_{x_i}$) to the uncertainty in the result  uncertainty ($\delta R$) is given by
\begin{equation}
    \delta R_{x_i} = \frac{\partial R}{\partial x_i} \delta x_i,
\end{equation}
where $x_i$ denotes the measured variables and $\delta x_i$ is the uncertainty in their measurement, obtained through a bootstrap analysis of the measured time series. 

The total result uncertainty in the derived result is then determined by the root-sum-squared (RSS) of the contributions of each measured variable's uncertainty, 
\begin{equation}
    \delta R = \sqrt{\sum_i \left( \delta R_{x_i} \right)^2}.
\end{equation}

For the added mass coefficient $A_{ij}$, three measured quantities contribute to the uncertainty: the radiation force ($F_{ij}$), the oscillation frequency ($\omega$), and the oscillation amplitude ($E_j$). Hence, three partial derivatives are required: $\frac{\partial R}{\partial F_{ij}}$, $\frac{\partial R}{\partial \omega}$, and $\frac{\partial R}{\partial E_j}$. The propagated uncertainty for the final added mass matrix component is therefore
\begin{equation}
    \delta R = \sqrt{\left( \frac{1}{\omega^2 E_j}\delta F_{ij} \right)^2 + \left( \frac{-2F_{ij}}{\omega^3 E_j}\delta \omega \right)^2 + \left( \frac{-F_{ij}}{\omega^2 E^2_j}\delta E_j \right)^2}.
\end{equation}

Measurement uncertainties for each sensor measurement were estimated using bootstrap analysis of the random error in the recorded time-series data. The uncertainty associated with the Qualisys motion capture system was approximately $\pm$1.53\% within a 95\% confidence interval. The uncertainty in the Vesc motor current measurements was approximately 2.45\%, while the load cell measurements exhibited an uncertainty of approximately 5.0\%. These values represent approximate sensor-level uncertainties for reference. The uncertainty of each measurement as well as propagated uncertainty values are shown in each figure as semi-transparent lines in Section \ref{results_section}. Further details on the uncertainty analysis results are provided in Appendix \ref{uncertainty}.

\section{Results}\label{results_section}

\begin{figure}
\begin{subfigure}[b]{0.24\columnwidth}
\centering{
  \includegraphics[width=1.0\linewidth]{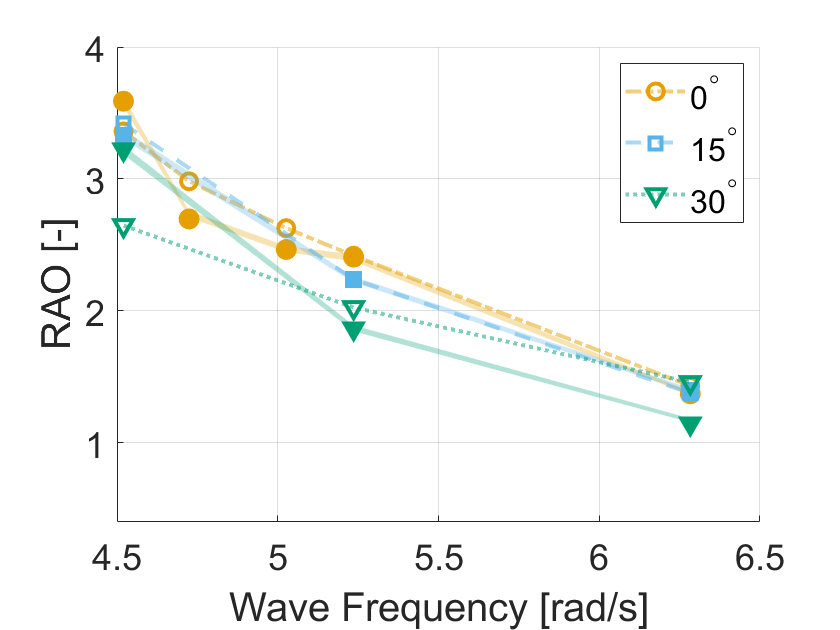}%
}
\subcaption{Hom4b OSWEC1\label{homos1rao}}
\end{subfigure}%
\hfill
\begin{subfigure}[b]{0.24\columnwidth}
\centering{%
\includegraphics[width=1.0\linewidth]{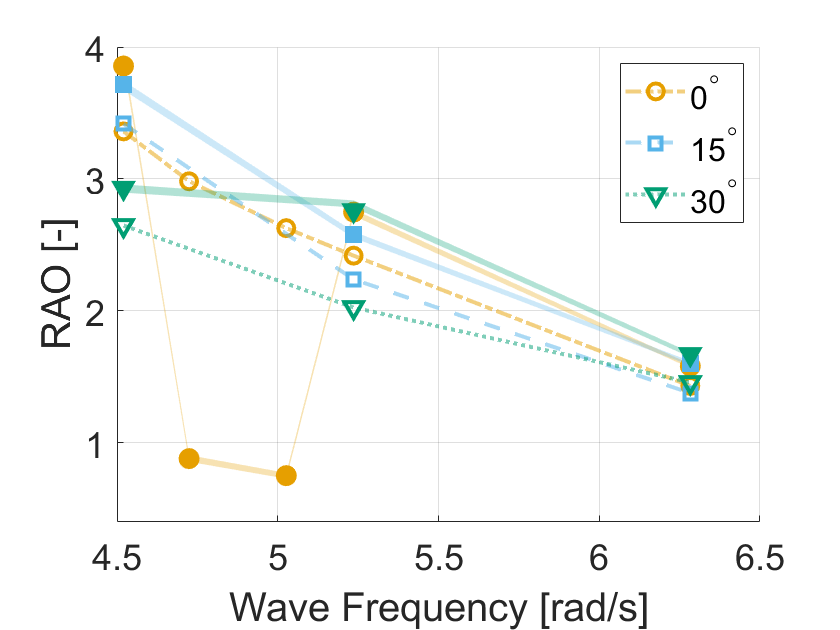}%
}%
\subcaption{Hom4b OSWEC2}
\end{subfigure}
\hfill
\begin{subfigure}[b]{0.24\columnwidth}
\centering{%
\includegraphics[width=1.0\linewidth]{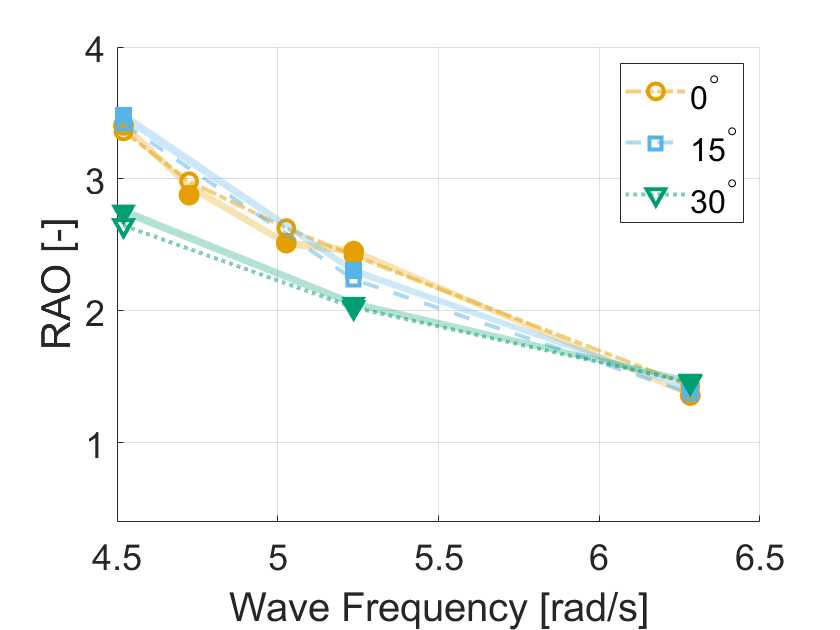}%
}%
\subcaption{Hom4b OSWEC3}
\end{subfigure}
\hfill
\begin{subfigure}[b]{0.24\columnwidth}
\centering{%
\includegraphics[width=1.0\linewidth]{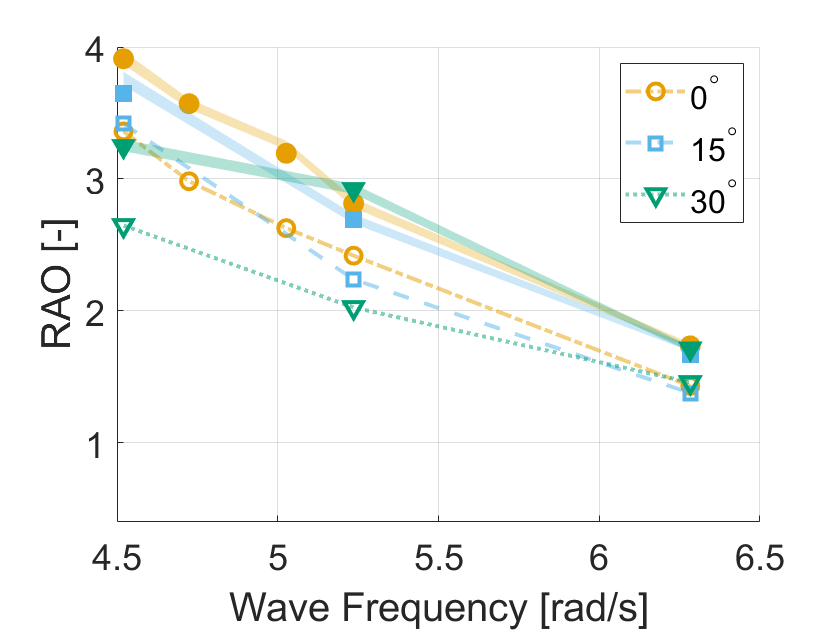}%
}%
\subcaption{Hom4b OSWEC4\label{homos4rao}}
\end{subfigure}
\hfill
\begin{subfigure}[b]{0.24\columnwidth}
\centering{
  \includegraphics[width=1.0\linewidth]{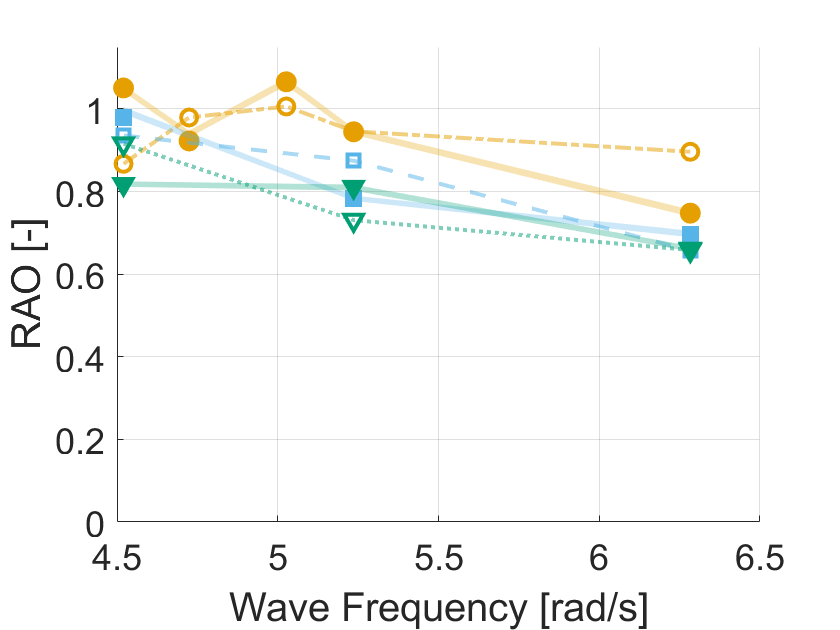}%
}
\subcaption{Hom4b PAWEC1\label{fig:hompa1}}
\end{subfigure}%
\hfill
\begin{subfigure}[b]{0.24\columnwidth}
\centering{%
\includegraphics[width=1.0\linewidth]{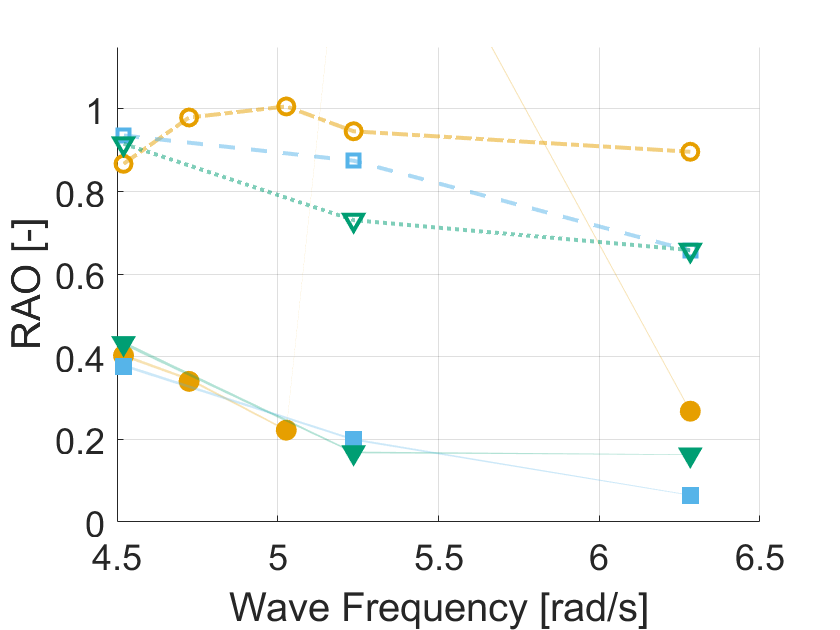}%
}%
\subcaption{Hom4b PAWEC2\label{fig:hompa2}}
\end{subfigure}
\hfill
\begin{subfigure}[b]{0.24\columnwidth}
\centering{%
\includegraphics[width=1.0\linewidth]{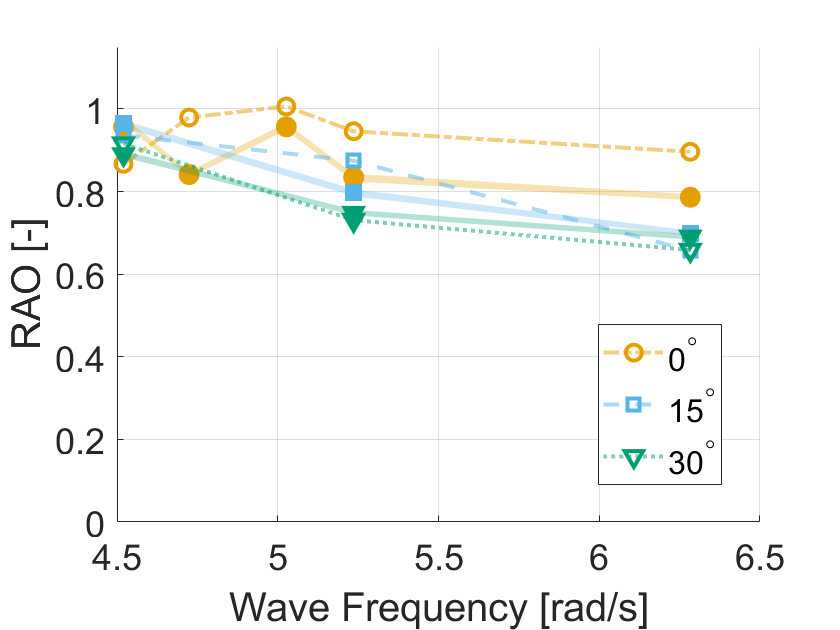}%
}%
\subcaption{Hom4b PAWEC3\label{fig:hompa3]}}
\end{subfigure}
\hfill
\begin{subfigure}[b]{0.24\columnwidth}
\centering{%
\includegraphics[width=1.0\linewidth]{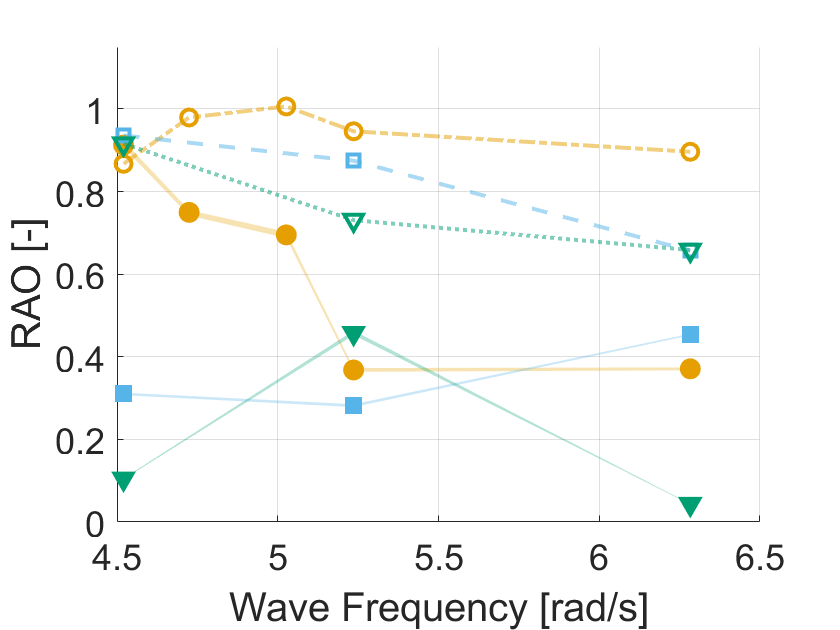}%
}%
\subcaption{Hom4b PAWEC4\label{fig:hompa4}}
\end{subfigure}
\caption{The $RAOs$ of each  (a)-(d) OSWEC device and (e)-(h) PAWEC device in its homogeneous array configuration across three wave headings with respect to wave frequency. Dashed lines with unfilled markers indicate the device $RAO$ in isolation, filled markers indicate device $RAO$ when in the array, and semi-transparent lines represent the uncertainty bounds.}\label{homRAOs}
\end{figure}
\begin{figure}
    \centering
    \includegraphics[width=0.5\linewidth]{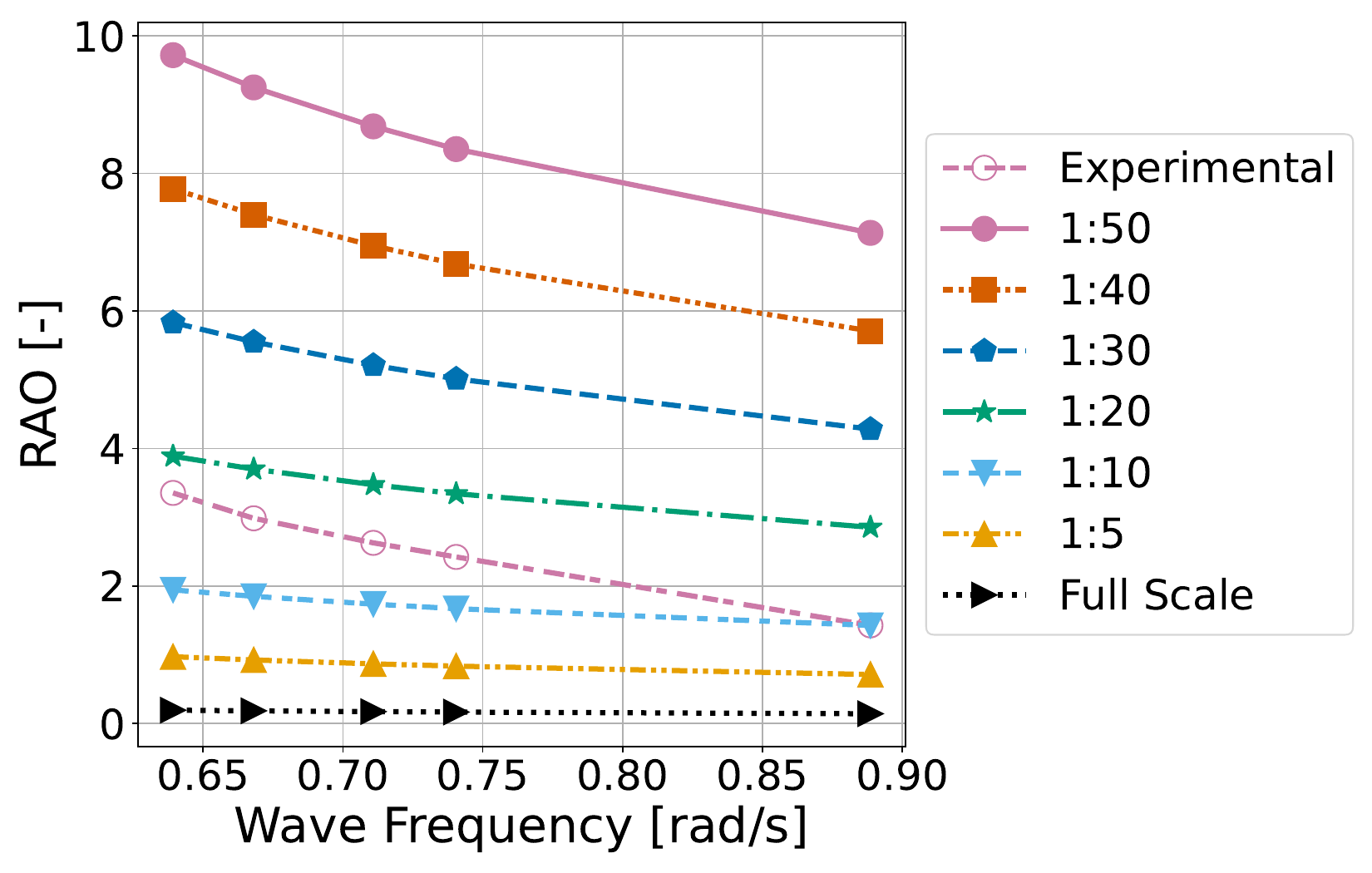}
    \caption{OSWEC RAO response as predicted by BEM for ascending Froude scaled devices. The experimentally determined RAO of the OSWEC (1:50 Froude scale) is shown for comparison.}
    \label{fig:OS_multiscale}
\end{figure}
\begin{figure}
\begin{subfigure}[b]{0.24\columnwidth}
\centering{
  \includegraphics[width=1.0\linewidth]{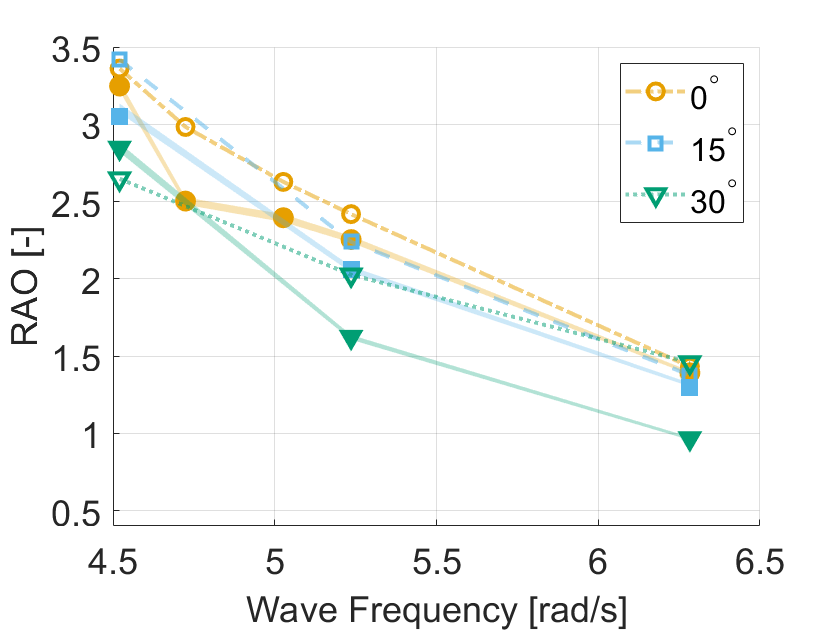}%
}
\subcaption{Het4b OSWEC1\label{os1rao}}
\end{subfigure}%
\begin{subfigure}[b]{0.24\columnwidth}
\centering{%
\includegraphics[width=1.0\linewidth]{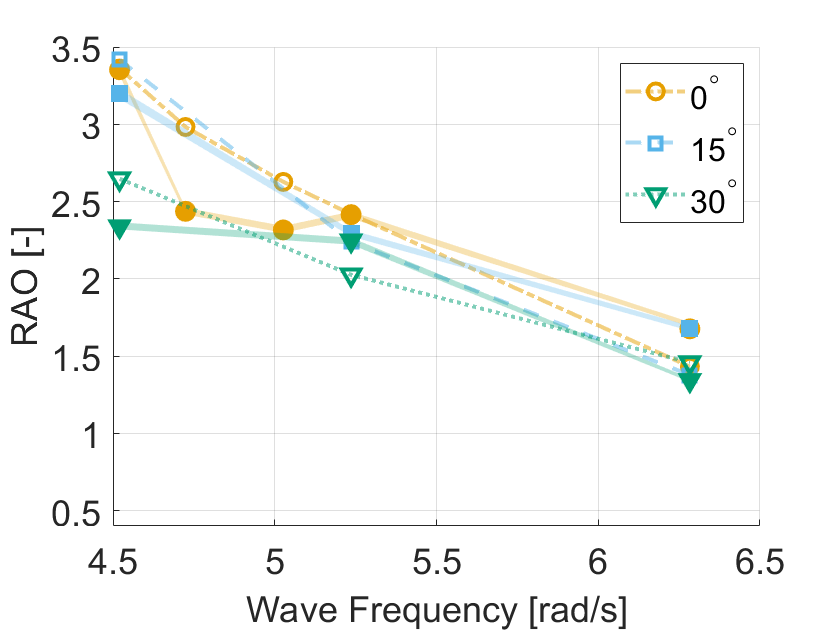}%
}%
\subcaption{Het4b OSWEC2}
\end{subfigure}
\begin{subfigure}[b]{0.24\columnwidth}
\centering{%
\includegraphics[width=1.0\linewidth]{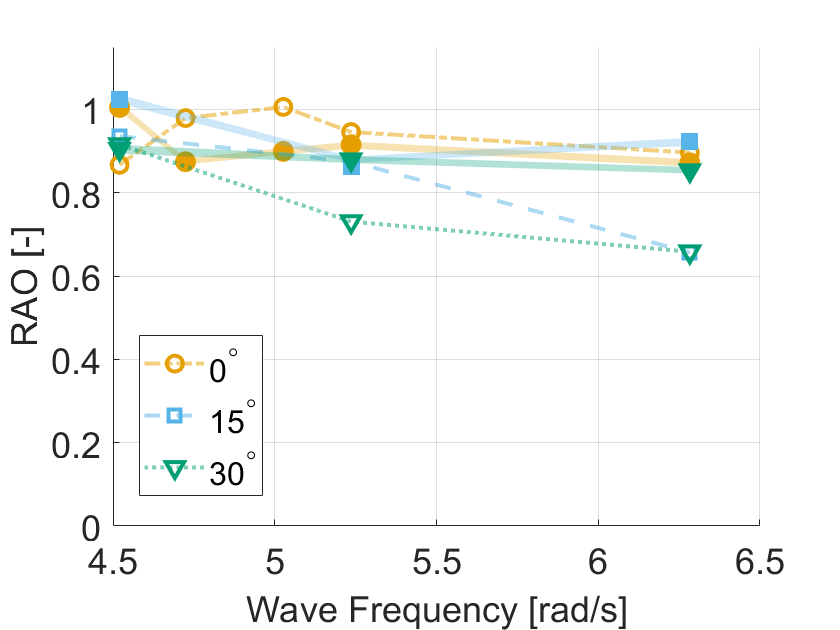}%
}%
\subcaption{Het4b PAWEC3}
\end{subfigure}
\begin{subfigure}[b]{0.24\columnwidth}
\centering{%
\includegraphics[width=1.0\linewidth]{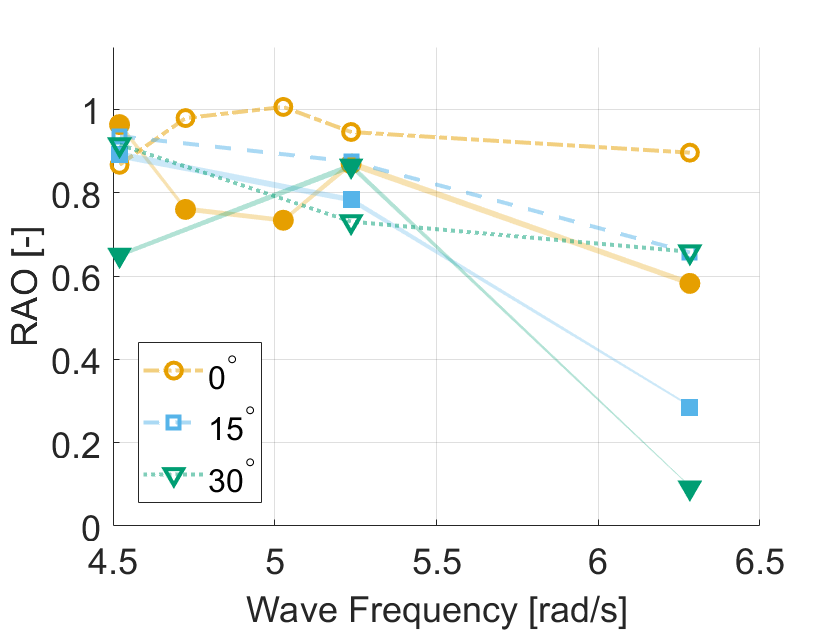}%
}%
\subcaption{Het4b PAWEC4\label{pa4rao}}
\end{subfigure}
\begin{subfigure}[b]{0.24\columnwidth}
\centering{
  \includegraphics[width=1.0\linewidth]{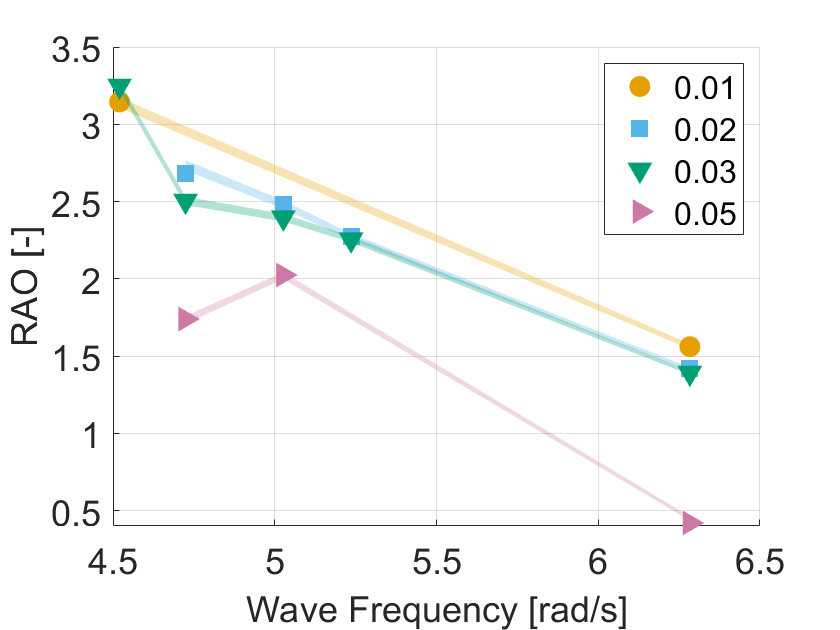}%
}
\subcaption{Het4b OSWEC1\label{fig:virgraowrtA}}
\end{subfigure}%
\begin{subfigure}[b]{0.24\columnwidth}
\centering{%
\includegraphics[width=1.0\linewidth]{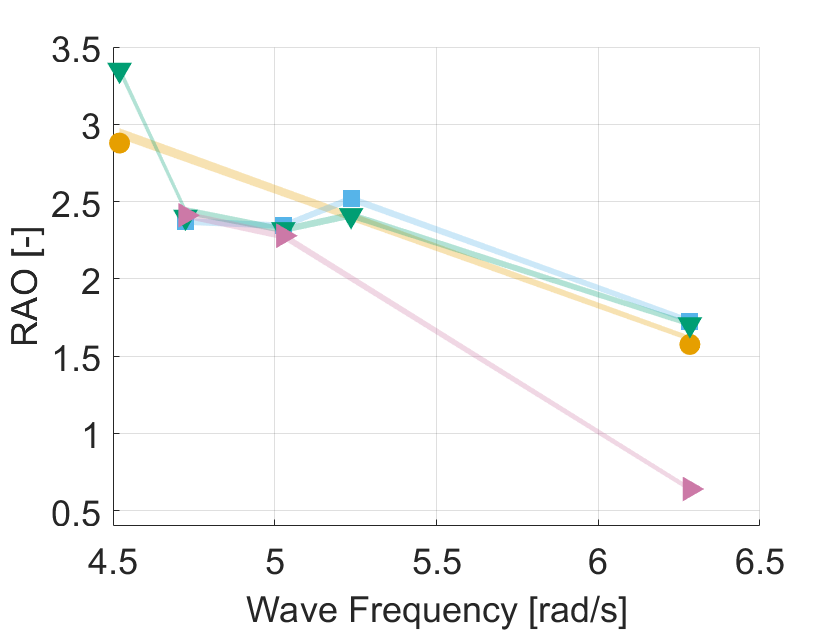}%
}%
\subcaption{Het4b OSWEC2\label{fig:franraowrtA}}
\end{subfigure}
\begin{subfigure}[b]{0.24\columnwidth}
\centering{%
\includegraphics[width=1.0\linewidth]{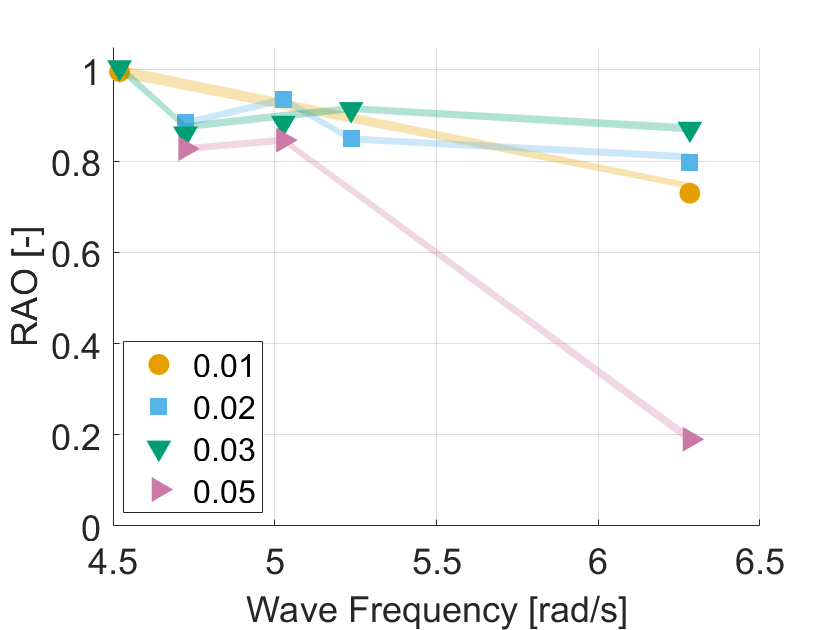}%
}%
\subcaption{Het4b PAWEC3\label{fig:megraowrtA}}
\end{subfigure}
\begin{subfigure}[b]{0.24\columnwidth}
\centering{%
\includegraphics[width=1.0\linewidth]{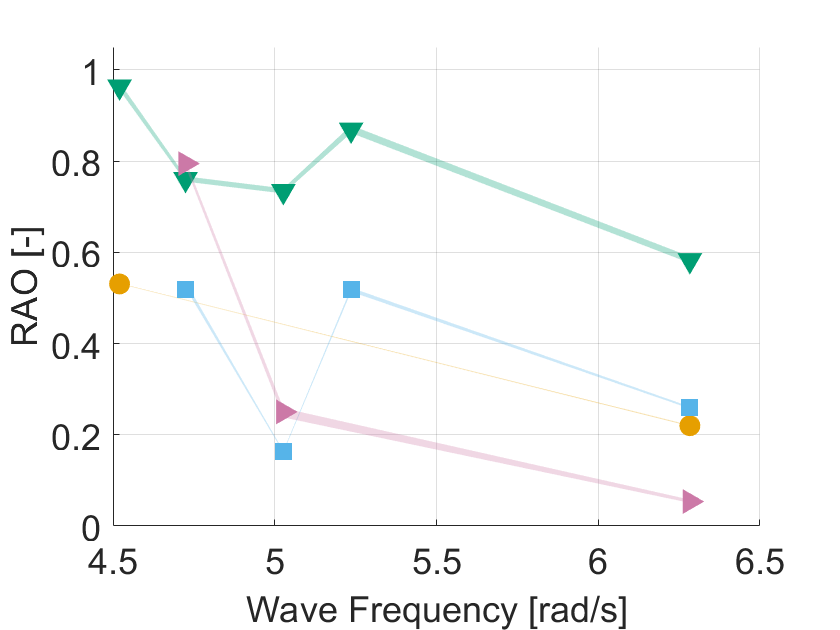}%
}%
\subcaption{Het4b PAWEC4\label{fig:joraowrtA}}
\end{subfigure}
\begin{subfigure}[b]{0.24\columnwidth}
\centering{
  \includegraphics[width=1.0\linewidth]{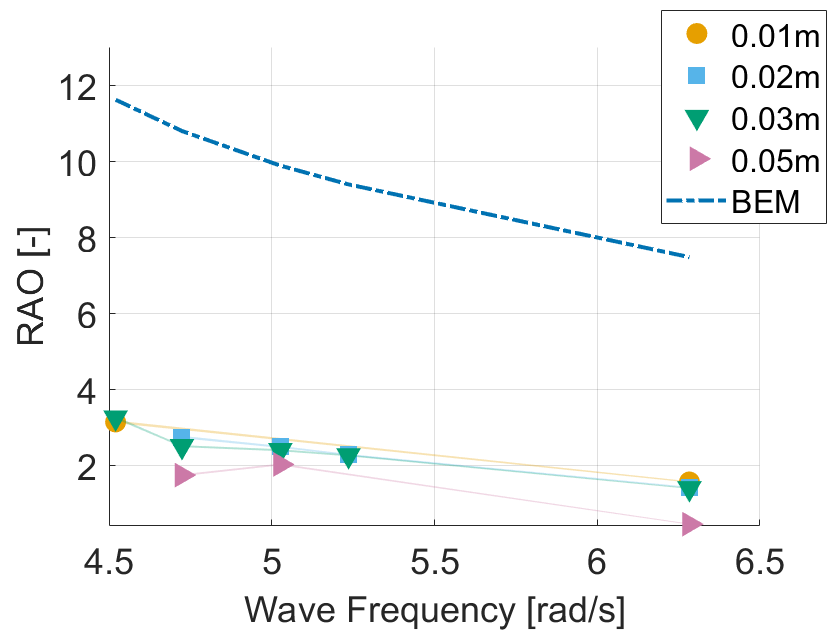}%
}
\subcaption{Het4b OSWEC1\label{fig:virgraobemcomp}}
\end{subfigure}%
\begin{subfigure}[b]{0.24\columnwidth}
\centering{%
\includegraphics[width=1.0\linewidth]{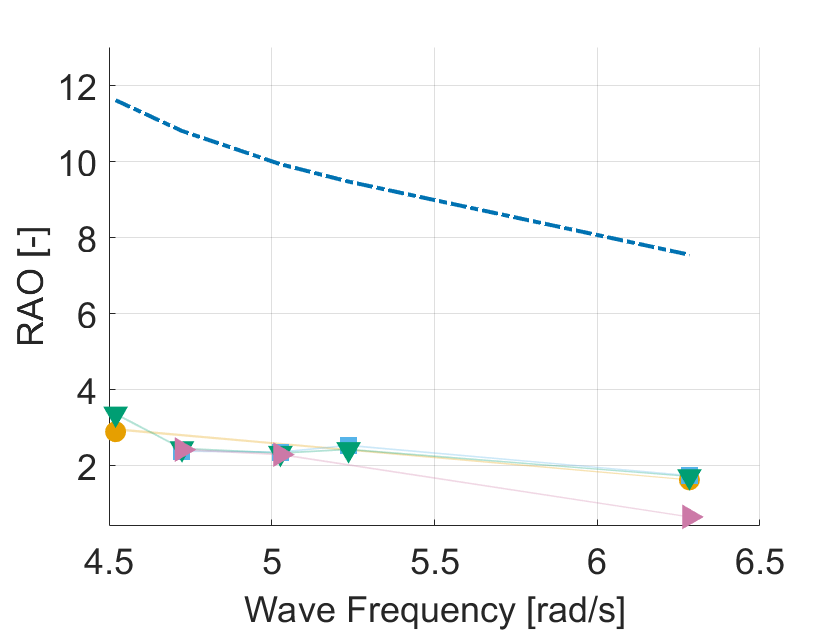}%
}%
\subcaption{Het4b OSWEC2\label{fig:franraobemcomp}}
\end{subfigure}
\begin{subfigure}[b]{0.24\columnwidth}
\centering{%
\includegraphics[width=1.0\linewidth]{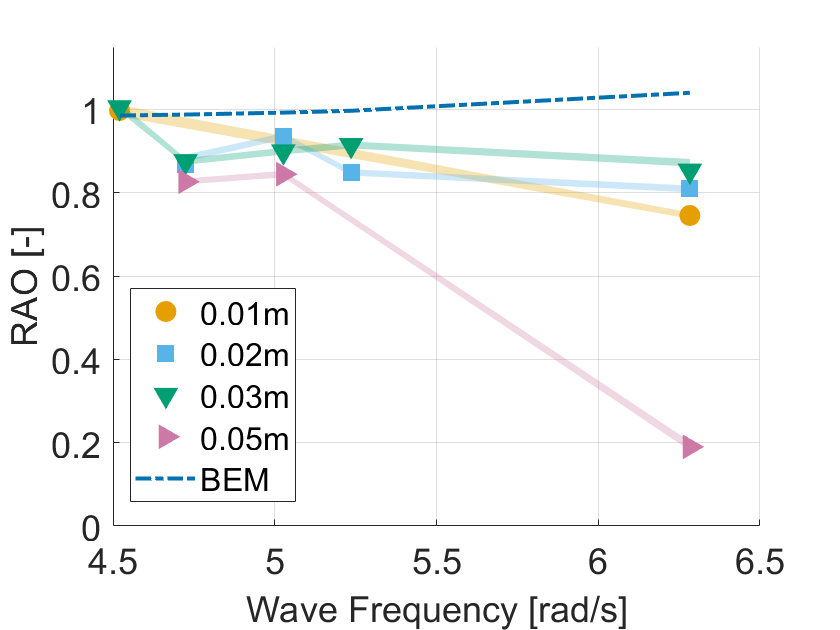}%
}%
\subcaption{Het4b PAWEC3\label{fig:megraobemcomp}}
\end{subfigure}
\begin{subfigure}[b]{0.24\columnwidth}
\centering{%
\includegraphics[width=1.0\linewidth]{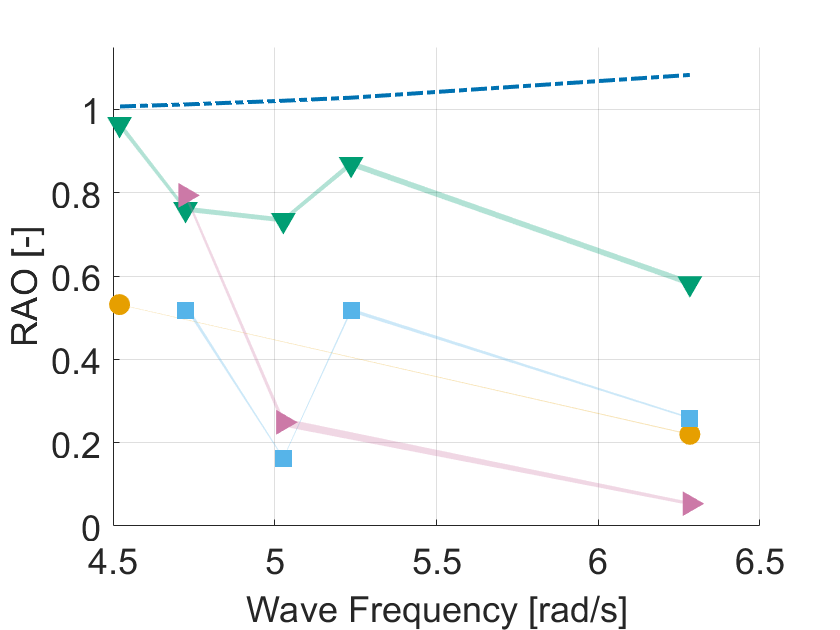}%
}%
\subcaption{Het4b PAWEC4\label{fig:joraobemcomp}}
\end{subfigure}
\caption{(a)-(d) show the $RAO$ of each device in the array for three different wave headings [\textdegree] with respect to wave frequency [rad/s]. The response of the device when in the array overlays the response of the device in isolation, where the isolated performance is shown with dashed lines and unfilled markers. (e)-(h) show the $RAO$ for each device in the array for four different wave amplitudes [m] with respect to wave frequency. (i)-(l) show the same results from (e)-(h), but with the prediction from the BEM solver overlaid as a dashed line. Uncertainty bounds are displayed as semi-transparent lines.}\label{hetRAOs}
\end{figure}
\begin{figure}
    \begin{subfigure}[b]{0.24\columnwidth}
        \centering{\includegraphics[width=1.0\linewidth]{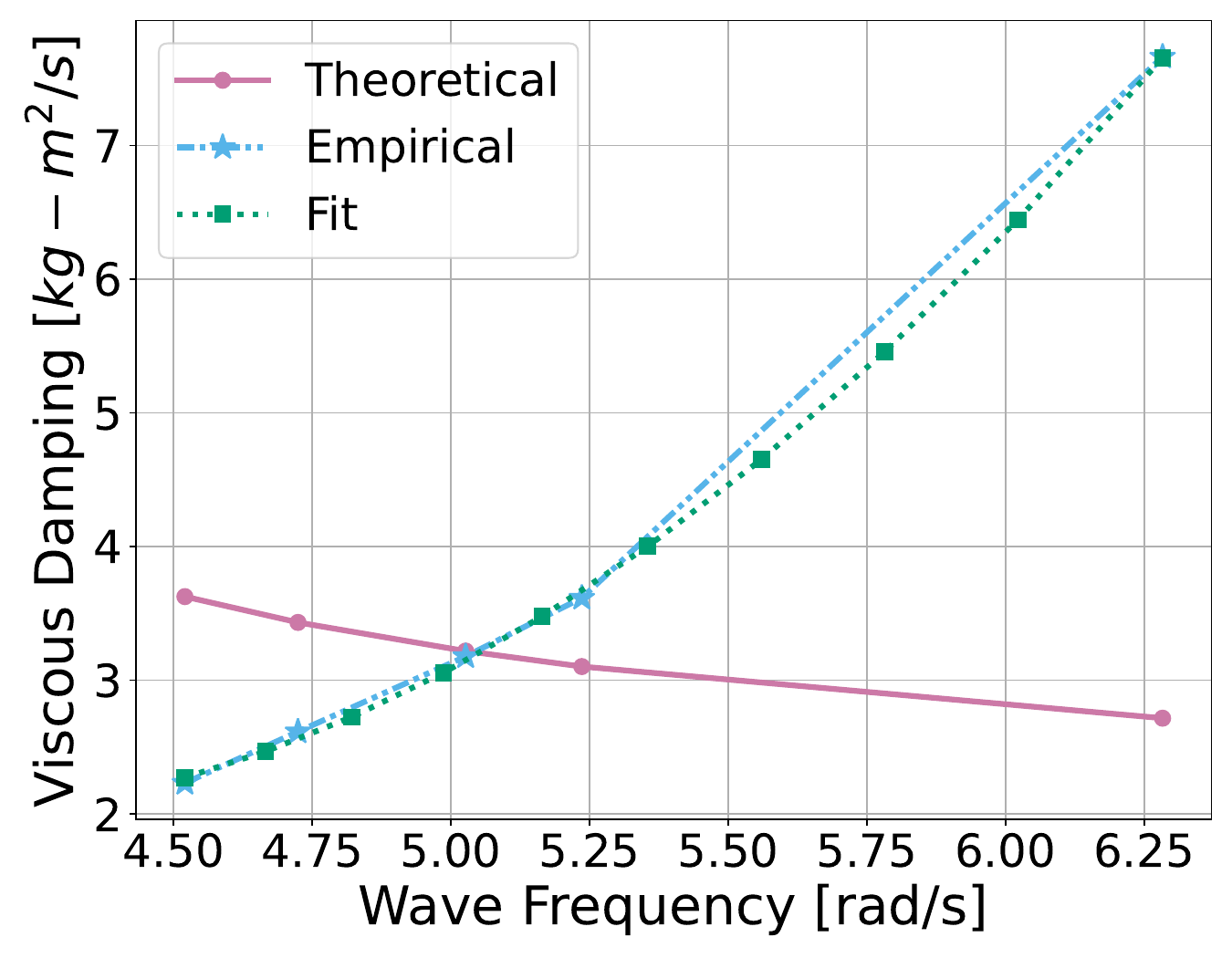}}
        \subcaption{OSWEC $|B_{viscous}|$ \label{viscmag}}
    \end{subfigure}
    \hfill
    \begin{subfigure}[b]{0.24\columnwidth}
        \centering{\includegraphics[width=1.0\linewidth]{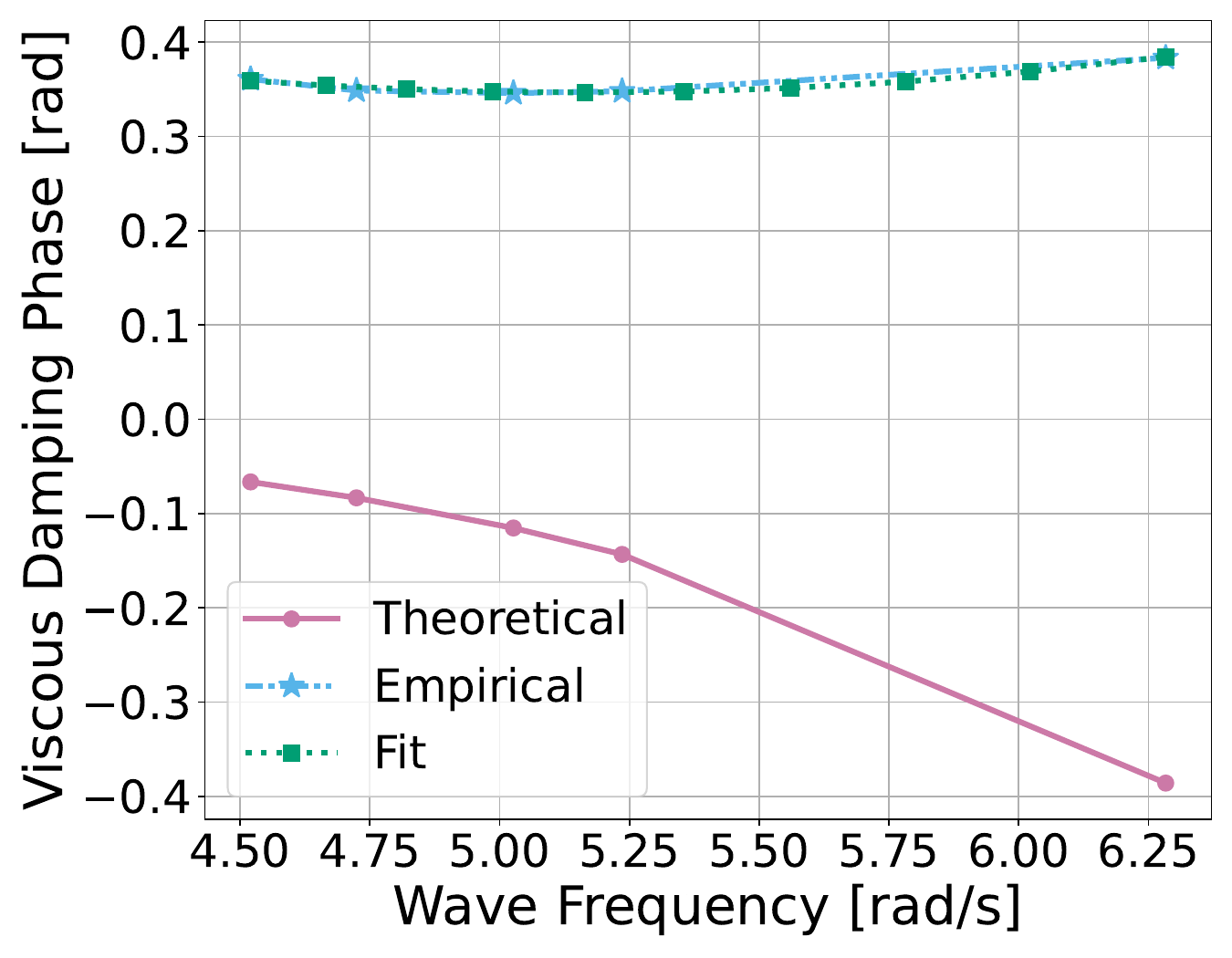}}
    \caption{OSWEC $\angle B_{viscous}$\label{viscphase}}
    \end{subfigure}
    \hfill
    \begin{subfigure}[b]{0.24\columnwidth}
        \centering{\includegraphics[width=1.0\linewidth]{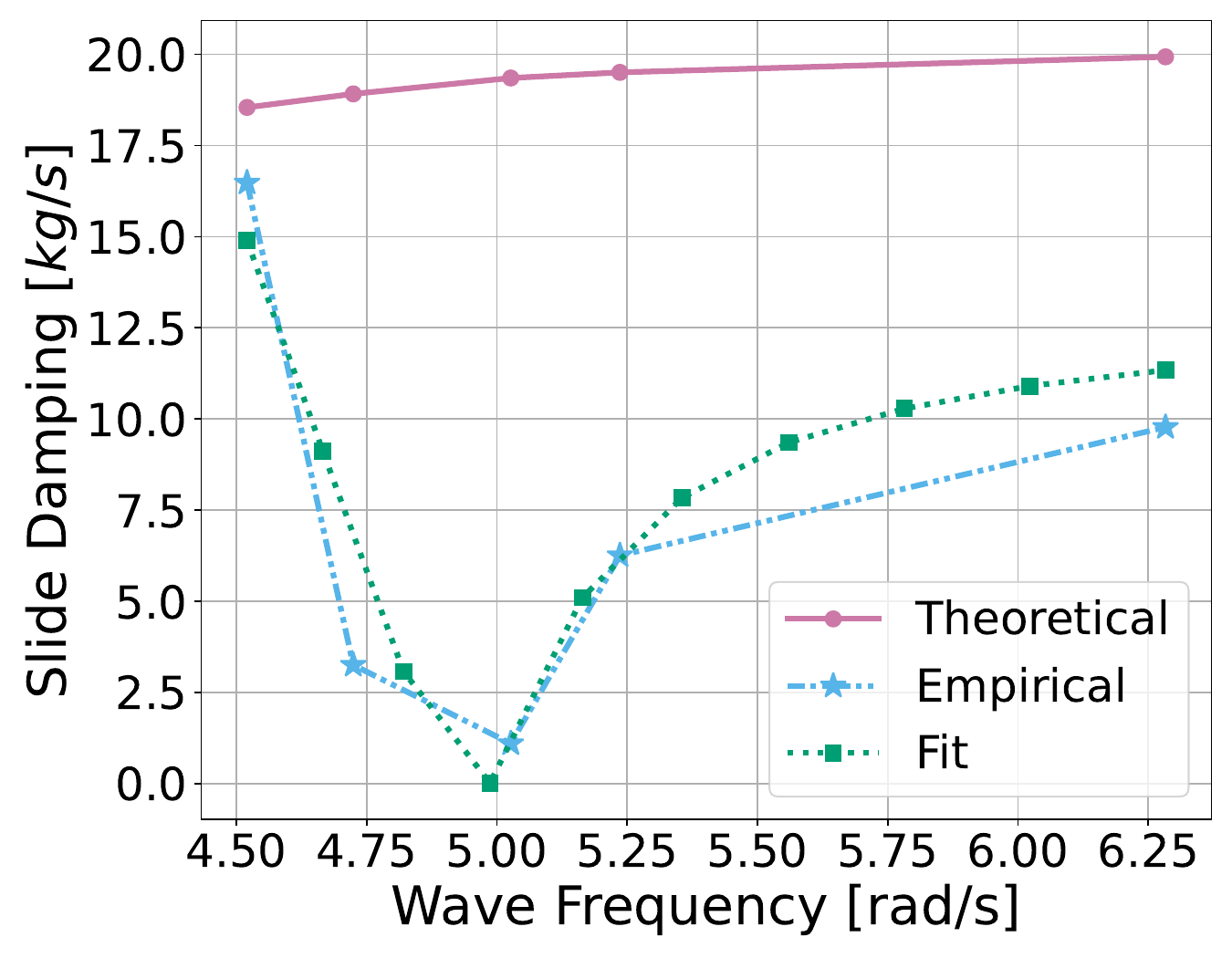}}
        \subcaption{PAWEC $|B_{slide}|$\label{slidemagnitude}}
    \end{subfigure}
    \hfill
    \begin{subfigure}[b]{0.24\columnwidth}
        \centering{\includegraphics[width=1.0\linewidth]{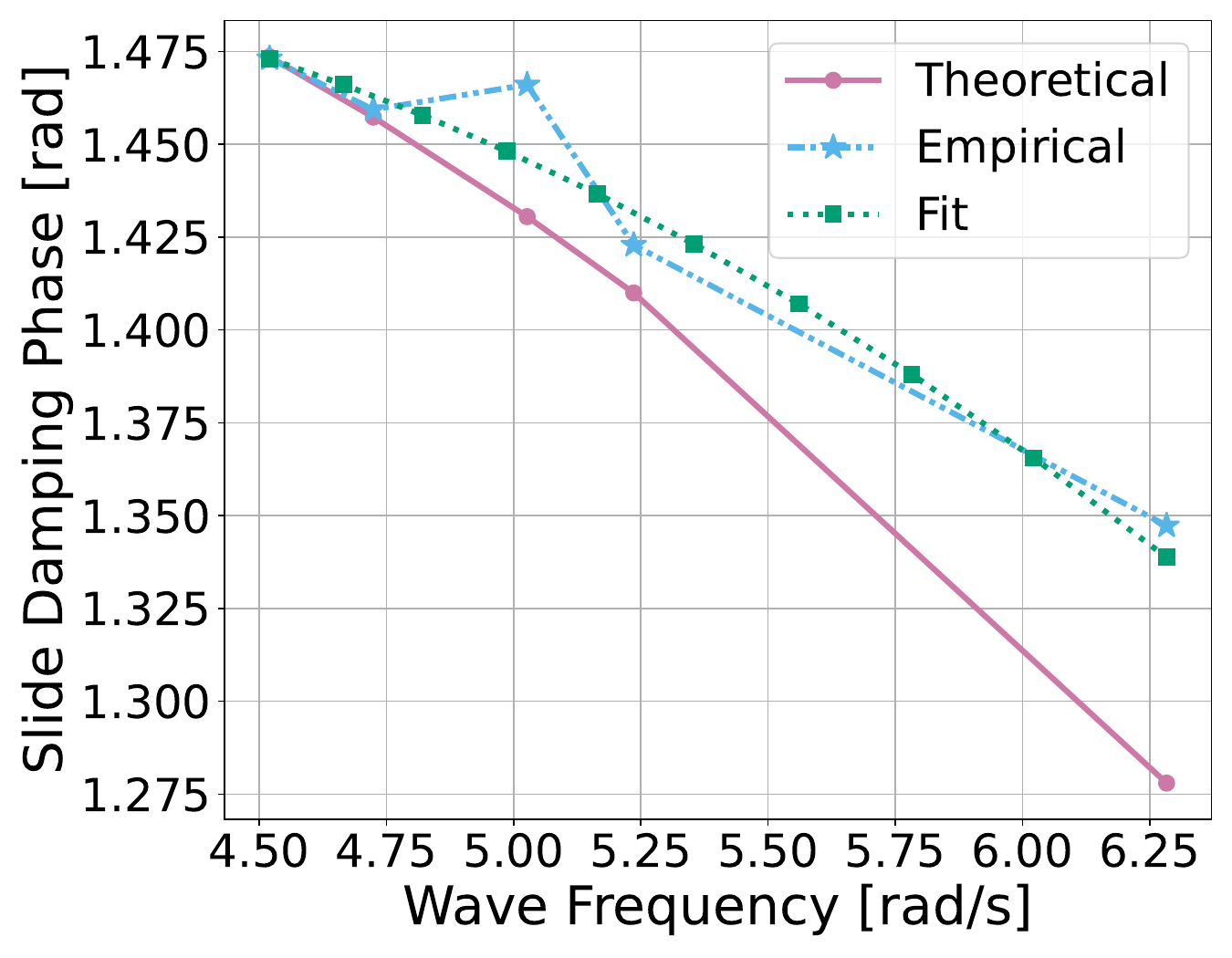}}
        \subcaption{PAWEC $\angle B_{slide}$\label{slidephase}}
    \end{subfigure}
    \caption{(a-b) Viscous friction and (c-d) sliding friction damping coefficients for the isolated OSWEC and PAWEC, respectively.}
    \label{fig:friction_compare}
\end{figure}

\subsection{Hydrodynamics}

\subsubsection*{Isolated device response}

The hydrodynamic response of the individual WEC devices was first evaluated in isolation in order to establish a baseline for comparison with their performance in the array. The $RAOs$ for the isolated OSWEC and PAWECs are shown in Figs.~\ref{homos1rao}-\ref{fig:hompa4}. In these figures, the isolated device responses are shown using dashed lines with unfilled markers, while the responses of the same devices within the array are shown using filled markers with semi-transparent uncertainty bounds. 

Overall, the PAWEC response remains comparatively stable across the tested wave frequency range, whereas the OSWECs response varies more strongly with frequency. This complementary behavior to motivates the use of heterogeneous configurations, where different device architectures may capture energy across a broader range of the wave spectrum.

The experimental and numerical results are presented at the tank-scale. This led to a crucial finding about the validity of Froude scaling OSWECs in BEM. As is shown in Fig. \ref{fig:OS_multiscale}, the BEM-predicted response varies across Froude scales. This does not occur for the PAWEC, and should not occur if the device geometry is conducive with Froude similarity laws. This BEM behavior was also observed in Wills et al. \cite{willsOSWEC} for their 1:18 scale OSWEC device. Though Froude scaling is potentially invalid for OSWECs, it can be seen that the shape of the BEM response curve at the 1:50 scale very closely matches the experimental response curve (also at the 1:50 scale). This indicates that BEM is capturing the proper response curve shape when modeling the device at its physical scale, thus the 1:50 scale BEM model is used for comparison for the remainder of the results. This is consistent with \citet{Mi-2024-22547} in their comparison of 1:10 OSWEC experimental data to BEM predictions. They conducted their BEM model comparisons at the 1:10 scale, seeing better agreement in their hydrodynamic coefficients (generally <12\% error) in the scaled BEM model. We also provide the BEM full-scale model result of hydrodynamic coefficient prediction scaled down to tank-scale to highlight where scaling issues are most impactful.



\subsubsection*{Homogeneous array response}
Homogeneous versions of configuration 4b were also tested in order to evaluate array interaction effects for each device architecture independently. Two configurations were deployed: an array consisting of entirely of OSWECs and an array consisting entirely of PAWECs. In both cases, the device positions and orientations matched those in the heterogeneous configuration. The resulting device $RAOs$ are shown in Figs.~\ref{homos1rao}-\ref{fig:hompa4}. 

Overall, the homogeneous OSWEC array maintains a performance level similar to  isolated operation, with modest gains and losses depending on wave conditions. In contrast, the homogeneous PAWEC array experiences more pronounced interaction effects that reduce the performance of multiple devices within the array.

\subsubsection*{Heterogeneous array response}
The device responses for the heterogeneous configuration 4b (see Fig. \ref{finalconfiglayouts}) are shown in Figs. \ref{os1rao}-\ref{fig:joraowrtA}.

The OSWECs exhibit relatively small changes in performance compared with their homogeneous-array counterparts. Aside from slight variations, the OSWEC $RAO$ curves largely retain the shape of the isolated-device response, indicating their hydrodynamic behavior is only moderately influenced by the heterogeneous array configuration.


The PAWECs exhibit a more pronounced response to the heterogeneous arrangement. The PAWEC in position~3 shows a flattening of the $RAO$ curve across wave frequencies and headings, producing a more stable response than observed in the homogeneous configuration. In addition, its performance improves relative to the homogeneous PAWEC array. The PAWEC in position~4 demonstrates the most significant improvement, with higher and more consistent $RAO$ values compared with its performance in the homogeneous configuration. These results indicate the heterogeneous array configuration particularly benefits the PAWECs.

Nonlinearities in device motion with respect to wave amplitude were investigated (see Figs.~\ref{fig:virgraowrtA}-\ref{fig:joraowrtA}). If the system behaves linearly, $RAO$ curves should collapse for different wave amplitudes. The $RAO$ curves mostly collapse, sans the 0.05~m amplitude case. This identifies the threshold for nonlinear behavior with respect to wave amplitude. The response of the PAWEC in position~4 shows the largest variability across wave amplitudes. This behavior is likely due to friction in the specific small-scale prototype. 

The experimentally measured $RAO$ responses were compared with the predictions obtained from the BEM model without any frictional correction (see Figs.~\ref{fig:virgraobemcomp}-\ref{fig:joraobemcomp}). For the OSWECs, the model significantly over-predicts motion amplitudes, consistent with comparable BEM-OSWEC validation studies, such as the \citet{Mi-2024-22547} belt driven OSWEC and the novel panel OSWEC by \citet{choinierem}. This excessive over-prediction is partially attributable to neglected viscous damping effects. However, investigation of the individual hydrodynamic coefficients is presented to distinguish between viscous contributions and potential errors in the excitation and radiation force predictions. 

For the PAWECs, the BEM predictions more closely match the experimentally measured values, although a slight over-prediction remains, between <1\% and 14\% and up to 20\% at the fastest wave frequency. This discrepancy at faster wave frequencies is likely related to the BEM assumption of a large wavelength-to-device dimension ratio. Since the wavelength decreases with increasing wave frequency, the wavelength-to-device ratio decreases, beginning to border the bounds of BEM validity. PAWEC4 exhibited larger deviations from the BEM predictions, likely due to increased frictional effects present in that specific small-scale prototype. 
\begin{figure}
    \begin{subfigure}[b]{0.24\columnwidth}
    \centering{
      \includegraphics[width=1.0\linewidth]{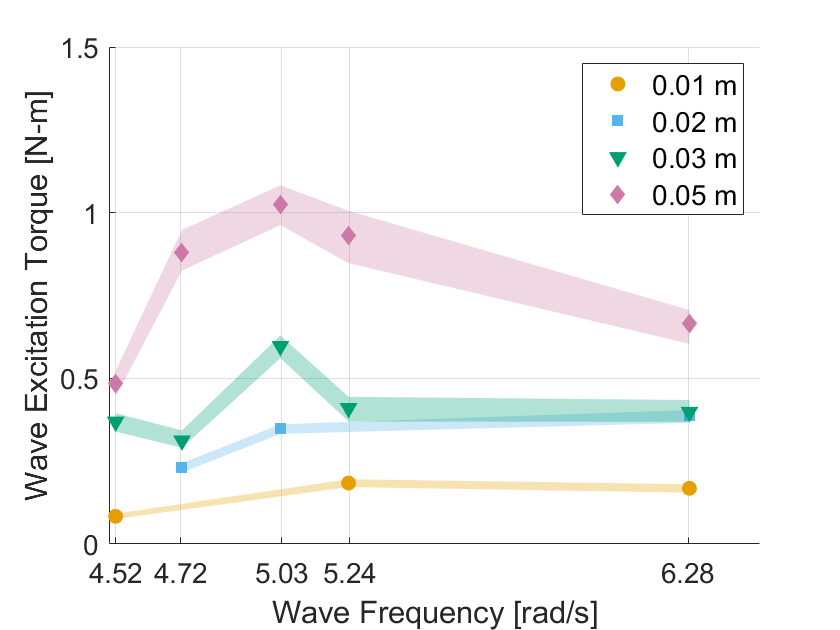}%
    }
    \subcaption{OSWEC1\label{fig:virgforce}}
    \end{subfigure}%
    \begin{subfigure}[b]{0.24\columnwidth}
        \centering{%
        \includegraphics[width=1.0\linewidth]{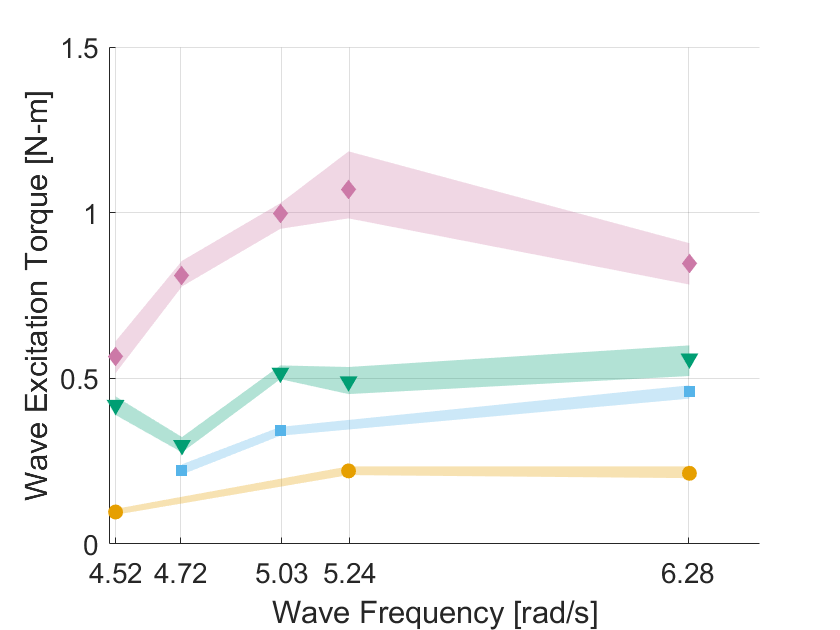}%
        }%
        \subcaption{OSWEC2\label{fig:franforce}}
    \end{subfigure}
    \begin{subfigure}[b]{0.24\columnwidth}
        \centering{%
        \includegraphics[width=1.0\linewidth]{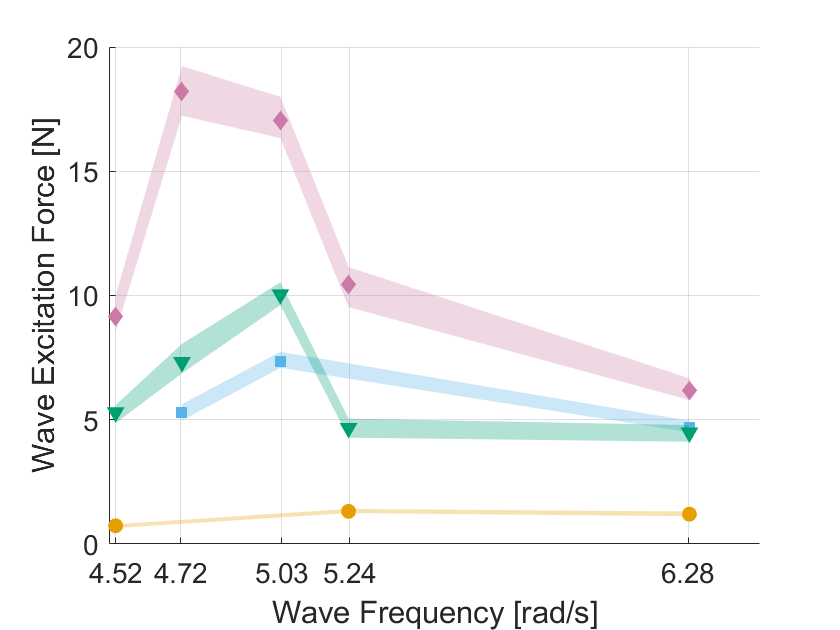}%
        }%
        \subcaption{PAWEC3\label{fig:megforce}}
    \end{subfigure}
    \begin{subfigure}[b]{0.24\columnwidth}
        \centering{%
        \includegraphics[width=1.0\linewidth]{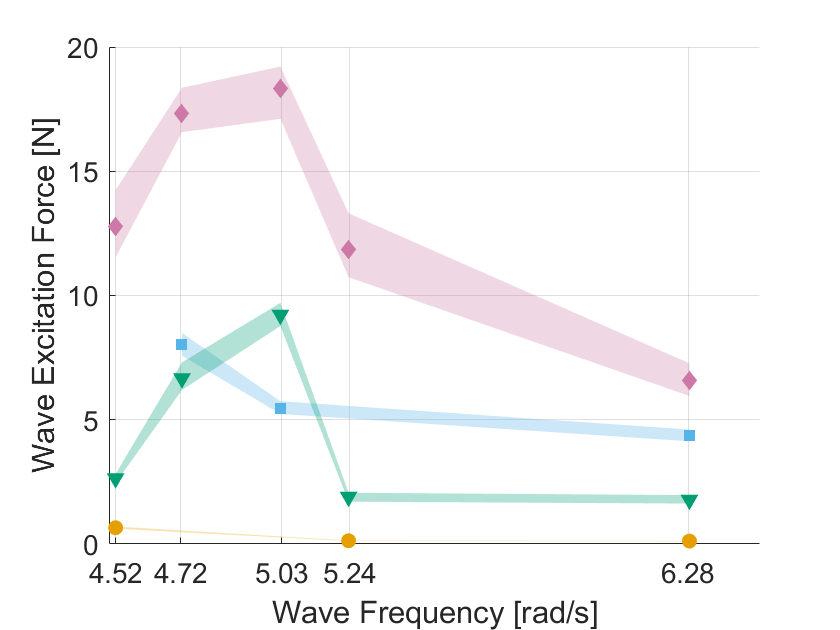}%
        }%
        \subcaption{PAWEC4\label{fig:joforce}}
    \end{subfigure}
    \begin{subfigure}[b]{0.45\columnwidth}
        \centering{\includegraphics[width=1.0\linewidth]{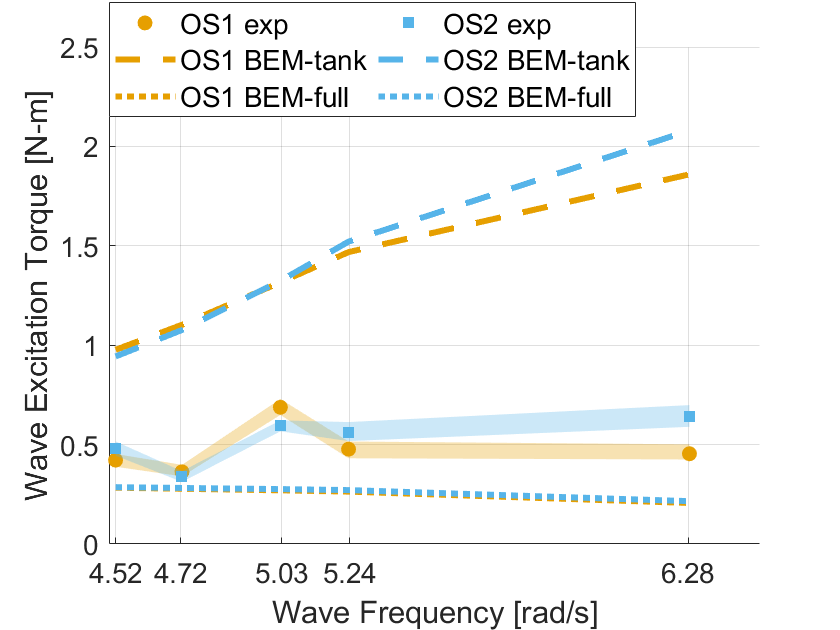}}
        \subcaption{\label{osforceerr}}
    \end{subfigure}
    \hfill
    \begin{subfigure}[b]{0.45\columnwidth}
        \centering{\includegraphics[width=1.0\linewidth]{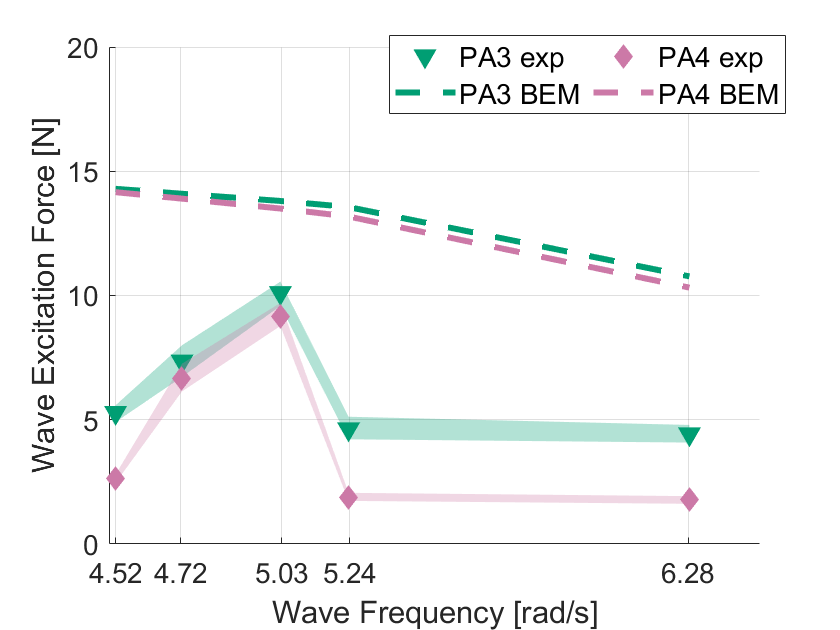}}
        \subcaption{\label{paforceerr}}
    \end{subfigure}
    \caption{(a)-(d) depict the wave excitation torque or force for each WEC in the heterogeneous configuration 4b. Comparison of measured wave excitation (e) torque for the OSWECs (including BEM comparison modeled at tank-scale and modeled at full-scale and scaled down) and (f) force for the PAWECs to the BEM prediction for a wave amplitude of 0.03~m. Shaded bounds indicate measurement uncertainty.}
    \label{fig:forceerror}
\end{figure}
\subsubsection*{Friction}
Empirical estimates of the friction damping coefficients were first obtained from isolated-device free wave excitation tests. The measured $RAO$ responses were compared with the corresponding BEM predictions, and the discrepancy between the two was attributed to additional damping introduced by friction. This discrepancy was represented as an empirical friction damping coefficient, and second-order polynomial fits were obtained from the resulting data. For the PAWEC case, however, a rational function fit was required, because the second-order polynomial produced a poor $R^2$ value.

For the OSWECs, the viscous damping model does not accurately predict the magnitude of the damping term, as shown in Fig.~\ref{viscmag}. The theoretical model predicts a trend opposite to that observed experimentally, likely because the model assumes viscous damping is proportional to the square of the device oscillation amplitude (see Eq.~\ref{bviscousEQ}), whereas the experimental results indicate that the effective viscous damping increases as the oscillation amplitude decreases. This could be attributed to the Lorentz linearization method, and an alternate method may be required in future work to appropriately model viscous damping. Additionally, the predicted phase values show greater sensitivity to wave frequency than is observed experimentally, shown in Fig.~\ref{viscphase}, while the sign of the theoretical phase is opposite that of experimental results. 

For the PAWECs, the sliding friction model provides a more accurate prediction of the phase of the sliding friction force. A comparison between the theoretical prediction, empirical measurements, and fitted empirical model for an isolated PAWEC is shown in Fig.~\ref{slidephase}. However, the sliding friction formulation over-predicts the magnitude of the damping coefficient, as illustrated in Fig.~\ref{slidemagnitude}. This discrepancy may be related to the BEM solver over-predicting the surge excitation force. However, discrepancies remain at lower wave frequencies, suggesting that additional physical processes may not be captured by the current friction model or that the BEM-surge prediction contains frequency-dependent errors.

\subsubsection*{Wave excitation force}
Experimental measurements of excitation force are shown in Figs.~\ref{fig:virgforce}-\ref{fig:joforce}. For the OSWECs, the excitation torque about the hinge is obtained directly from the measured horizontal restraint force and the known hinge-to-load-cell lever arm (the device's draft and window height). Because the flap is rigid, this moment balance inherently accounts for the full distributed wave loading, including the non-zero dynamic pressure at the lower edge. The line of action of the linear dynamic-pressure resultant force lies approximately 0.0807~m below the free surface (\char`\~44\% of the draft), varying by only \char`\~2.5\% across the tested frequency range). However, the reported OSWEC excitation torque does not rely on any assumption regarding the line of action or spatial distribution of the wave load.

The PAWEC measurements correspond to the heave excitation force. Their excitation force curve closely resembles the shape of the isolated-device $RAO$ curve. This suggests that deviations in device response within the array are primarily influenced by radiation interactions between devices rather than changes in the excitation forcing itself. 


The wave excitation forces predicted by the BEM model were compared with the experimentally measured values for an incident wave amplitude of 0.03~m, as shown in Fig.~\ref{fig:forceerror}. For the OSWECs, large discrepancies are observed at higher frequencies when modeled in BEM at tank-scale, with the prediction improving for wave frequencies less than approximately 5.03~rad/s. When modeled at full-scale and scaled down, the excitation torque predictions are closer to the measured values, but largely underpredict torque magnitude. For the PAWECs, the BEM-predicted heave excitation force is over-predicted at all investigated frequencies, with the closest agreement between model and experiments at a frequency of approximately 5.03~rad/s.

\begin{figure}
\begin{subfigure}[b]{0.45\columnwidth}
\centering{%
\includegraphics[width=1.0\linewidth]{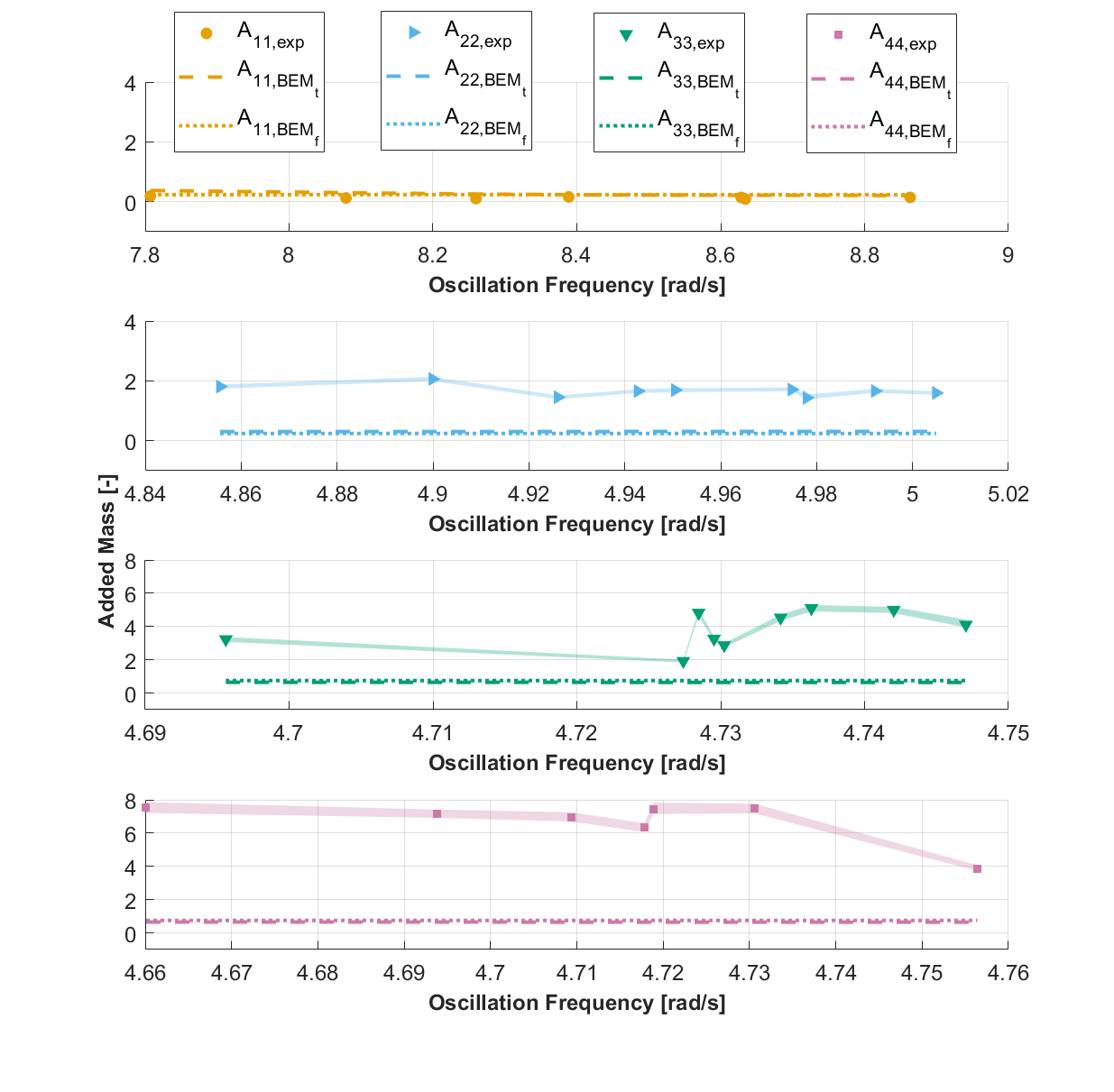}%
}%
\subcaption{Added Mass Diagonal Terms\label{fig:adddiag}}
\end{subfigure}
\hfill
\begin{subfigure}[b]{0.45\columnwidth}
\centering{%
\includegraphics[width=0.92\linewidth]{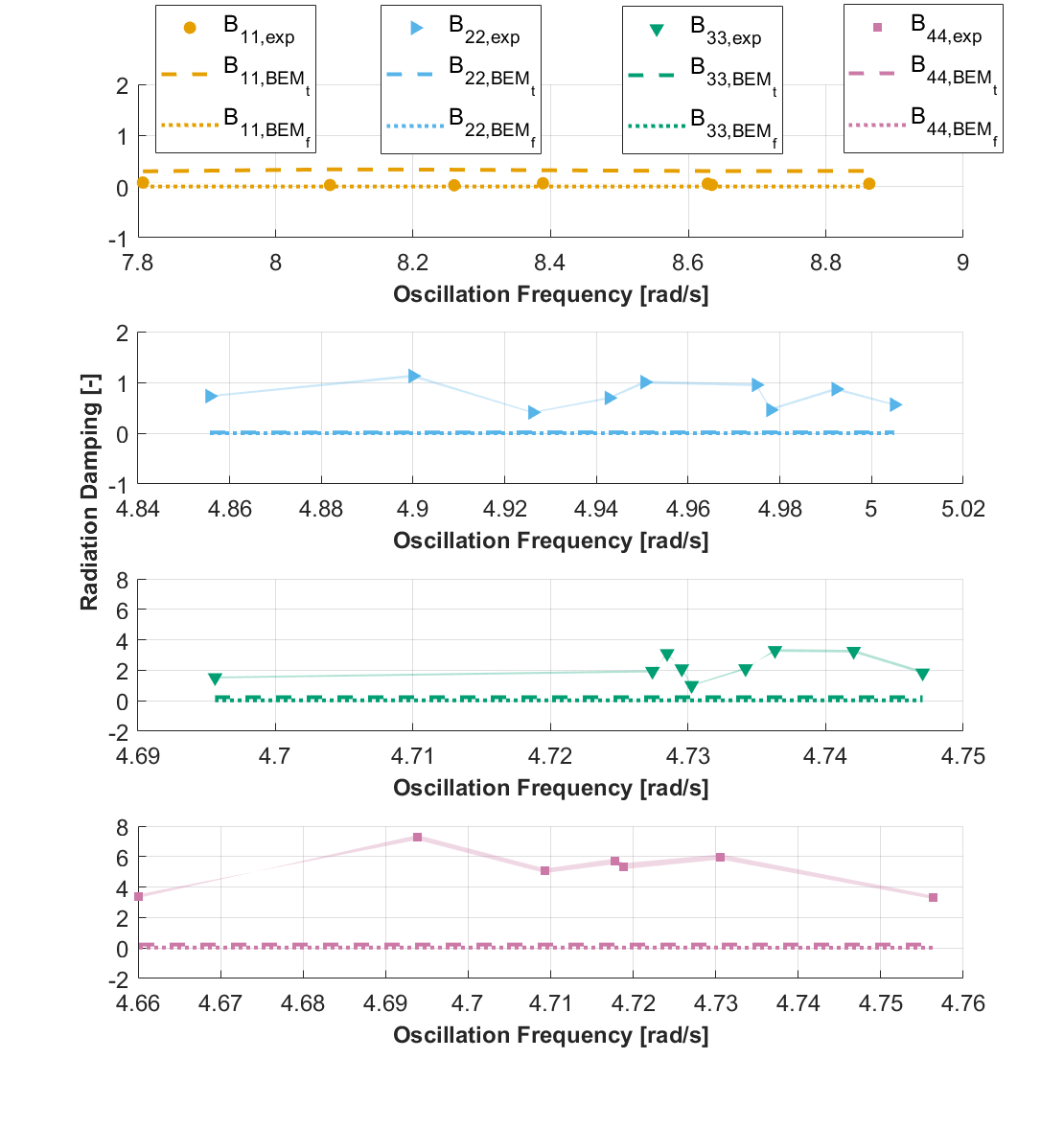}%
}%
\subcaption{Radiation Damping Diagonal Terms\label{fig:dampdiag}}
\end{subfigure}
\caption{Diagonal terms of the multi-body (a) added mass matrix and (b) radiation damping matrix with respect to oscillation frequency determined from experimental data. $A_{11}$ and $A_{22}$ indicate the self-imposed added mass in pitch for OSWECs 1 and 2, respectively. $A_{33}$ and $A_{44}$ are the self-imposed added mass in heave for PAWECS 3 and 4, respectively. $B_{11}$ and $B_{22}$ indicate the self-imposed radiation damping in pitch for OSWECs 1 and 2, respectively. $B_{33}$ and $B_{44}$ are the self-imposed radiation damping in heave for PAWECS 3 and 4, respectively. Transparent lines indicate propagated error, dashed lines indicate the BEM prediction at tank-scale (BEM$_t$), and the dotted lines indicate the scaled-down BEM prediction when modeled at full-scale (BEM$_f$).\label{alldiagonals}}
\end{figure}
\subsubsection*{Radiation force matrix}
Forced oscillation experiments were performed to estimate the radiation force matrix describing hydrodynamic interactions between devices in the array. During these experiments, however, it was not possible to achieve identical oscillation frequencies and amplitudes for all devices. This was due to several factors, including slight deviations in each generator system and different friction levels in each prototype. As a result, the full radiation force matrix could not be resolved at a single common frequency. 

However, the results from these experiments are still invaluable for model comparisons. As one device oscillates while the others are fixed, the measured force values correspond to one column of the added mass and damping matrices (e.g., if device 1 is oscillating, $A_{11}(\omega_1)$, $A_{21}(\omega_1)$, $A_{31}(\omega_1)$, and $A_{41}(\omega_1)$ can all be measured and computed). As these interaction terms represent the force of one oscillating device on the other fixed devices, these matrix columns are inherently isolated. These matrix columns can be directly computed and extracted from the BEM simulation for comparison to the experimentally determined values on a frequency-by-frequency basis. These matrix columns are not combined for different oscillation frequencies to form the full matrix, and no cross-frequency assembly of experimental terms ever feeds a response prediction. 

Experimental quantification of radiation interaction terms in WEC arrays is relatively limited in the literature. \citet{NADER2017109} identified interaction impedance terms for two PAWEC devices following a similar experimental procedure as is described in this report. In the present study, however, the array consists of four devices with two distinct WEC architectures. This introduced additional challenges in achieving consistent forcing conditions and resolving the full radiation interaction matrix. 

Despite this limitation, the diagonal components of the added mass and radiation damping matrices were computed, non-dimensionalized, and reported in Fig.~\ref{alldiagonals}. For added mass, values are non-dimensionalized using the mass or mass moment of inertia of a sphere with the same radius as the devices. For radiation damping, the same procedure is followed, but the terms are additionally divided by the oscillation frequency. The BEM predictions of the diagonal terms are also shown for comparison, modeled at both tank- and full-scale. The added mass and damping diagonal coefficients are not highly sensitive to the aforementioned scaling issues. Additional information on these experiments can be found in Appendix \ref{forcedoscsupp}.

For OSWEC1, the BEM predictions agree reasonably well with the experimental results, with a slight over-prediction of radiation damping. For the remaining three devices, the BEM model consistently under-predicts the added mass values. One possible explanation is friction within the individual PTO systems, which must remain engaged during the forced tests in order to force the devices to oscillate at specified frequencies for a sufficient period of time.

\begin{figure}
    \begin{subfigure}[b]{0.24\columnwidth}
        \centering{\includegraphics[width=1.0\linewidth]{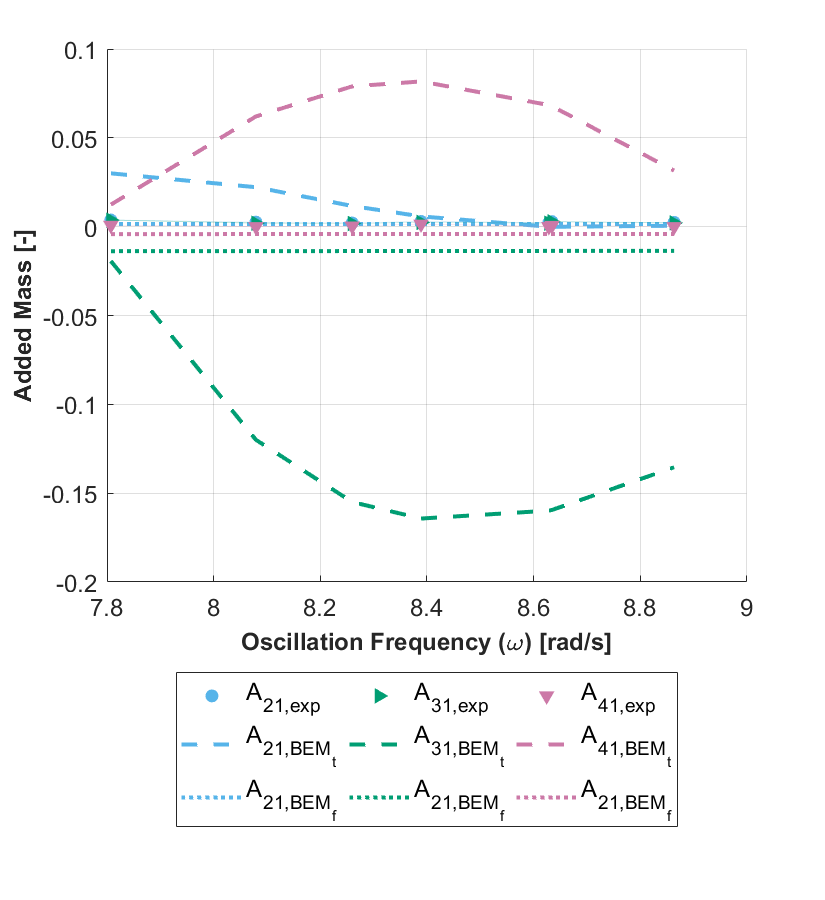}}
        \subcaption{\label{columnone}}
    \end{subfigure}
    \begin{subfigure}[b]{0.24\columnwidth}
        \centering{\includegraphics[width=1.0\linewidth]{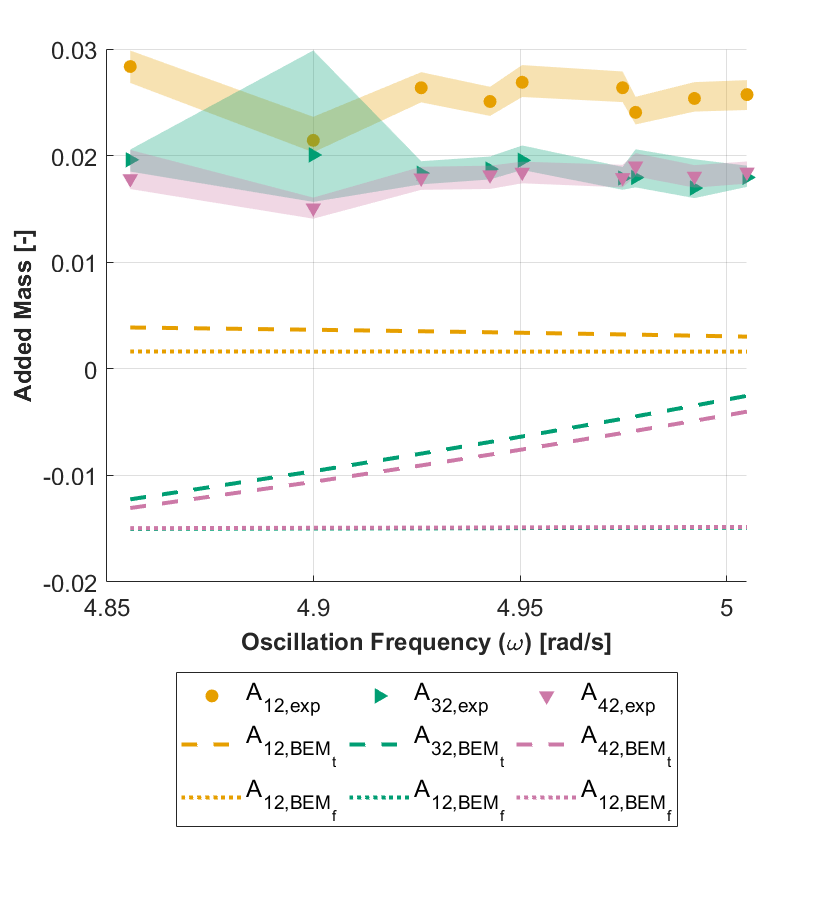}}
    \caption{\label{columntwo}}
    \end{subfigure}
    \begin{subfigure}[b]{0.24\columnwidth}
        \centering{\includegraphics[width=1.0\linewidth]{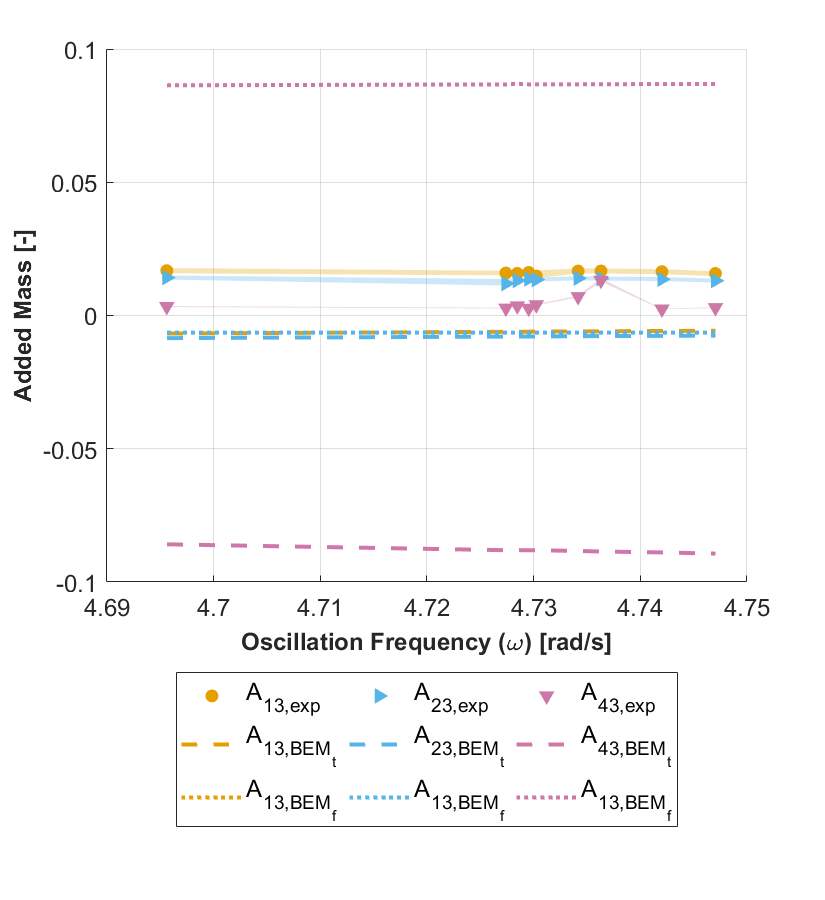}}
        \subcaption{\label{columnthree}}
    \end{subfigure}
    \begin{subfigure}[b]{0.24\columnwidth}
        \centering{\includegraphics[width=1.0\linewidth]{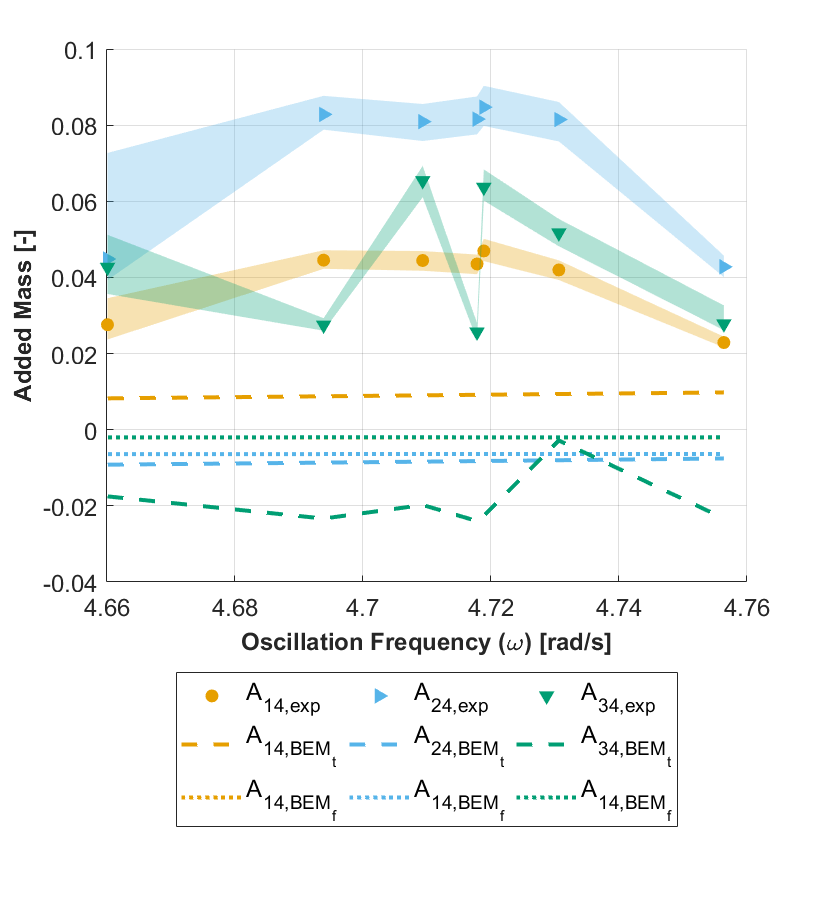}}
        \subcaption{\label{columnfour}}
    \end{subfigure}
    \begin{subfigure}[b]{0.24\columnwidth}
        \centering{\includegraphics[width=1.0\linewidth]{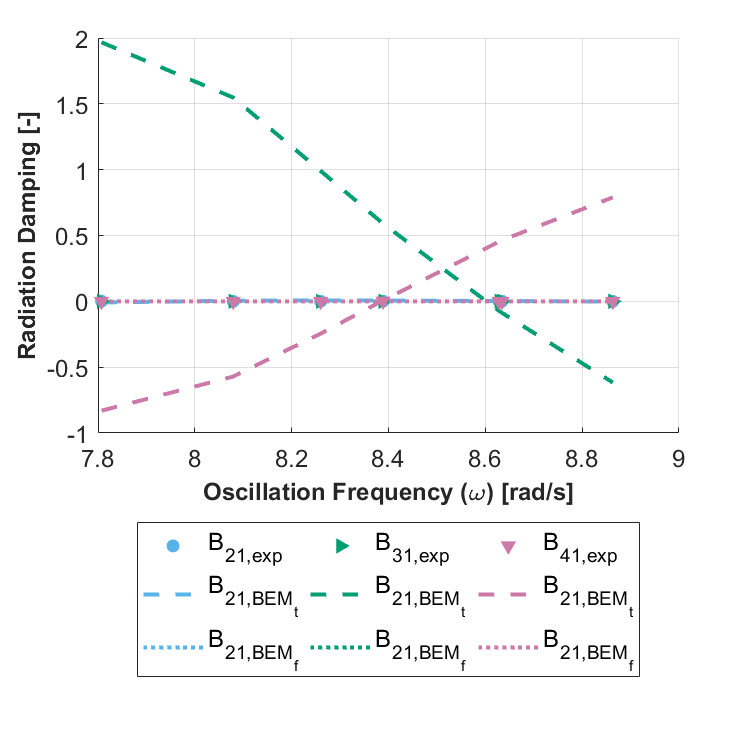}}
        \subcaption{\label{columnonedamp}}
    \end{subfigure}
    \begin{subfigure}[b]{0.24\columnwidth}
        \centering{\includegraphics[width=1.0\linewidth]{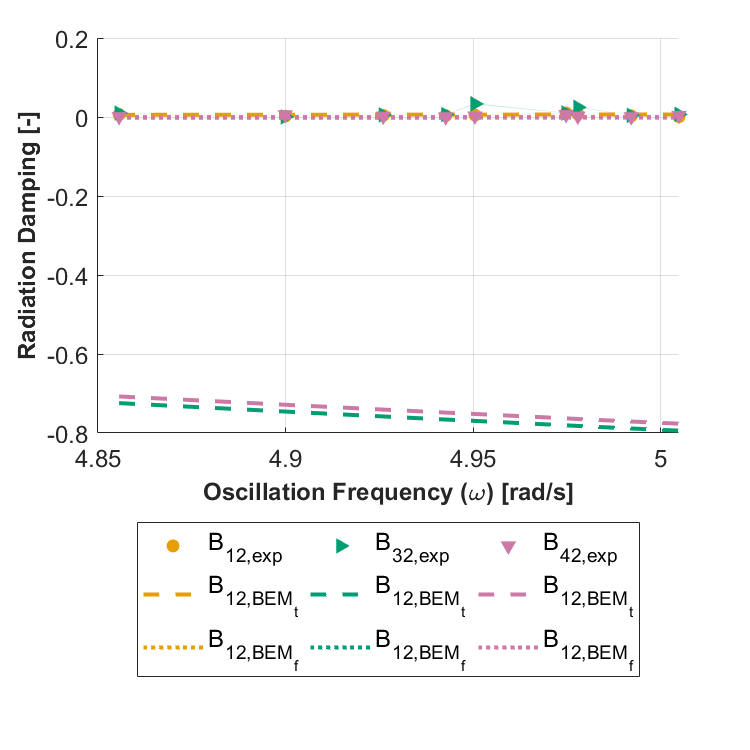}}
    \caption{\label{columntwodamp}}
    \end{subfigure}
    \begin{subfigure}[b]{0.24\columnwidth}
        \centering{\includegraphics[width=1.0\linewidth]{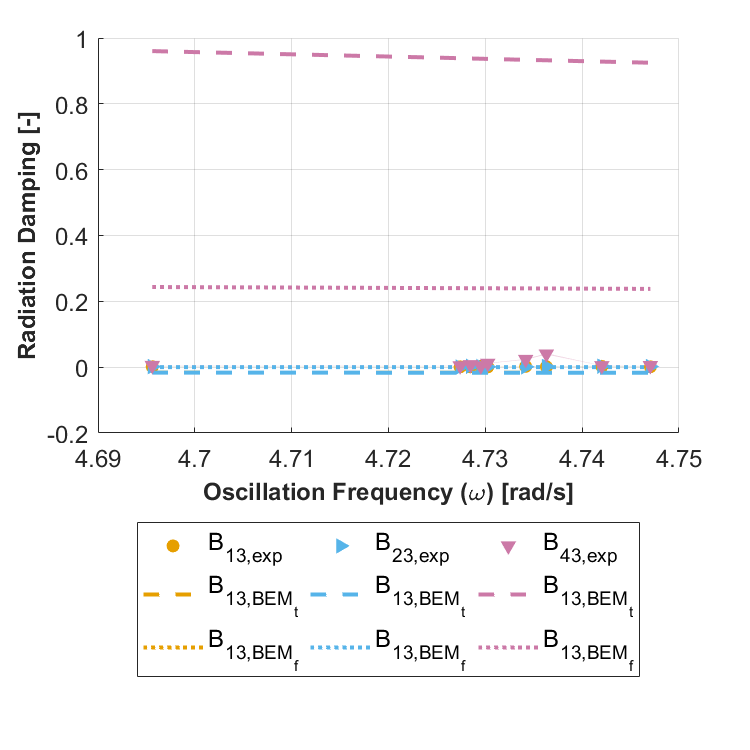}}
        \subcaption{\label{columnthreedamp}}
    \end{subfigure}
    \begin{subfigure}[b]{0.24\columnwidth}
        \centering{\includegraphics[width=1.0\linewidth]{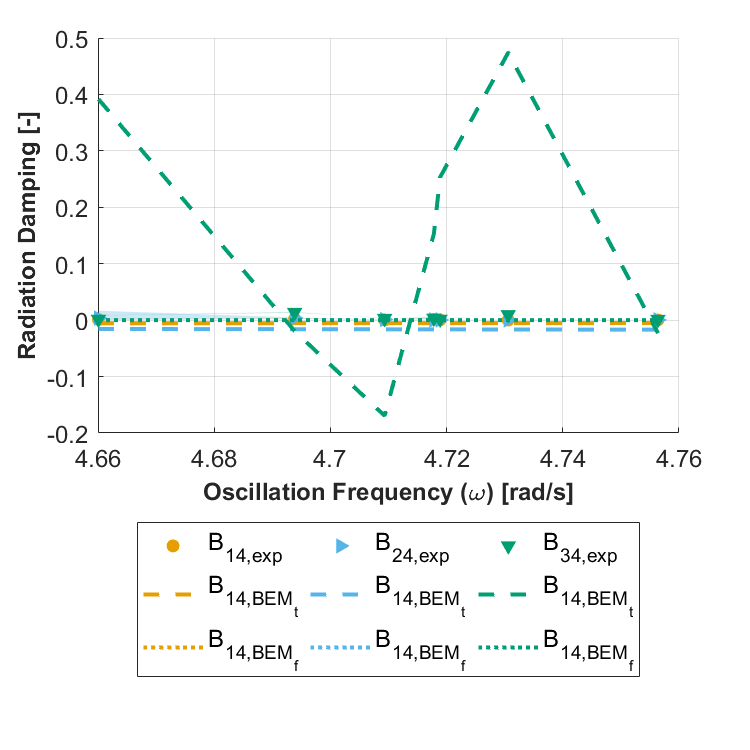}}
        \subcaption{\label{columnfourdamp}}
    \end{subfigure}
    \caption{(a)-(d) Non-dimensionalized off-diagonal components of the added mass matrix with respect to frequency. (e)-(h) Non-dimensionalized off-diagonal components of the radiation damping matrix with respect to frequency. Transparent lines indicate propagated uncertainty within 95\% confidence intervals of the measured data and dashed lines indicate the BEM predicted values.}
    \label{fig:addedmassdamping_offdiagonals}
\end{figure}

The experimentally measured values off-diagonal added mass and radiation damping terms, along with their corresponding BEM predictions, are presented in Fig.~\ref{fig:addedmassdamping_offdiagonals}. In most cases, the BEM model at tank-scale poorly predicts the magnitude of these interaction terms, indicating significant discrepancies between the potential-flow model and the experimentally observed hydrodynamic coupling between devices. A sensitivity to scaling is observed in the off-diagonal terms, where the full-scale BEM model and tank-scale do not match when non-dimensionalized.

\begin{figure}
    \begin{subfigure}[b]{0.30\columnwidth}
        \centering{\includegraphics[width=1.0\linewidth]{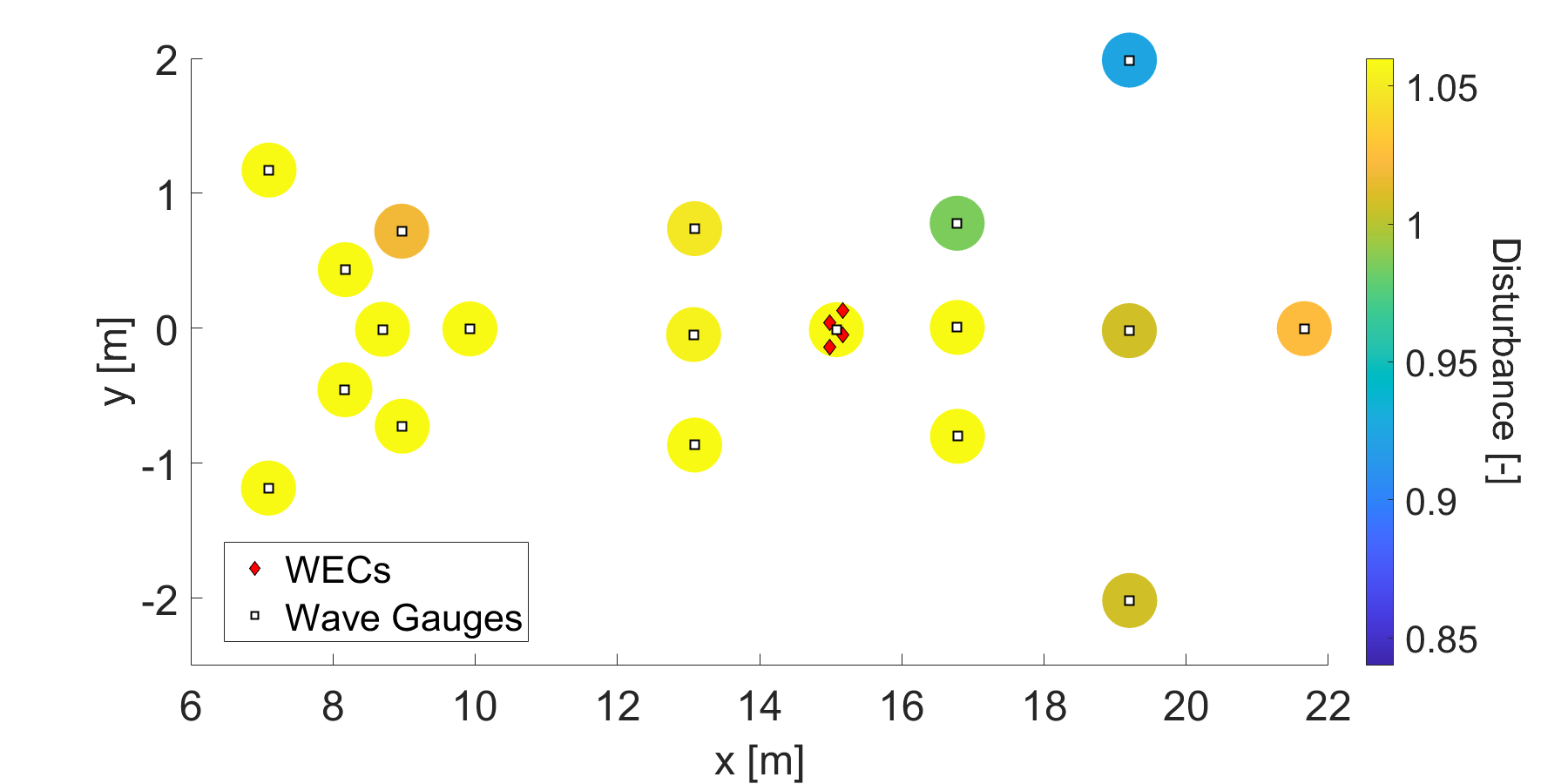}}
        \subcaption{Radiated, Diffracted, and Incident\label{fig:sumtotfield}}
    \end{subfigure}
    \hfill
    \begin{subfigure}[b]{0.30\columnwidth}
        \centering{\includegraphics[width=1.0\linewidth]{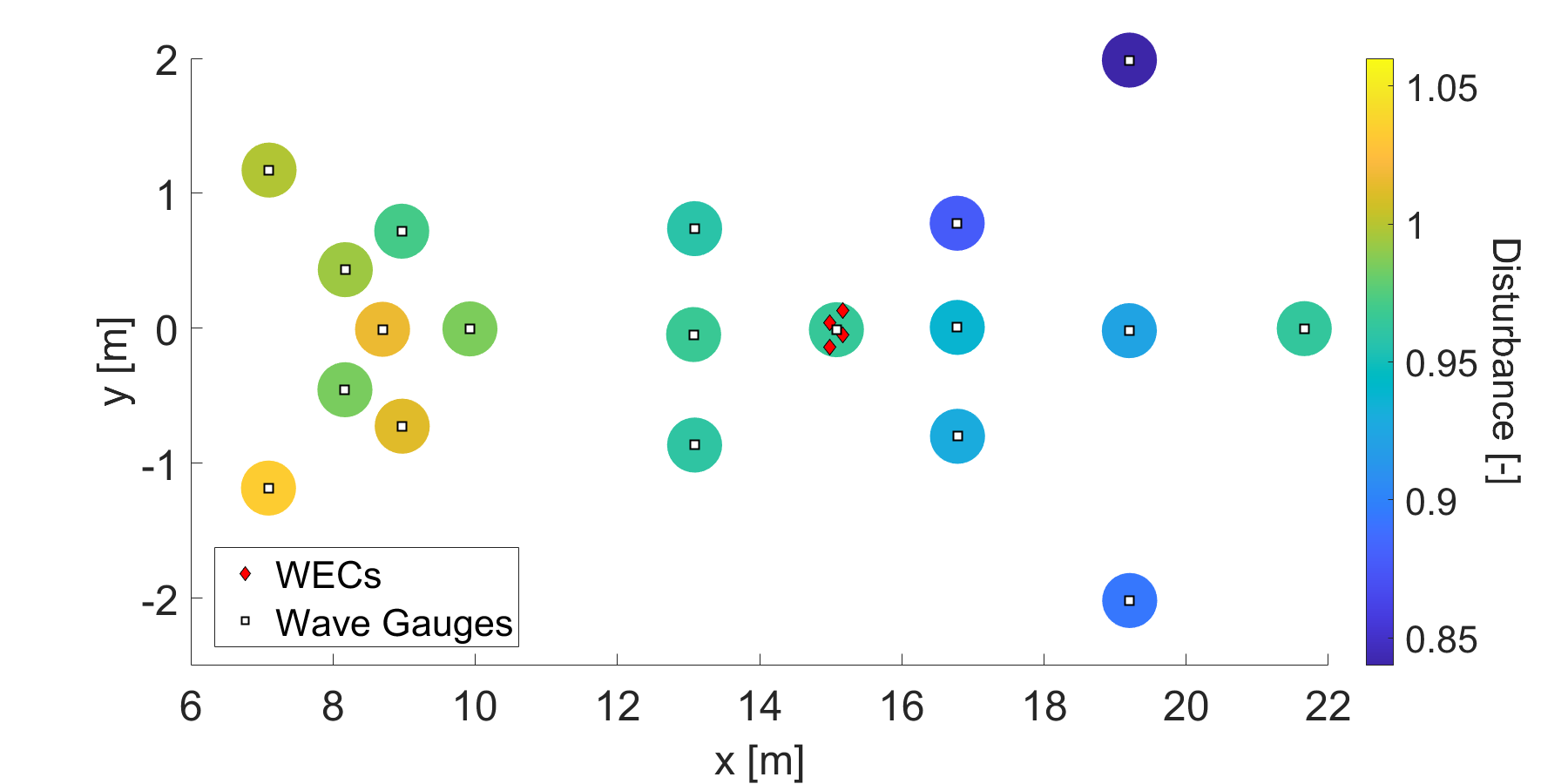}}
        \subcaption{Actual Total Field, PTO Engaged\label{fig:totalPTO}}
    \end{subfigure}
    \hfill
    \begin{subfigure}[b]{0.30\columnwidth}
        \centering{\includegraphics[width=1.0\linewidth]{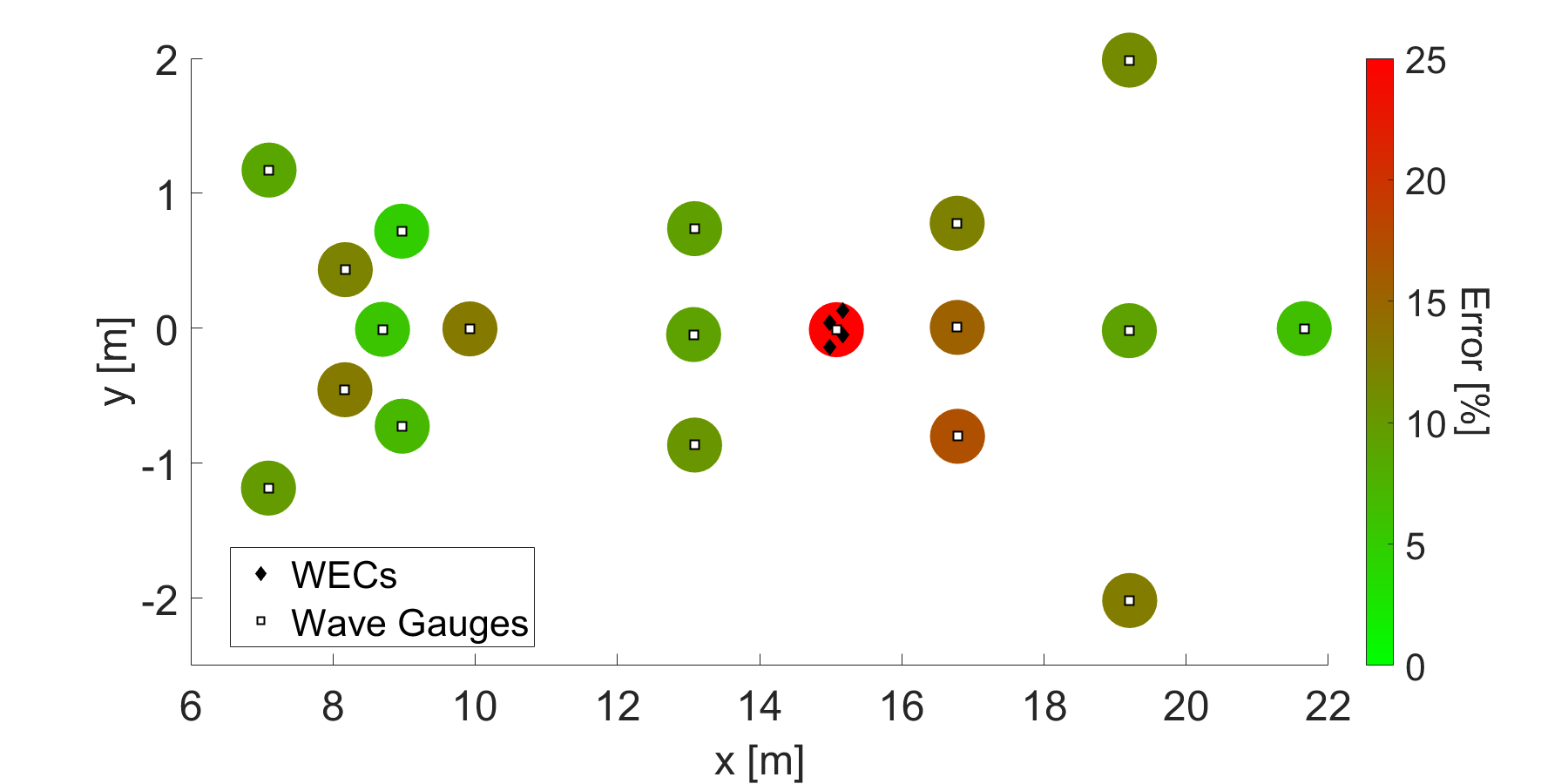}}
        \subcaption{Summation error\label{fig:wavefielderror}}
    \end{subfigure}
    \hfill
    \begin{subfigure}[b]{0.30\columnwidth}
        \centering{\includegraphics[width=1.0\linewidth]{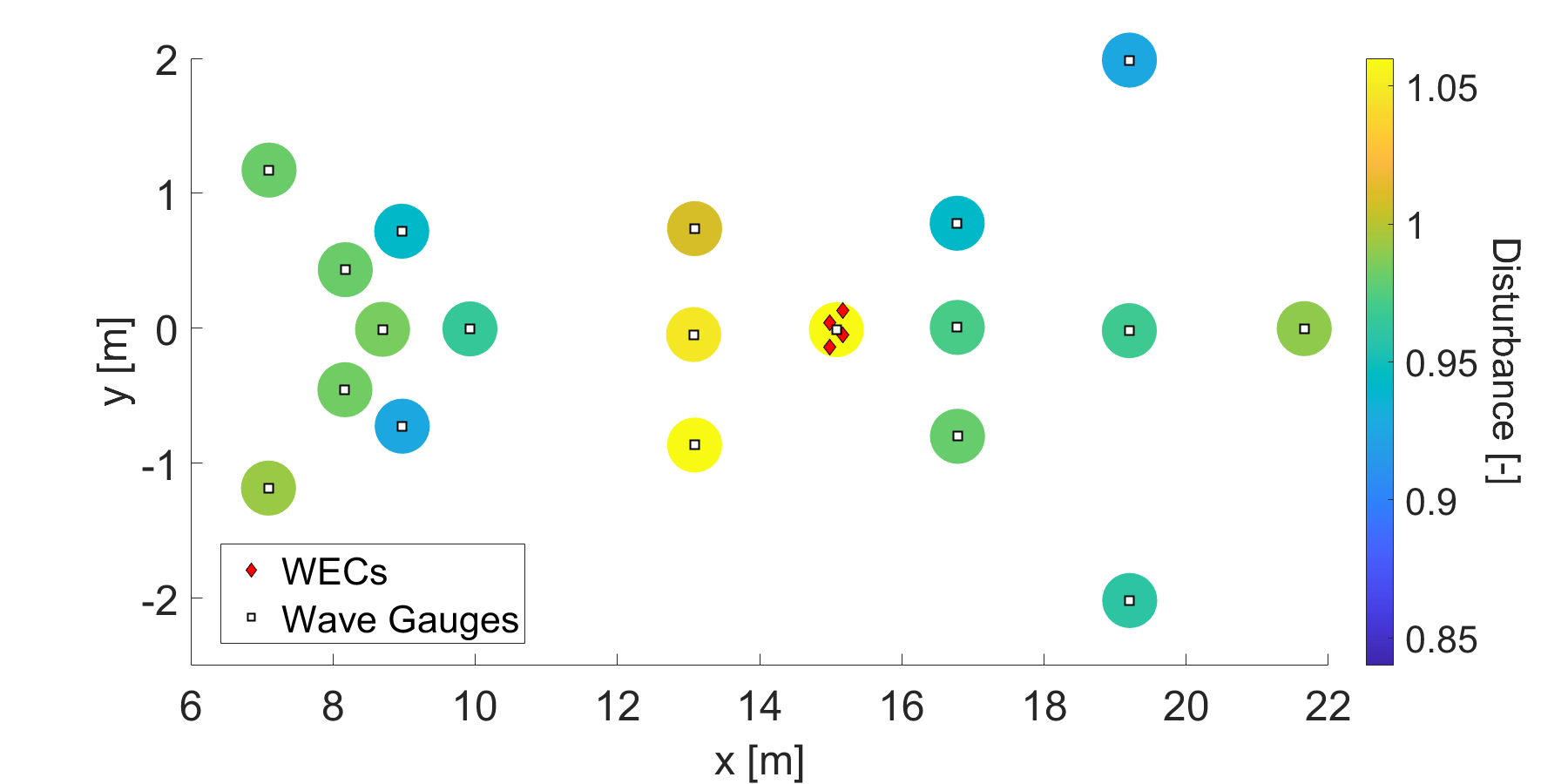}}
        \subcaption{BEM Wave Field Prediction\label{fig:bemfield}}
    \end{subfigure}
    \hfill
    \begin{subfigure}[b]{0.30\columnwidth}
        \centering{\includegraphics[width=1.0\linewidth]{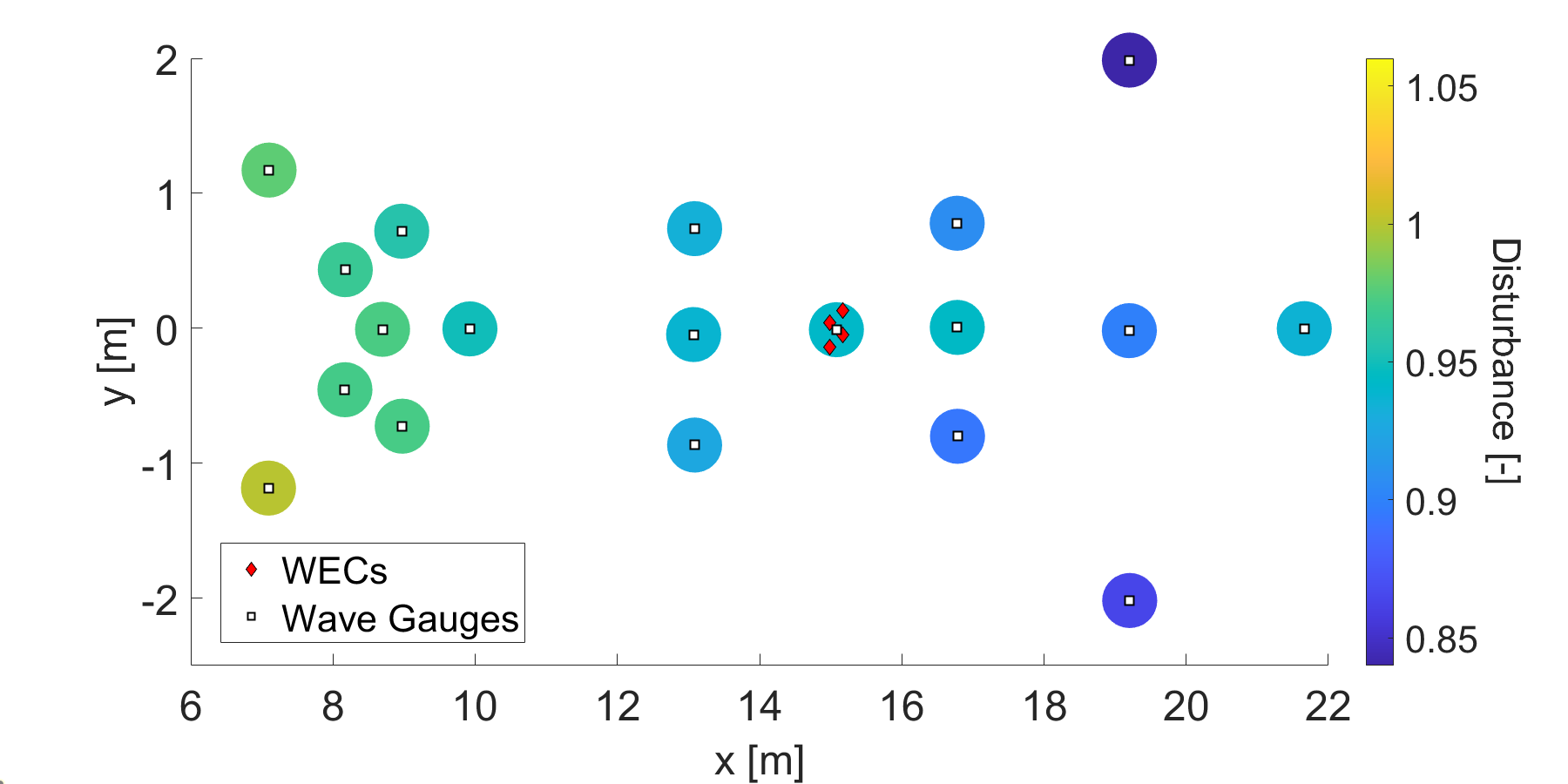}}
        \subcaption{Actual Total Field, PTO Disengaged\label{fig:totalwave}}
    \end{subfigure}
    \hfill
    \begin{subfigure}[b]{0.30\columnwidth}
        \centering{\includegraphics[width=1.0\linewidth]{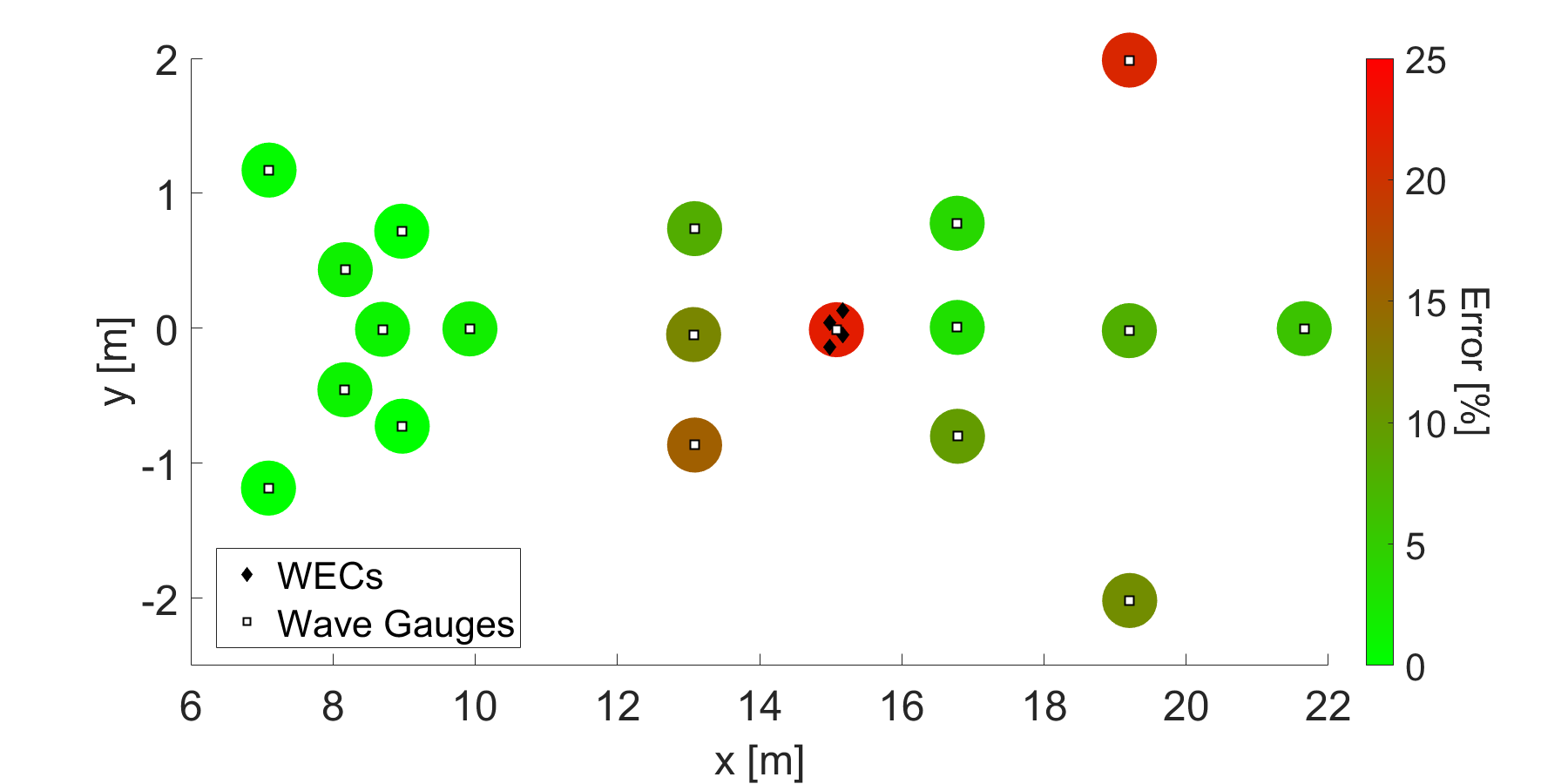}}
        \subcaption{BEM error\label{fig:bemwavefielderror}}
    \end{subfigure}
    \caption{(a) is the summation of the radiated, diffracted, and incident wave fields determined from the forced oscillation and fixed wave excitation tests. Conditions for each test varied and details are shown in Fig. \ref{fig:appendixwavefield} in Appendix \ref{supp_wave}. (b) is the measured total wave field at $T$=1.33~s and $|A|$=3.30~cm with PTOs engaged on the devices. (c) is the percent error between (a) and (b). (d) shows the predicted wave disturbance from the BEM solver at $T$=1.33~s. Since the solver is linear, the wave amplitude imposed has no bearing on the disturbance pattern. (e) shows the measured total wave field at $T$=1.33~s and $|A|$=3.06~cm when the PTO is disengaged from the devices. (f) shows the error between (d) and (e).}
    \label{fig:allwavefields}
\end{figure}
\subsection{Wave field}
The measured disturbance of the wave field produced by each device during forced oscillation tests is shown in Appendix \ref{supp_wave} in Figs.~\ref{radoswec1}-\ref{radPAWEC4}. The disturbance is defined as the measured wave amplitude at each probe normalized by the amplitude of oscillation of the active device. 

Because each device achieved slightly different oscillation frequencies and amplitudes during forced oscillation testing, trials with oscillation frequencies closest to 4.72~rad/s (1.33~s) were selected for analysis to allow direct comparison with other experimental data from the testing campaign. 

The combined diffracted and incident wave field measured during a fixed wave excitation test is shown in Fig.~\ref{fig:diff_wavefield} in Appendix \ref{supp_wave}. This test was performed using a wave frequency of 4.72~rad/s (1.33~s) and wave amplitude of 3.40~cm. In this case, the wave field disturbance is defined as the measured wave amplitude at each probe normalized by the incident wave amplitude. 

Under linear theory, the total wave field should be obtained by superimposing the incident, diffracted, and radiated wave fields. The resulting superimposed wave field is shown in Fig.~\ref{fig:sumtotfield}, again reported as the disturbance. The experimentally measured total wave field produced during power production testing is shown in Fig.~\ref{fig:totalPTO}, corresponding to an incident wave frequency of 4.72~rad/s (1.33~s) and an amplitude of 3.30~cm. This data represents the resulting wave field disturbance when the devices are oscillating with their PTO systems engaged. 


Comparing the superimposed wave field with the experimentally measured total wave field measured during free wave excitation tests yields the error distribution shown in Fig.~\ref{fig:wavefielderror}. In general, the superposition approach over-predicts the wave field disturbance by approximately 5-30\%, with the largest discrepancies occurring near the array. One possible source of error is the radiated wave field measurements themselves, particularly for OSWEC1, which oscillated at nearly twice the frequency of the other devices during forced oscillation tests.

The BEM-predicted wave field is shown in Fig.~\ref{fig:bemfield} and compared with the corresponding experimental measurements obtained without the PTO engaged (Fig.~\ref{fig:totalwave}). The resulting prediction error is shown in Fig.~\ref{fig:bemwavefielderror}. The BEM model performs well in predicting the upstream wave disturbance, with errors less than 1\%. Larger discrepancies occur near the array, particularly directly in front of and within the center of the array, where errors range from approximately 10-15\%. Slight over-prediction is also observed in the downstream far field. 


\subsection{Mechanical power production}
\begin{figure}
    \begin{subfigure}[b]{0.24\columnwidth}
        \centering{\includegraphics[width=1.0\linewidth]{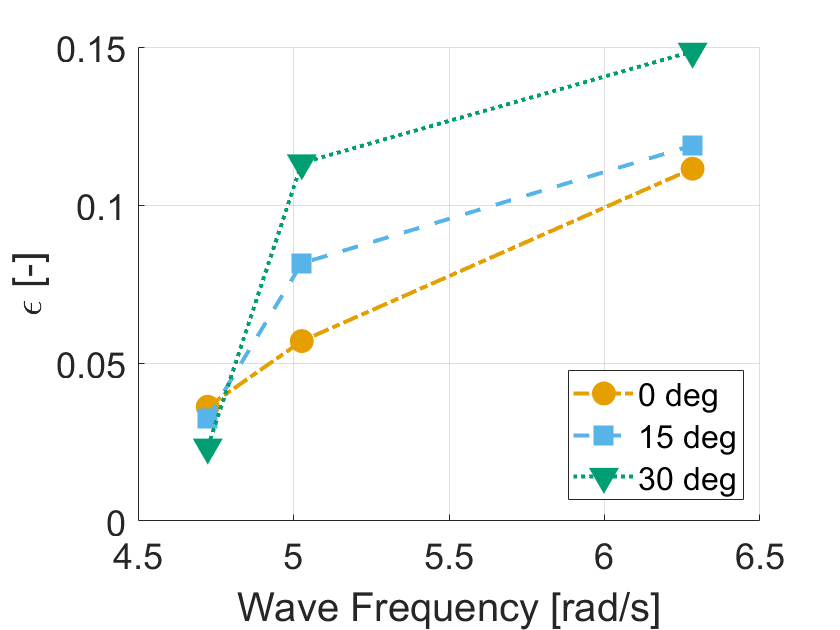}}
    \caption{Het4b OSWEC1\label{pwroswec1}}
    \end{subfigure}
    \begin{subfigure}[b]{0.24\columnwidth}
        \centering{\includegraphics[width=1.0\linewidth]{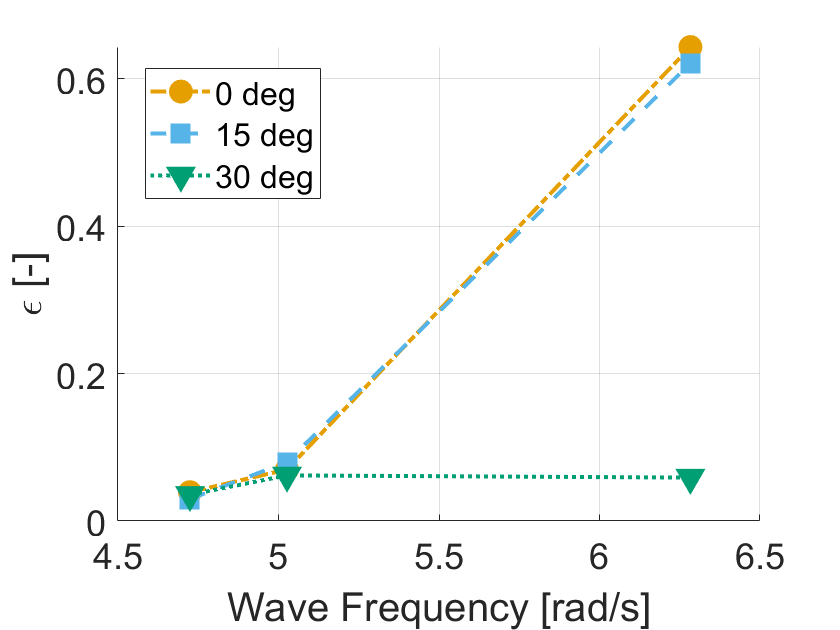}}
    \caption{Het4b OSWEC2\label{pwroswec2}}
    \end{subfigure}
    \begin{subfigure}[b]{0.24\columnwidth}
        \centering{\includegraphics[width=1.0\linewidth]{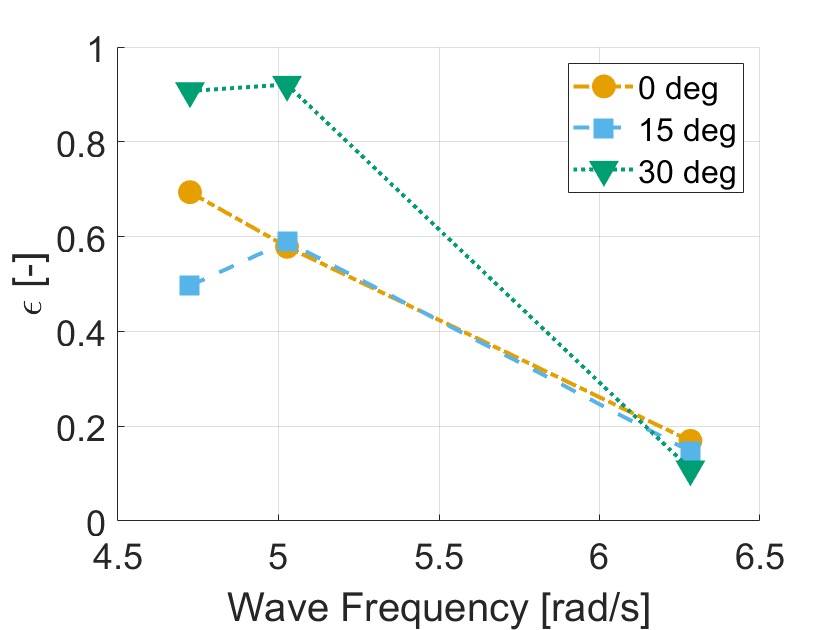}}
    \caption{Het4b PAWEC3\label{pwrPAWEC3}}
    \end{subfigure}
    \begin{subfigure}[b]{0.24\columnwidth}
        \centering{\includegraphics[width=1.0\linewidth]{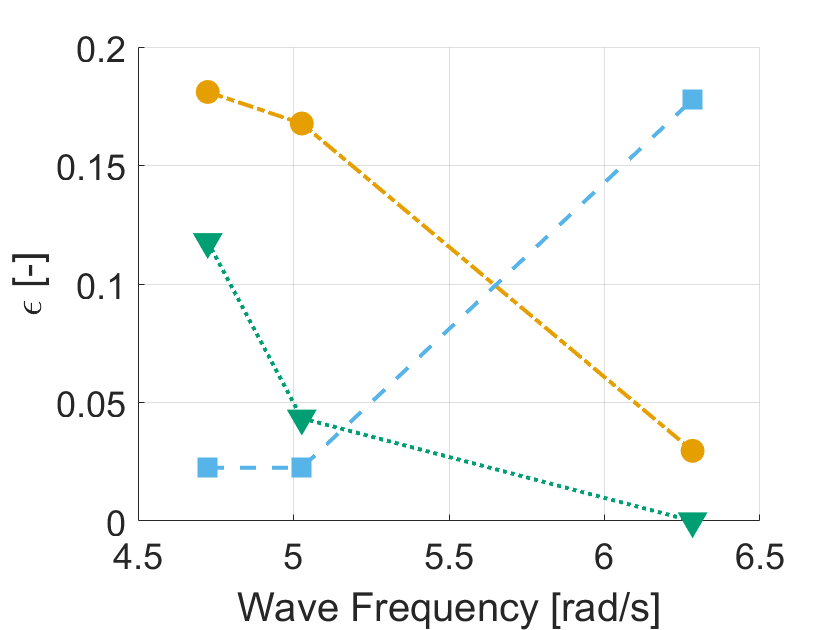}}
    \caption{Het4b PAWEC4\label{pwrPAWEC4}}
    \end{subfigure}
    \caption{Ratio ($\varepsilon$) of mechanical power extracted (not captured) from the wave from each device to its respective Budal limit.}
    \label{fig:allmechpower}
\end{figure}

The estimated mechanical power extracted from the waves, normalized by the Budal limit for each device, is shown in Fig.~\ref{fig:allmechpower}. Devices located in the first column of the array (right side) exhibit complimentary power extraction behavior: wave frequencies at which one WEC extracts less power correspond to frequencies where the neighboring device extracts more. Because these two WECs are of different architectures, this result provides preliminary support for the heterogeneous array concept, in which different WEC types capture energy across different portions of the wave spectrum. 

It should be noted that the Budal limit for the OSWECs is substantially higher (approximately 10~W) than that of the PAWECs (approximately 2~W). This difference implies that the OSWECs have greater theoretical potential for power extractions as the technology matures. Nevertheless, the present results demonstrate the two architectures exhibit complimentary power extraction under the tested wave conditions.

For OSWEC2, a sharp increase in extracted power is observed the highest tested wave frequency for a few cases. This spike is likely caused by the control system activating during these tests and amplifying the OSWEC motion. All devices were equipped with identical control schemes, with optimized PTO coefficients specified for each architecture at the operational frequencies. The control algorithm for optimal control was not activated for every device in the array in every test. This was a limitation of the over-sized power electronics system, in that higher power output than was expected compared to what was realized in experimentation. The subsequent sensors did not have a fine enough resolution for consistent activation, relying on somewhat random current peaks from individual devices for activation. As a result, the controller was only activated in a few cases, most notably for OSWEC2 and PAWEC4. When the controller engaged, device motion increased significantly, resulting in the observed spike in extracted power. 

For this study, the effective damping introduced by the PTO ($B_{PTO}$) was estimated by comparing the measured $RAO$ of the devices with and without the PTO engaged. The differences between the BEM prediction and the experimentally measured $RAO$ for the isolated devices without the PTO present was first attributed to frictional losses, represented by either sliding friction damping or viscous damping (see Section~\ref{freeexandfriction}). This empirically estimated friction term was then included in the heterogeneous array model. Then, the same process was followed for the array case with no PTO engaged in order to correct missed interaction terms in the BEM model before empirically deriving the PTO damping coefficient. Any remaining discrepancy between the numerical predictions and the measured array $RAO$ when the devices' PTOs were engaged was attributed to the PTO damping term. This approach allows the effect of the PTO on device motion to be approximated as an additional damping contribution and used in the power estimation.

This estimation method has several limitations. Most importantly, the resulting damping term does not distinguish between frictional losses within the mechanical system and damping associated with useful mechanical power extraction. Consequently, the power values reported here represent the total mechanical power removed from the waves rather than the net mechanical power available for electrical conversion. An alternative experimental method was originally planned to quantify this power more directly, but these measurements were not feasible within the available testing schedule and resources. Further discussion of experimental approaches for addressing this limitation in small-scale WEC prototypes can be found in \citet{Vitalebuild}, such as electronics power sizing, WEC prototyping methodological processes, and sensor resolution.


\section{Discussion}\label{discussion_section}
The experimental results demonstrate that heterogeneous WEC arrays can significantly influence device hydrodynamics compared with both isolated devices and homogeneous arrays. The PAWECs benefited strongly from the heterogeneous configuration. This may be attributed to the front-row OSWECs acting as reflective structures, locally increasing wave amplitudes for the downstream PAWECs. \citet{HEO2025121342} and \citet{LOUKOGEORGAKI2019106407} both observed PAWEC heave motion amplification near a walls, further supporting this hypothesis. 


The OSWECs exhibited reduced $RAO$ response at higher frequencies, while the PAWEC response remained more consistent across the tested frequency range. This is a significant result, showing complementary behavior in heterogeneous arrays that may expand the spectral bandwidth over which energy can be extracted. These symbioses could potentially be amplified even more when introducing additional degrees of freedom for the PAWEC architecture, as \citet{BERINGER2026125089} find in their experimental investigation of allowable degrees of freedom for their PAWEC.

The key dynamics of interest are the OSWEC’s pitch motion and the PAWEC’s heave motion, as these are the degrees of freedom in which they predominantly extract power. This is a controlled study focused on understanding pitching- and heaving-body interactions in a heterogeneous array. By restricting the devices to one mode of motion, we facilitate clear model validation by eliminating system complexity that is not currently of interest. However, fixing the devices to only one degree of freedom limits the real-world applicability of the results. At full-ocean scale, when the devices are floating in deep-water, they will be excited in all six degrees of freedom. For the OSWEC, restraining the device to only pitch is not fully representative of a floating OSWEC system where surge can have an important impact on device performance. However, this additional excitation could improve WEC performance, particularly for the PAWEC, which experienced large horizontal loads on its three linear bearings when fixed to only heave motion. These loads would be lessened if the device was allowed to move in both surge and pitch. Overall, the purpose of this investigation is not to perfectly represent full-scale deployment but to investigate the interactions of pitching and heaving architectures.

In order to perform system identification of the floating devices, the experimental campaign must include: (a) floating mooring structures with mooring line stiffness quantified and included in the model, (b) a 6-DOF load cell fixing mechanism to measure all loads on the device due to incident waves and array interaction forces, and (c) additional computational resources, particularly for an optimization sequence, to determine an optimal configuration. It should be noted that the mooring line stiffness can be non-linear, adding complexity to the model.

It should be noted that though significant effort was made to match the device natural frequency to the allowable frequency range in the fluid regime and the basin (see Vitale et al. \cite{Vitalebuild}), this was not achievable. The PAWECs have a natural period about 0.72~s and the OSWECs around 3.00~s, resulting in experimental response curves that appear monotonic. However, the device response resembles a second order system when the frequency range is numerically extended.

The experimental results reveal limitations of the potential-flow BEM model. Without additional damping corrections, the BEM model consistently over-predicts OSWEC motion amplitudes. While this behavior was expected due to neglecting viscous effects, the empirical friction analysis showed the traditional quadratic viscous damping formulation does not reproduce the observed frequency-dependent behavior. A fully nonlinear fluid dynamics model, such as CFD, may provide a more accurate representation of viscous damping than the linearized quadratic drag formulation. Additionally, spectral-domain modeling methods can be used to quantify nonlinear forces, but are unable to model monochromatic waves \cite{FOLLEY201667}. 

The focus of this study was the evaluation of the linear, computationally efficient BEM solver, and therefore higher-fidelity CFD modeling was not included. Future work should either empirically derive appropriate viscous damping corrections or employ higher-fidelity models to better quantify viscous effects, as is supported by the review of modeling methods done by \citet{HE2023119237}.

The BEM model predicts the PAWEC responses more accurately (0\% to 15\%), although discrepancies increase at higher frequencies (up to 20\%). In addition, both the diagonal and off-diagonal added mass and damping terms were generally under-predicted for both the PAWECs and the OSWECs. Some disagreement in the diagonal terms may be related to the PTO friction during force oscillation tests, but the under-prediction of the off-diagonal terms, where PTO dynamics are not involved, suggests the potential-flow model does not fully capture multi-body hydrodynamic interactions in this configuration.

Discrepancies between the predicted and measured excitation forces are not commonly reported in WEC system identification literature studies. \citet{en10040472} conducted experimental system identification on a PAWEC and found generally good agreement between the measured excitation force transfer functions at their BEM model predictions. However, significant deviations were observed at shorter wave periods, particularly as a function of wave amplitude. Similar behavior was reported by \citet{VERVAET2024118399} in experiments involving a two-body PAWEC array. In that study, the general trend of the BEM-predicted excitation force matched the experimental results over frequencies ranging from from 3.14~rad/s to 9.42~rad/s, but substantial differences were observed in the predicted magnitude. In the present study, a similar pattern is observed: the BEM model captures the overall trend of the excitation force but exhibits notable deviations in magnitude across certain wave frequencies.

Froude scaling is potentially invalid for OSWEC geometries as it assumes gravitational forces dominate. Though this may be acceptable for other WEC geometries that are less affected by viscous forces (e.g., PAWECs), the OSWEC governing principles may necessitate a different scaling method, such as Reynold's similarity, which prioritizes viscous effects. This result also limits the real-world applicability of the findings in this study, as full-scale OSWECs are therefore expected to behave differently if Froude similarity is invalidated. Future OSWEC prototyping research should prioritize confirming appropriate scaling assumptions to ensure their scaled prototypes truly represent the behavior of full-scale OSWEC devices. 

Wave field measurements provide additional insight into these interactions. Superposition of the experimentally measured wave fields produced an over-prediction of the total wave elevation. This result should be interpreted cautiously because the radiated wave fields were generated at slightly different oscillation frequencies. The comparison of the measured wave field to the BEM solver suggests the model captures upstream wave propagation well but struggles to accurately represent energy redistribution downstream and within the array region.

Finally, the estimated mechanical power extraction indicates a complimentary relationship between the OSWEC and PAWECs in the first column of the array. In particular, frequencies at which OSWEC1 extracted less power corresponded to frequencies where PAWEC3 extracted more power, further supporting the concept of heterogeneous arrays expanding the effective bandwidth of energy extraction. However, the present study could only estimate mechanical power removed from the wave field rather than electrical power dissipation. Frictional losses and PTO inefficiencies could not be fully separated, and electrical power production was not measured. Additionally, some device controllers activated only in a small number of tests due to limitations in the on-board sensing system, producing anomalous increases in mechanical power for OSWEC2 and PAWEC4. Future experiments incorporating improved sensing and power measurement capabilities will be necessary to fully quantify the electrical performance of heterogeneous WEC arrays.

These discrepancies highlight the importance of experimental validation when applying potential-flow models to multi-body WEC arrays. The complete experimental dataset generated in this study therefore provides a valuable benchmark for future validation of numerical models describing heterogeneous WEC array interactions.

\section{Conclusion}\label{conclusions}
This study experimentally investigated the hydrodynamic behavior of a heterogeneous WEC array consisting of PAWECs and OSWECs in deep water, non-breaking, Airy wave conditions. Device response, hydrodynamic coefficients, and wave-field interactions were measured to evaluate array performance and assess the accuracy of a linear potential-flow BEM model.

The results show that heterogeneous configurations influence device architectures differently. PAWECs benefited from the heterogeneous configuration, exhibiting more stable response across the tested frequency range compared with their homogeneous array counterpart. In contrast, the OSWECs showed similar performance in both heterogeneous and homogeneous configurations. The power curves of the two WEC architectures are complimentary, in that one architecture captures more power than the other at certain frequencies and vice versa. These results suggest heterogeneous arrays may broaden the spectral bandwidth of wave energy extraction by combining devices with complementary hydrodynamic responses.

Comparison with the BEM model revealed systematic discrepancies between predicted and measured hydrodynamic quantities. The model generally over-predicts excitation forces, while under-predicting radiation forces, resulting in over-predicted device motion. Additionally, experimentally derived friction trends did not follow the frequency dependence predicted by traditional viscous damping formulations. These discrepancies highlight the importance of experimental validation when modeling multi-body WEC arrays.

Froude scaling may be invalid for OSWEC device modeling, and a more comprehensive and carefully derived scaling method should be used to ensure the full-scale physics are represented at the tank-scale.

Wave field measurements further demonstrated that linear superposition of experimentally measured radiated and diffracted wave fields slightly over-predicted the total wave elevation. The BEM solver accurately predicted upstream wave disturbance, but produced errors of approximately 10-15\% near and downstream of the array, indicating challenges in modeling energy redistribution within closely spaced device arrays.

\section{Data Availability}
All experimental data and post-processing scripts generated in this study are publicly available open-source through the \href{https://mhkdr.openei.org/submissions/637}{Marine and Hydrokinetic Data Repository} \cite{MHKDR_Dataset_637}, providing an open benchmark dataset for future validation of numerical WEC array models.
\section*{Acknowledgments}
This work was funded in part by the Oak Ridge Institute of Science and Engineering Marine Energy Fellowship, the Sea Grant Regional Research Project No.: R/ATD-18-NESG, the Cornell Atkinson Center for Sustainability through the 2023 Summer Mentored Research Program and the 2025 FAST Grant, and the U.S. Department of Energy through Testing and Expertise in Marine Energy (TEAMER) RFTS 12.

A thank you to Collin Treacy who assisted in the derivation of experimentally determining the added mass and radiation damping coefficients and the revision of the manuscript.
\FloatBarrier

\bibliographystyle{elsarticle-num-names}
\bibliography{cas-refs}

\appendix
\section{Supplementary methods}
\subsection{WEC device design}\label{wecdesignsupp}
The experiments were conducted using scaled physical models. A specific full-scale deployment site was not assumed, as the primary objective of this work was hydrodynamic model validation rather than site-specific performance assessment. To maintain the validity of linear wave theory assumptions, experimental conditions were selected to ensure a deep water fluid regime, defined by a depth-to-wavelength ration satisfying
\begin{equation}
    \frac{h}{L} > 0.5
\end{equation}
where $h$ is the water depth and $L$ is the wavelength \cite{deepwtrwaves}. In full-scale ocean environments, this condition typically corresponds to peak wave periods between 7~s and 14~s.

The devices were constructed at a 1:50 Froude scale for wave basin testing, minor deviations from the original reference designs were required to accommodate manufacturing constraints at a small-scale. The resulting prototype geometries were incorporated into the numerical models used for comparison. Detailed design and fabrication procedures are provided in \citet{Vitalebuild}, while scaling considerations are discussed further in in Section~\ref{expcampaign}. 

Each WEC was equipped with an onboard control and data acquisition system consisting of a motor controller, microcontroller, user interface, and static torque sensor. The system enabled programmable loading conditions and real-time measurement of device motion and PTO torque during experiments. Additional details of the control architecture and instrumentation are provided in \citet{Vitalebuild}, and a schematic of the control scheme is included in Appendix \ref{controls_diag}.

\subsection{Device meshes and convergence}\label{device_meshes}
\begin{figure}
\begin{subfigure}[b]{0.45\columnwidth}
\centering{
  \includegraphics[width=0.9\linewidth]{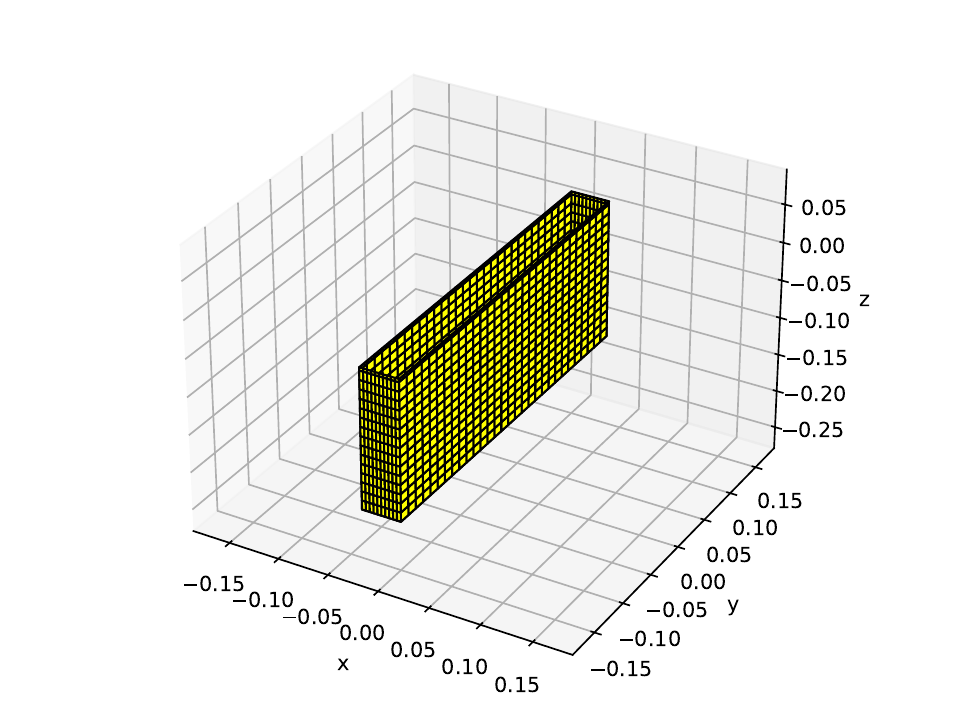}%
}
\subcaption{\label{fig:osmesg}}
\end{subfigure}%
\
\begin{subfigure}[b]{0.45\columnwidth}
\centering{%
\includegraphics[width=0.927\linewidth]{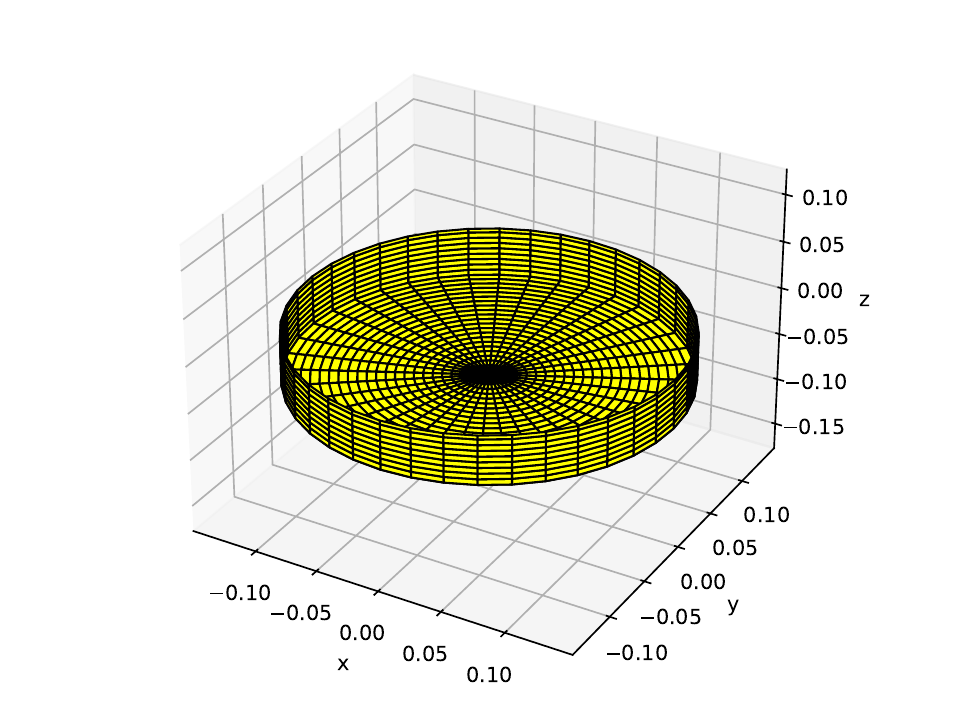}%
}%
\subcaption{\label{fig:pamesh}}
\end{subfigure}
\caption{OSWEC (a) and heaving PA (b) meshed in Capytaine.}\label{meshes}
\end{figure}

The meshed devices are shown in Fig. \ref{meshes} for reference.

\begin{figure}
    \centering
    \includegraphics[width=0.5\linewidth]{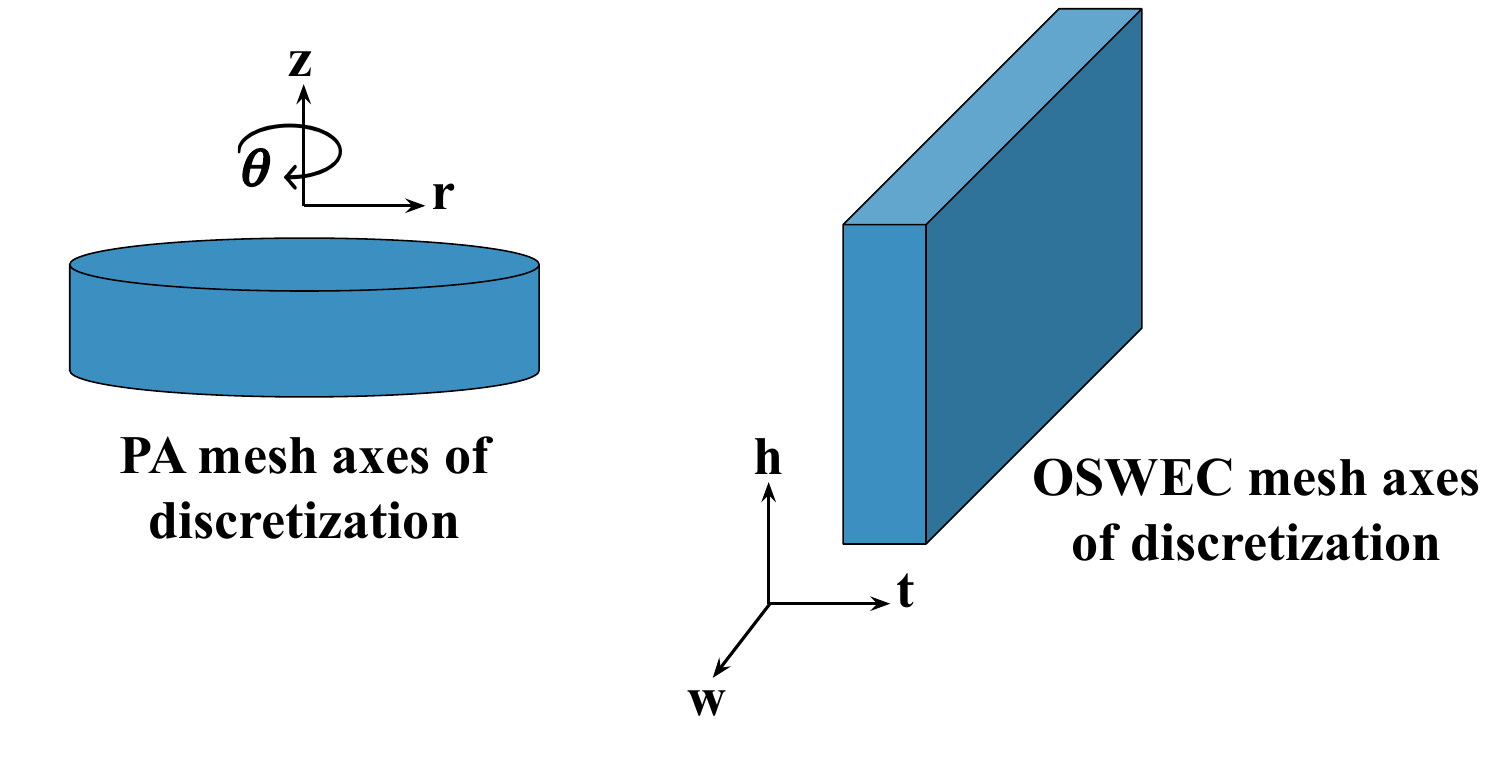}
    \caption{Mesh axes of discretization for the PA (left) and OSWEC (right).}
    \label{fig:meshaxes}
\end{figure}

\begin{figure}
     \begin{subfigure}[b]{0.24\textwidth}
         \centering
         \includegraphics[width=1.0\linewidth]{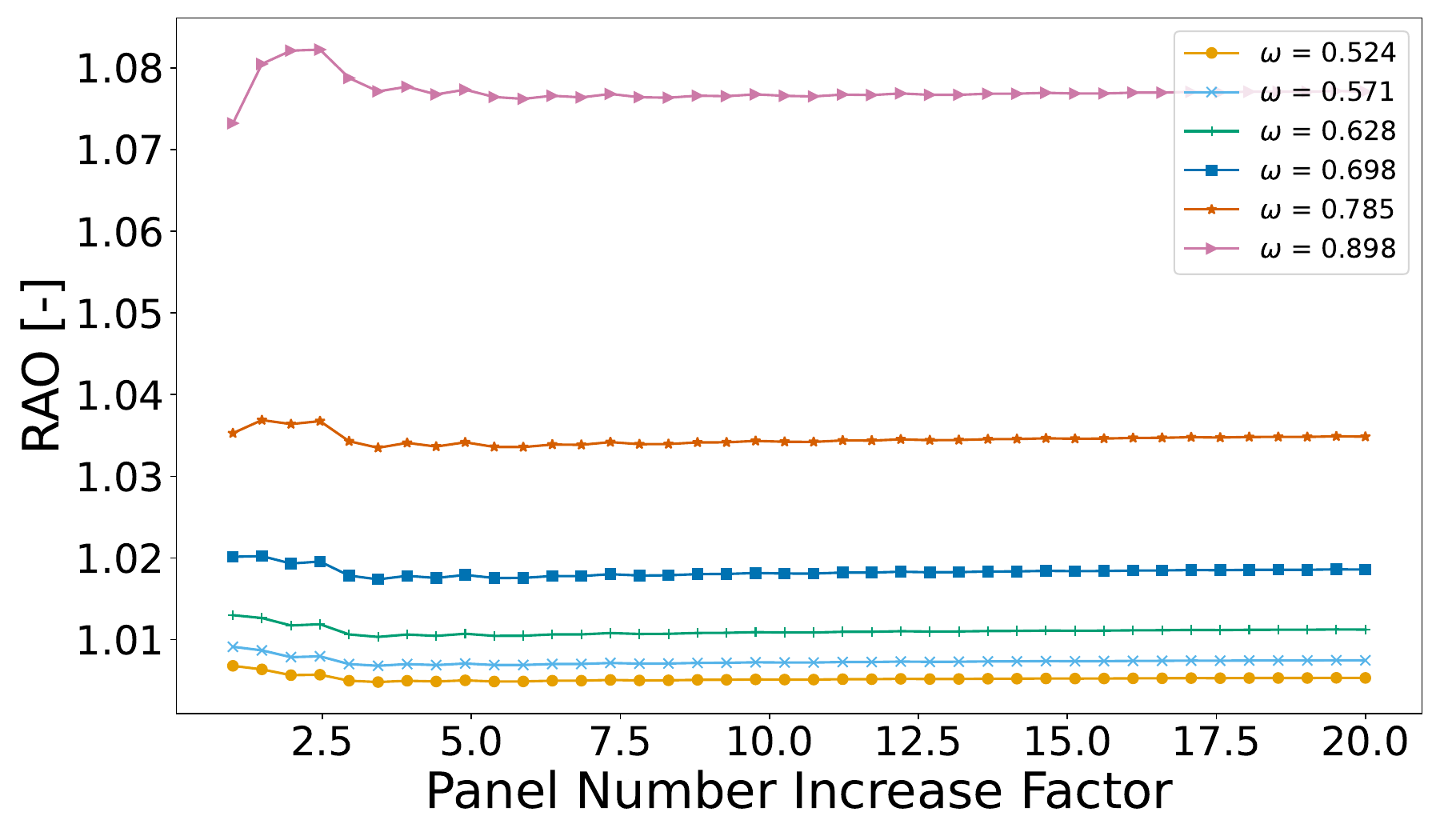}
         \caption{PAWEC for low $\omega$\label{lowfreqpamesh}}
     \end{subfigure}
     \hfill
     \begin{subfigure}[b]{0.24\textwidth}
         \centering
         \includegraphics[width=1.0\linewidth]{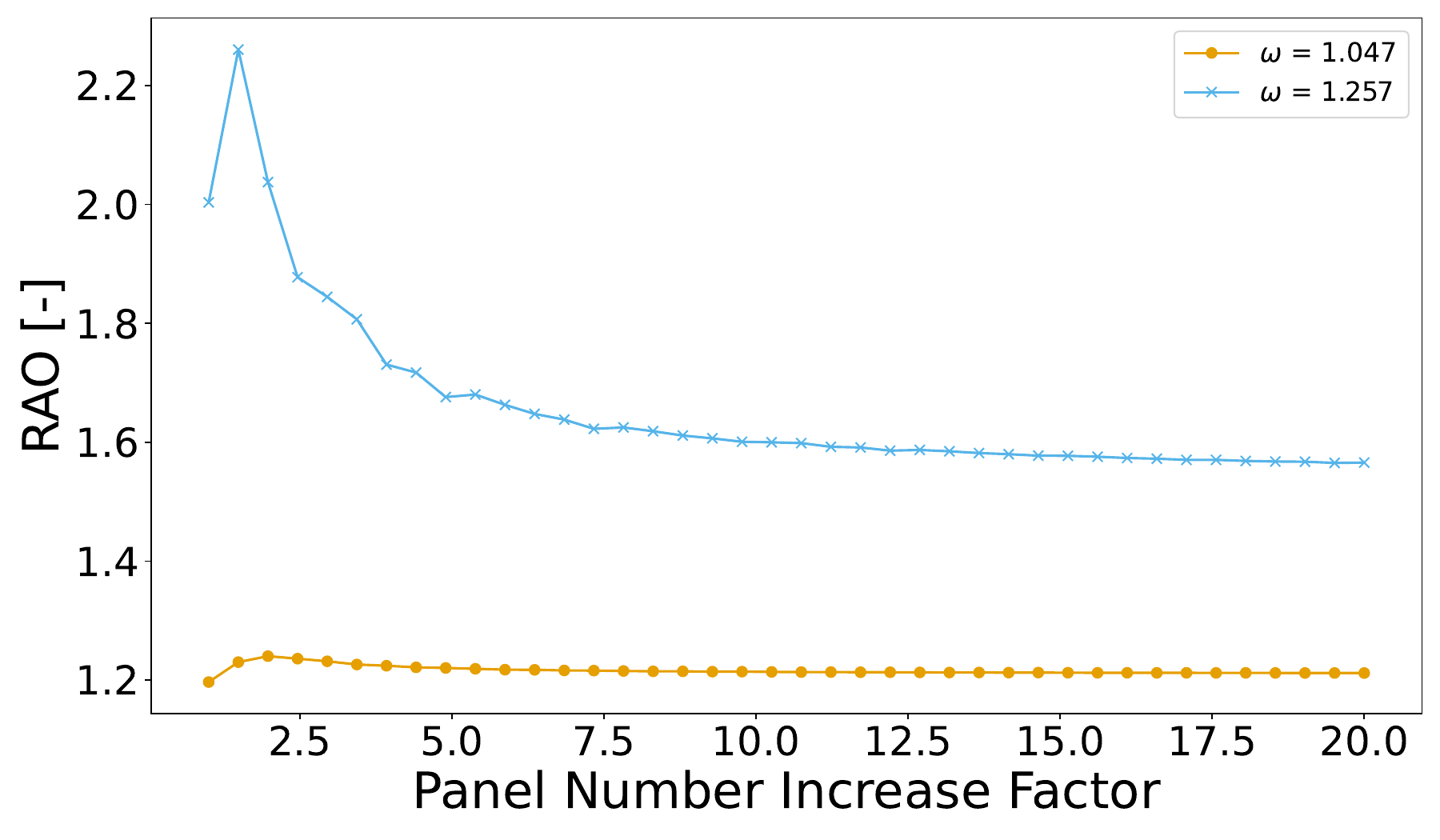}
         \caption{PAWEC for high $\omega$\label{highfreqpamesh}}
     \end{subfigure}
     \hfill
     \begin{subfigure}[b]{0.24\textwidth}
         \centering
         \includegraphics[width=1.0\linewidth]{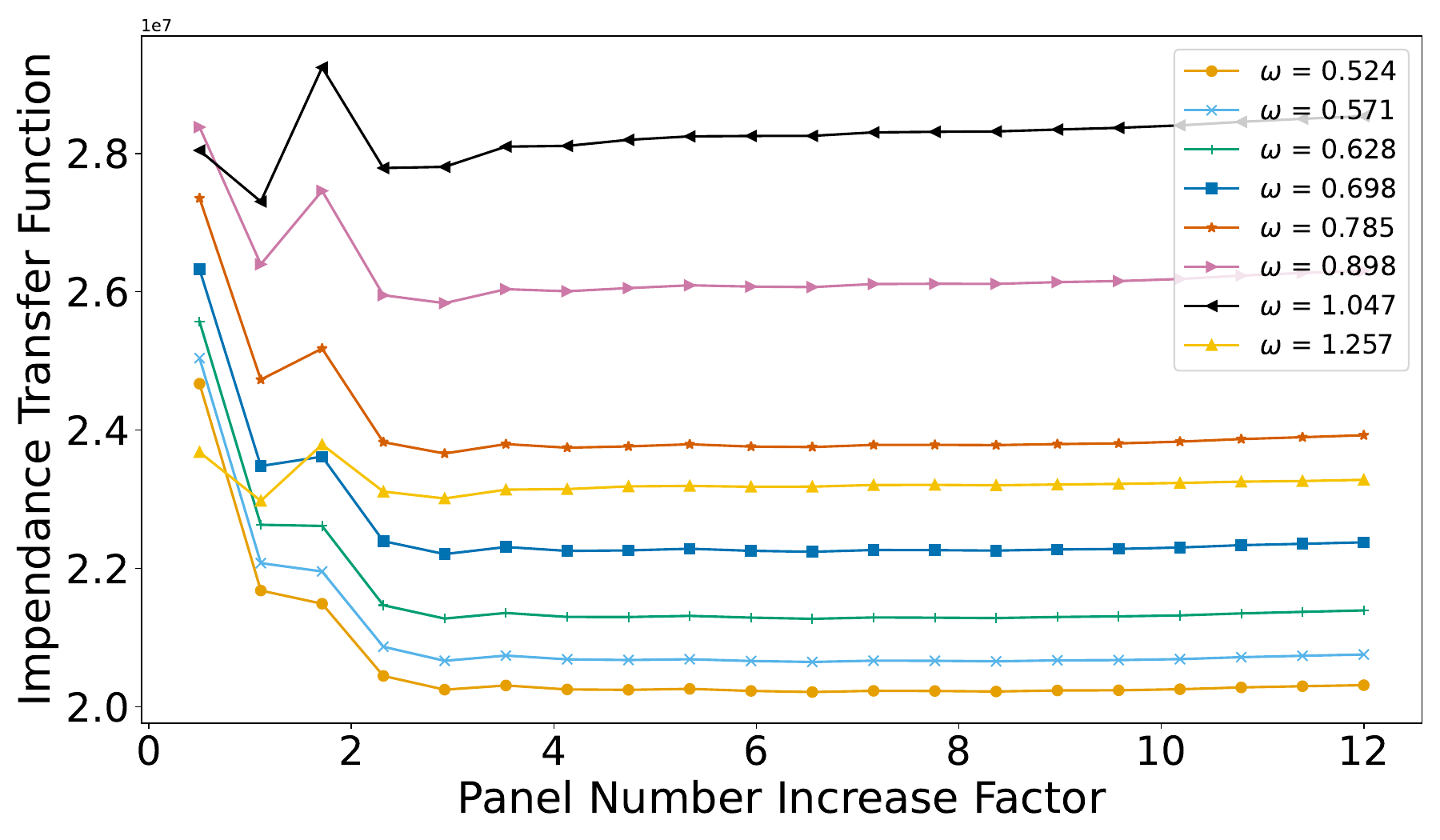}
         \caption{OSWEC\label{osconvergence}}
     \end{subfigure}
     \hfill
     \begin{subfigure}[b]{0.24\textwidth}
        \centering
        \includegraphics[width=1.0\linewidth]{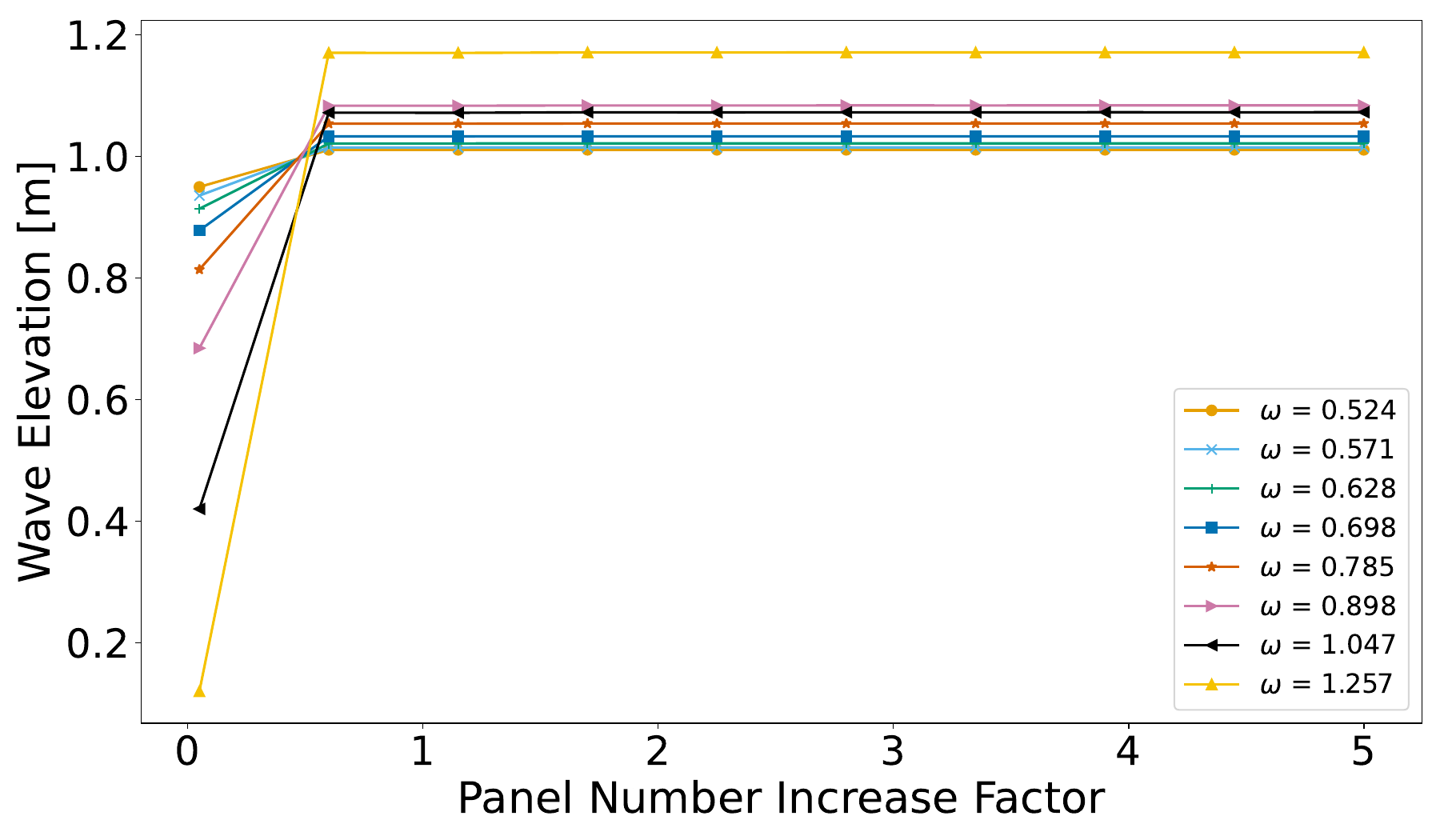}
        \caption{Free surface}\label{fig:surface_mesh_res}
     \end{subfigure}
    \caption{Convergence studies for PAWEC, OSWEC, and free surface}
    \label{fig:paconvergencestudy}
\end{figure}

Each device mesh panel size was chosen through a mesh convergence study. A depiction of the discretized mesh dimensions for each device is shown in Fig. \ref{fig:meshaxes}. For the cylindrical PAs, the mesh can be discretized in the radial ($nr$), axial ($n\theta$), and length-wise ($nz$) directions. To converge the mesh, geometrical relationships between the floating body length ($l$) and radius ($r$) were constructed to balance reduction in aspect ratio and number of panels, shown as
\begin{equation}
    nr = \frac{r}{l}f
\end{equation}
and
\begin{equation}
    nz = \frac{2l}{r}f
\end{equation}
where $f$ is a panel number increase factor that is swept from 1 to 20. The axial discretization is done by
\begin{equation}
    n\theta = \pi f
\end{equation}
The required $f$ value to reach convergence of the response amplitude operator ($RAO$) was evaluated across all frequencies in the South Fork location spectrum, shown in Fig. \ref{fig:paconvergencestudy}. The $RAO$ is chosen as the metric to evaluate for mesh convergence as it encapsulates all the hydrodynamic coefficients and forcing terms computed by the BEM solver. Evaluating the mesh at slower wave frequencies (0.524 to 0.898~rad/s, or 12 to 7~s wave periods) requires a panel number increase factor around 7.5 to reach convergence in the $RAO$ computation. At the faster wave frequencies (1.047 to 1.257~rad/s , or 6 to 5~s periods), a slightly larger increase factor is required, around 10.25. This results in spatial discretizations of $nr=16$, $n\theta=32$, and $nz=12$.

For the rectangular OSWEC mesh, discretization is performed in the x- ($nt$), y- ($nw$), and z-directions ($nh$). Again, geometric relationships are developed to determine these values, shown as
\begin{equation}
    nt = \frac{t}{3}f,
\end{equation}
\begin{equation}
    nw = \frac{w}{4}f,
\end{equation}
and
\begin{equation}
    nh = \frac{l}{4}f
\end{equation}
where $t$ is the thickness of the OSWEC, $w$ is the width, and $h$ is the height. A similar method employed for the PA is employed for the OSWEC, except that the OSWEC's evaluation metric for convergence is the impedance transfer function, or the denominator of the right hand side of Eq. 1 in the main text. This was done because the magnitude of the wave excitation force (in the numerator of the right hand side of Eq. 1 in the main text) is overpredicted by BEM specifically for the OSWECs and dominates the convergence criteria. Evaluating the hydrodynamic coefficients instead provides a clearer picture of the nuances in the mesh convergence. The results are shown in Fig. \ref{osconvergence}. The panel number increase factor required for convergence is around 6, resulting in discretizations of $nt=6$, $nw=23$, and $nh=14$.

\begin{figure}
     \begin{subfigure}[b]{0.45\columnwidth}
         \centering
         \includegraphics[width=0.8\linewidth]{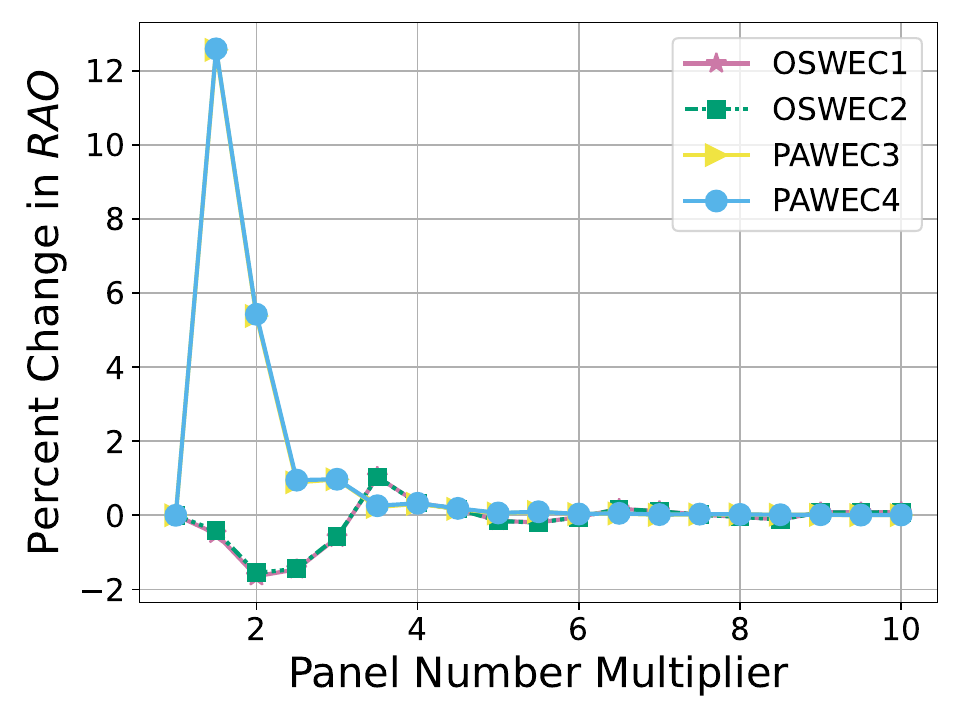}
         \caption{$\omega=$4.52~rad/s\label{lowfreqmesh}}
     \end{subfigure}
     \hfill
     \begin{subfigure}[b]{0.45\columnwidth}
         \centering
         \includegraphics[width=0.8\linewidth]{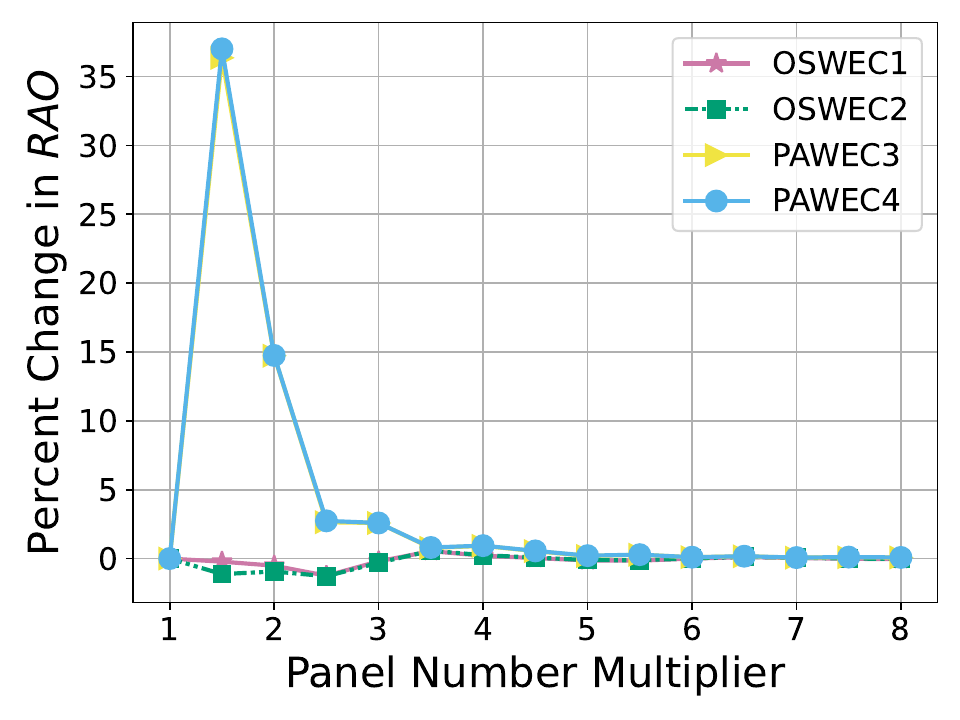}
         \caption{$\omega=$6.28~rad/s\label{highfreqmesh}}
     \end{subfigure}
    \caption{Heterogeneous array convergence studies for the slowest and fastest wave frequencies tested during experimentation.}
    \label{fig:array_mesh_conv}
\end{figure}

To ensure these resolutions are suitable for the array study as well, the same convergence procedure was conducted for the heterogeneous array case for the slowest and fastest wave frequencies used in experimentation (1.39~s and 1.00~s, or 4.52~rad/s and 6.28~rad/s). The result of this study is shown in Fig. \ref{fig:array_mesh_conv}. The required panel resolution for the OSWECs is $nt=$8, $nw=$32, and $nh=$19. This is a greater spatial resolution than is required for the isolated OSWEC. However, the study ended up using a higher level of discretization, with $nt$, $nw$, and $nh$ being set to 16, 34, and 24, respectively. 

For the PAWEC, the required resolution was almost identical to the isolated case. However, the PAWEC resolution used in this study was slightly heightened to ensure accuracy, with discretizations of $nr=$26, $n\theta=$30, and $nz=$18, respectively, and the final meshes are shown in Fig. \ref{fig:pamesh}.

The discretization of the free surface is conducted similarly. The nominal computational free-surface grid is defined with a 1~m by 1~m spatial discretization in the x- and y-directions. Then, a resolution factor is incorporated, ranging from X to Y, quadratically increasing the number of panels on the free surface mesh. The convergence of the predicted value of wave elevation at a point on the computational grid near the WEC device is used to determine grid discretization. The results for each wave frequency are shown in Fig. \ref{fig:surface_mesh_res}. A resolution factor of 2.0 was chosen for the study, achieving a spatial discretization of 0.5~m by 0.5~m for each panel.

\subsection{Array configuration optimization}\label{supp_arrayopt}

The test matrix used in the BEM brute force optimization is shown in Table \ref{bemmatrix}.

\begin{table}[t]
\caption[Table]{Matrix of oceanic and array conditions evaluated in the BEM solver for brute force optimization. All possible combinations of wave period, wave heading, and device distance were evaluated.}\label{bemmatrix}
\begin{tabular}{p{1.95cm}p{1.95cm}p{1.95cm}p{1.95cm}}
\toprule
Wave Period [s] & Wave Heading [\textdegree] & X-Distance [m] & Y-Distance [m] \\
\midrule
 & 0 &  &\\
7 & 15 & 40, 50, 60, 70 & 40, 50, 60, 70\\
& 30 & \\
& 45 & \\
\hline
& 0 & \\
8.5 & 15 & 40, 50, 60, 70 & 40, 50, 60, 70 \\
 & 30 & \\
& 45 & \\
\hline
& 0 & \\
10 & 15 & 40, 50, 60, 70 & 40, 50, 60, 70 \\
 & 30  & \\
& 45 & \\
\hline
& 0 & \\
14 & 15 & 40, 50, 60, 70 & 40, 50, 60, 70 \\
& 30  & \\
& 45 & \\
\bottomrule
\end{tabular}
\end{table}

\subsection{Added mass and damping matrix derivation}\label{add_damp_deriv}
The imposed motion of the active device is represented as
\begin{equation}
    E_j(t) = \mathbb{R}e\{\hat{E}_j e^{i\omega t}\}
\end{equation}
where $\omega$ [rad/s] is the oscillation frequency and $j$ denotes the active device. The radiation force experienced by a fixed device $i$ due to the motion of device $j$ is expressed as
\begin{equation}
    f_{ij}(t) = \mathbb{R}e \{\hat{F}_{ij} e^{i\omega t} \}
\end{equation}

If we define $\hat{E}_j$ to be real (i.e., the phase shift is zero) and $\hat{F}_{ij}$ to be complex (the phase shift is non-zero), we can express the relationship between radiation force, $j$-th device motion, and the off-diagonal hydrodynamic coefficients as \cite{marinehydro}
\begin{equation}
    \hat{F}(\omega)_{ij} = (\omega^2 A(\omega)_{ij} - i \omega B(\omega)_{ij})E(\omega)_j
\end{equation}
when expressed in the frequency domain. We choose the device motion to have zero-phase in this case as there is no incident wave, and the experienced radiation force is solely due to the oscillating device's motion. 

The added mass and radiation damping coefficients can then be estimated from the measured force amplitudes and phase relationships as
\begin{equation}\label{addedmassEQ}
    A_{ij}(\omega) = \frac{\mathbb{R}e\{\hat{F}_{ij}\}}{\omega^2 E_j}
\end{equation}
and the radiation damping as
\begin{equation}
    B_{ij}(\omega) = \frac{Im\{\hat{F}_{ij}\}}{-i \omega E_j}
\end{equation}

The imaginary value of the radiation force is obtained using
\begin{equation}
    Im\{\hat{F}_{ij}\} = |F_{ij}| e^{i \theta}
\end{equation}
where $\theta$ is the phase shift between the device motion signal and the experienced radiation force signal. Additionally, the force required to drive the active device is taken as the self-imposed radiation force, obtaining the diagonal terms of the matrix. This is a key experiment for understanding and quantifying multi-body interactions.




\subsection{Controls Diagram}\label{controls_diag}
\begin{figure}
    \centering
    \includegraphics[width=0.75\linewidth]{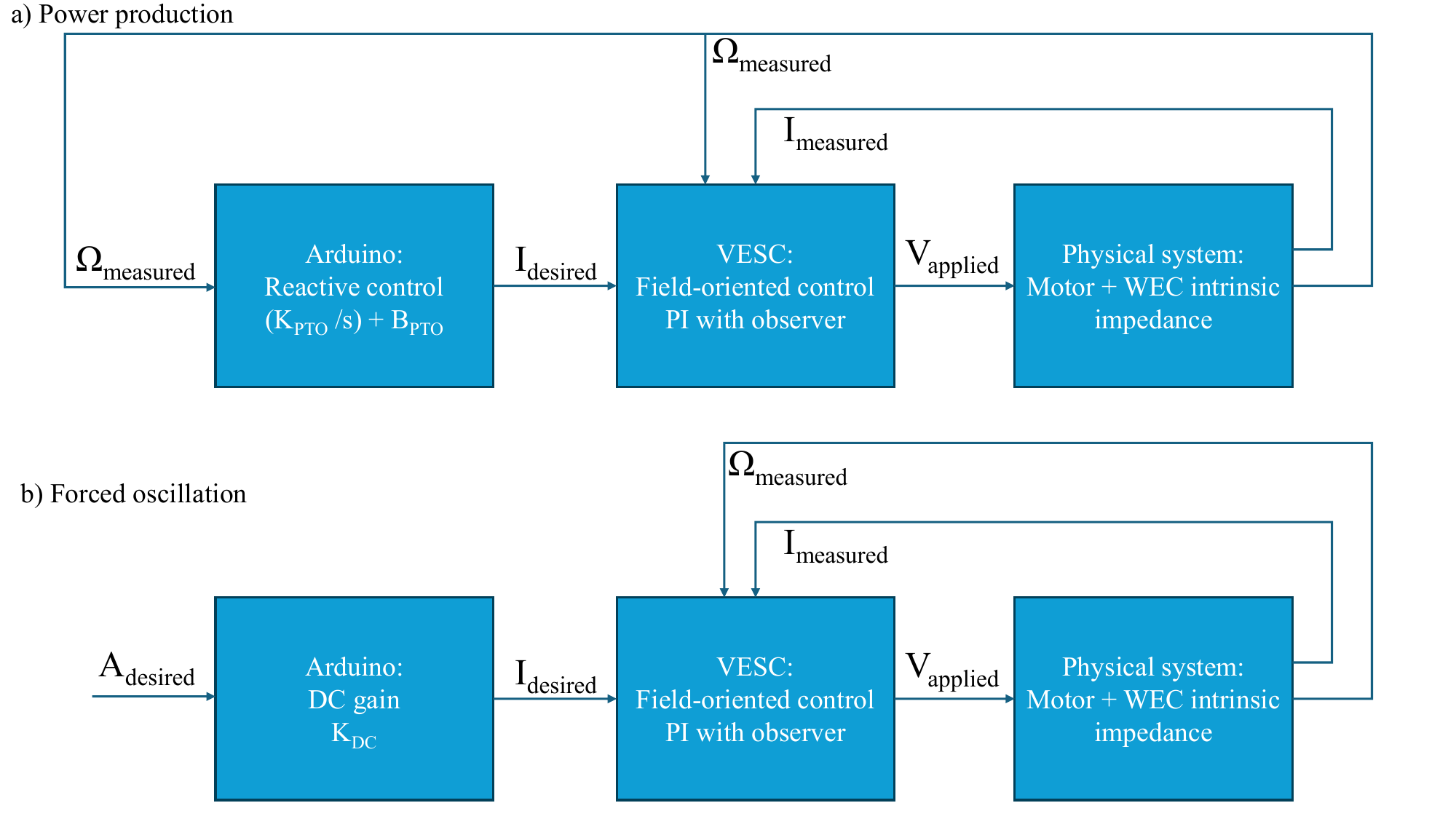}
    \caption{Control block diagram for on-board electronics system}
    \label{fig:blockdiagram}
\end{figure}

A block diagram of the controls system for device operation is shown in Fig. \ref{fig:blockdiagram}. $\Omega$ denotes the motor angular velocity [rpm], $I$ denotes the motor current [A], $V$ is the voltage [V], and $A$ is the amplitude of the WEC [m]. In-depth details on the controls system can be found in \citet{Vitalebuild}.

\subsection{Experimental test matrix}\label{exp_testmatrix}
The test matrix describing all experiments reported in this study is shown in Table \ref{tab:testmatrix}.

\begin{table*}[h!]
\caption[Table]{Test matrix for all experimental results presented in this work.}\label{tab:testmatrix}
\centering{%
\scalebox{0.9}{
\begin{tabular}{p{5.0cm}p{2.5cm}p{2.5cm}p{2.5cm}p{1.0cm}}
\toprule
Experiment & Wave Period [s] & Wave Amplitude [m] & Wave Heading [\textdegree]  & Test ID \\
\midrule
Body Motion (PTO removed) & 1.39	& 0.01& 0&1a \\
		& & 0.05 & &	1c \\
        & & 0.03 & 15&	1d \\
        & & 0.03 & 30&	1e \\
        & 1.33 & 0.02 & 0&	2a \\
        & & 0.03 & &	2b \\
        & & 0.05 & &	2c \\
        & 1.25 & 0.02 & 0&	3a \\
        & & 0.03 & &	3b \\
        & & 0.05 & &	3c \\
        & 1.20 & 0.01 & 0&	4a \\
        & & 0.03 & &	4b \\
        & & 0.05 & &	4c \\
        & & 0.03 &15 &	4d \\
        & & 0.03 &30 &	4e \\
        & 1.00 & 0.01 & 0&	5a \\
        & & 0.03 & &	5b \\
        & & 0.05 & &	5c \\
        & & 0.03 &15 &	5d \\
        & & 0.03 &30 &	5e \\
\hline
Fixed Wave Excitation & 1.39	& 0.01& 0&6a \\
    (PTO disengaged and inactive)    & & 0.03 & &	6b \\
		& & 0.05 & &	6c \\
        & 1.33 & 0.02 & 0&	7a \\
        & & 0.03 & &	7b \\
        & & 0.05 & &	7c \\
        & 1.25 & 0.02 & 0&	8a \\
        & & 0.03 & &	8b \\
        & & 0.05 & &	8c \\
        & 1.20 & 0.01 & 0&	9a \\
        & & 0.03 & &	9b \\
        & & 0.05 & &	9c \\
        & 1.00 & 0.01 & 0&	10a \\
        & & 0.03 & &	10b \\
        & & 0.05 & &	10c \\
\hline
Forced Oscillation & 1.33	& 0.02& 0&F1a \\
 (PTO used to prescribe device      & & 0.05 & &	F1b \\
	 motion only)	& & 0.05 & &	F1c \\
        & 1.25 & 0.02 & 0&	F1d \\
        & & 0.03 & &	F1e \\
        & & 0.05 & &	F1f \\
        & 1.00 & 0.02 & 0&	F1g \\
        & & 0.03 & &	F1h \\
        & & 0.05 & &	F1i \\
\hline
Body Motion \& Power Capture & 1.33	& 0.02& 0&PTO1a \\
	(PTO engaged, $B_{PTO}$	& & 0.03 & &	PTO1b \\
    empirically derived)    & & 0.05 & &	PTO1c \\
        & 1.25 & 0.02 & 0&	PTO2a \\
        & & 0.03 & &	PTO2b \\
        & & 0.05 & &	PTO2c \\
        & 1.00 & 0.02 & 0&	PTO3a \\
        & & 0.03 & &	PTO3b \\
        & & 0.05 & &	PTO3c \\

\bottomrule
\end{tabular}
}}
\end{table*}

\subsection{Sliding friction model}\label{slidingfric}
For the PAWECs used in this study, sliding friction in the linear bearing system was found to be more significant than fluid viscous drag. The PAWEC floats were constrained to heave motion using three linear bearings mounted on vertical shafts. The additional damping introduced by this sliding friction was modeled using the formulation proposed by~\citet{vitorino2017} for harmonic oscillators. 

In this method, one defines the additional damping in the equation of motion introduced by sliding friction ($B_{slide}$) as
\begin{equation}
    B_{slide} = \frac{4F_f}{\pi \omega R},
\end{equation}
where $F_f$ [N] is the friction force and $R=\sqrt{\gamma^2 + \alpha^2}$, where
\begin{equation}
    \gamma = \sum_{n=1}^{N} \frac{4F_f}{\pi} \frac{(M_{ij} + A_{ij})n^2 \omega^2 - K_{ij}}{B_{ij}^2 n^2 \omega^2 + (K_{ij} - (M_{ij} + A_{ij})n^2 \omega^2)^2},
\end{equation}
where $n$ is the number of the Fourier series term (simplified to only the first term for our oscillation amplitude range). 

The second term, $\alpha$, is defined as
\begin{equation}
\alpha = \frac{-4F_f \omega B_{ij} + \sqrt{\pi^2 K_{ij}^2 \eta_0^2 Z^2 - (4 F_f (K_{ij} - \omega^2(M_{ij} + A_{ij})) - \pi \gamma Y^2)^2}}{\pi Y^2},
\end{equation}
where 
\begin{equation}
    Y = \sqrt{(K_{ij} - \omega^2(M_{ij} + A_{ij}))^2 + \omega^2B_{ij}^2 }.
\end{equation}

To find the phase of the friction force ($\varphi$), they define
\begin{equation}
    \varphi = \arctan \left( \frac{K_{ij} - \omega^2(M_{ij} + A_{ij})}{\omega B_{ij}} \right).
\end{equation}

\subsection{Data acquisition}\label{daq_app}
Device motion was measured using a Qualisys motion capture system capable of tracking motion in all six degrees of freedom. Highly reflective, massless spheres were attached to the oscillating elements of the WECs and tracked by four cameras distributed spatially around the devices. The Qualisys system records the motion of the markers and reconstructs the six degree-of-freedom body motion through post-processing of the spatial marker trajectories. Although the system measures all six degrees of freedom, the devices in this study were mechanically constrained to oscillate primarily in either heave or pitch. The measurement accuracy was approximately 1~mm, and the motion capture data were synchronized with the wave gauges and wavemaker signals at a sampling rate of 100~Hz. These measurements were used to determine response amplitude operators ($RAOs$), oscillation amplitudes during forced oscillation tests, and device natural periods from free-decay experiments.

Free-surface elevation was measured using custom wave gauges installed throughout the basin. Two types of gauges were used: resistive and ultrasonic. All gauges were calibrated whenever the basin water level was adjusted. During calibration, the basin was slowly filled or drained while the data acquisition system recorded the analog voltage signals from each gauge at 100~Hz for one-minute intervals. These sampling periods were repeated every five minutes throughout the filling or draining process. The mean voltage of each channel was computed for every sampling period and compared with the corresponding water depth measurements obtained from a traceably-calibrated pressure sensor. A linear least-squares relationship between voltage and water depth was then determined for each wave gauge.

Seventeen resistive gauges and three ultrasonic gauges were deployed to measure wave elevation during the experiments. Their spatial locations relative to the WEC array are shown in Fig.~\ref{fig:wglocs}. The wave gauge measurements were used to characterize the independent radiated wave field, the combined incident and diffracted wave field, and the total wave field during the different test conditions.

Wave excitation and radiation forces were measured using Loadstar RAS1 S-beam load cells. These sensors have a maximum load capacity of 222~N (50~lbf) with an accuracy of $\pm$0.02\% of full scale (0.04~N). The load cells are capable of measuring both tensile and compressive forces and can operate while fully submerged for up to 30~minutes, which was important during fixed wave excitation tests where wave splashing occurred. Multiple load cells were integrated simultaneously to measure the hydrodynamic forces acting on the devices.

Additional measurements were obtained from the Vesc 6~75 motor controller used to drive the PTO system during forced oscillation experiments. The controller recorded motor current ($I$ [A]), motor angular velocity ($\Omega$ [rpm]), and input voltage ($V$ [V]). Motor current was converted to torque using the manufacturer-provided torque constant and used to estimate the self-imposed radiation forces corresponding to the diagonal terms of the radiation matrix. The motor angular velocity measurements also provided a redundant estimate of device position. However, the precision and accuracy of the Vesc 6~75 measurements are not specified by the manufacturer, and the electrical specifications of the controller were oversized for the small-scale prototypes used in this study.

\subsection{Uncertainty propagation results}\label{uncertainty}

When propagating these measurement uncertainties into the diagonal terms of the added mass matrix, uncertainty in the oscillation frequency (from the Qualisys measurement system) was the largest contributor to the total uncertainty, accounting for approximately 53\% of the total. This result is expected because the oscillation frequency appears squared in the added mass calculation, amplifying the effect of its measurement uncertainty. In contrast, uncertainty in the Vesc measurements contributes less significantly due to their lower measurement error. 

For the off-diagonal terms of both the added mass and radiation damping matrices, however, the dominant source of uncertainty arises from the load cell measurements. Because the load cell uncertainty is roughly twice that of the Vesc measurements, it becomes the primary contributor to the propagated uncertainty in these interaction coefficients. Consequently, improving the precision of the load cell measurements would be the most efficient way to reduce uncertainty in future experimental investigations of off-diagonal added mass and radiation damping terms. However, it should be noted that though the load cells had the largest uncertainty, its propagated effect into the final uncertainty is still relatively minimal, with worst-case uncertainties around 9\% and most uncertainty under 2\%.

\section{Supplementary results and discussion}
\subsection{Forced oscillation supplementary information}\label{forcedoscsupp}
For OSWEC2, PAWEC3, and PAWEC4, the standard deviation of the oscillation period  was less than 1\%, while OSWEC1 exhibited a slightly larger variation but still remained below 5\%. Therefore, no conclusions can be drawn about the radiation force matrix with respect to frequency. Although the oscillation frequencies were stable for these devices individually, their mean values differed between devices. PAWEC3 and PAWEC4 oscillated at average frequencies of 4.731~rad/s (1.328~s) and 4.714~rad/s (1.333~s), respectively, while OSWEC1 and OSWEC2 averaged oscillation frequencies of 8.366~rad/s (0.751~s) and 4.947~rad/s (1.270~s). Because these devices did not oscillate at a common frequency, the complete radiation force matrix could not be determined for a single frequency case. A summary of the forced oscillation results is provided in Table~\ref{tab:forcedoscresults}.

\bgroup
\def\arraystretch{1.5}
\begin{table*}[t]
\caption[Table]{Average oscillation period and amplitude for each device during forced oscillation testing. The measured motor torque for each trial is also reported. All values are accompanied by their standard deviations. Bolded values indicate large standard deviations, identifying key metrics in the radiation force matrix analysis. Averages are calculated over at least seven separate trials.}\label{tab:forcedoscresults}
\centering{%
\begin{tabular}{p{3.5cm}p{3.0cm}p{3.0cm}p{4.0cm}}
\toprule
Device & Average Period [s] & Average Amplitude & Average Motor Torque [N-m]\\
\midrule
OSWEC 1 & 0.751 $\pm$ 4.39\% & 0.290~rad $\pm$ \textbf{19.6}\%&  0.211 $\pm$ \textbf{47.0}\%\\
\hline
OSWEC 2 & 1.270 $\pm$ 0.97\% & 0.427~rad $\pm$ \textbf{5.43}\% & 0.136 $\pm$ \textbf{6.13}\% \\
\hline
PAWEC 3 & 1.328 $\pm$ 0.30\% & 1.91~cm $\pm$ 1.08\% & 0.635 $\pm$ \textbf{9.82}\%\\
\hline
PAWEC 4 & 1.333 $\pm$ 0.62\% & 3.02~cm $\pm$ \textbf{25.2}\% & 1.364 $\pm$ \textbf{31.6}\% \\
\bottomrule
\end{tabular}
}
\end{table*}
\egroup

\subsection{Wave Fields}\label{supp_wave}
\begin{figure}
    \begin{subfigure}[b]{0.30\columnwidth}
        \centering{\includegraphics[width=1.0\linewidth]{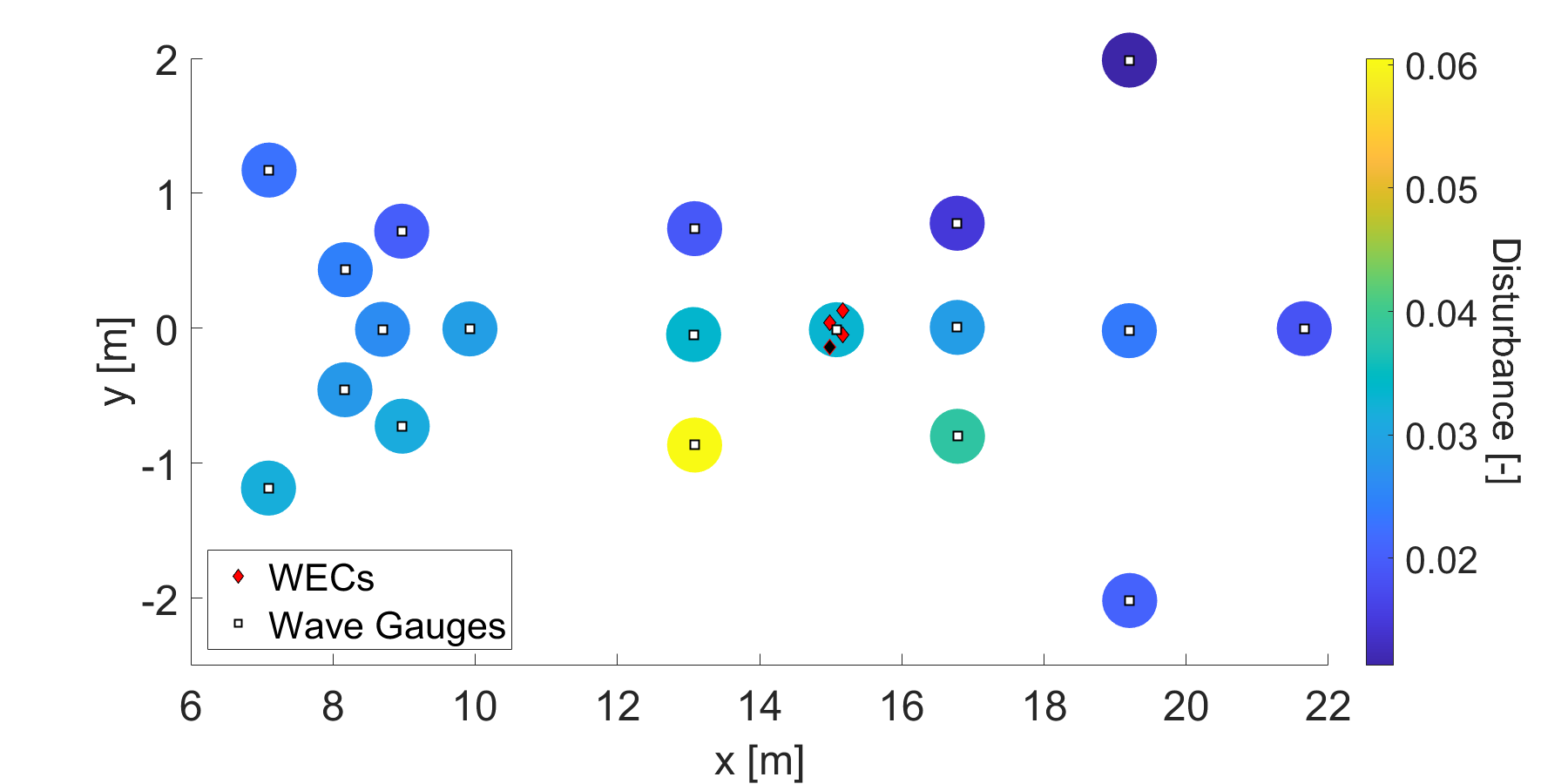}}
    \caption{Radiated Field (OSWEC1), $T$=0.805~s and $|\theta|$=0.386~rad\label{radoswec1}}
    \end{subfigure}
    \hfill
    \begin{subfigure}[b]{0.30\columnwidth}
        \centering{\includegraphics[width=1.0\linewidth]{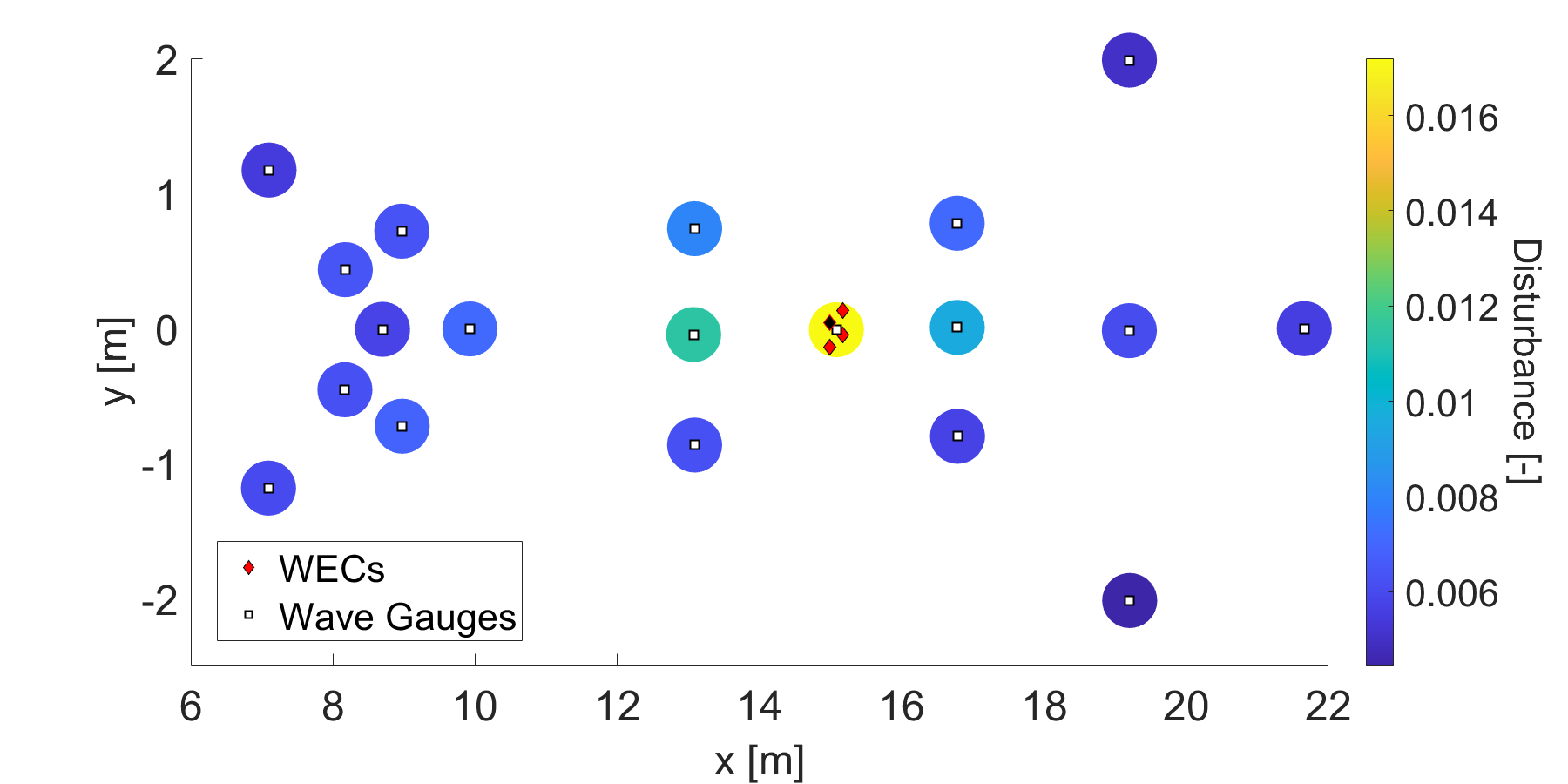}}
    \caption{Radiated Field (OSWEC2), $T$=1.29~s and $|\theta|$=0.441~rad\label{radoswec2}}
    \end{subfigure}
    \hfill
    \begin{subfigure}[b]{0.30\columnwidth}
        \centering{\includegraphics[width=1.0\linewidth]{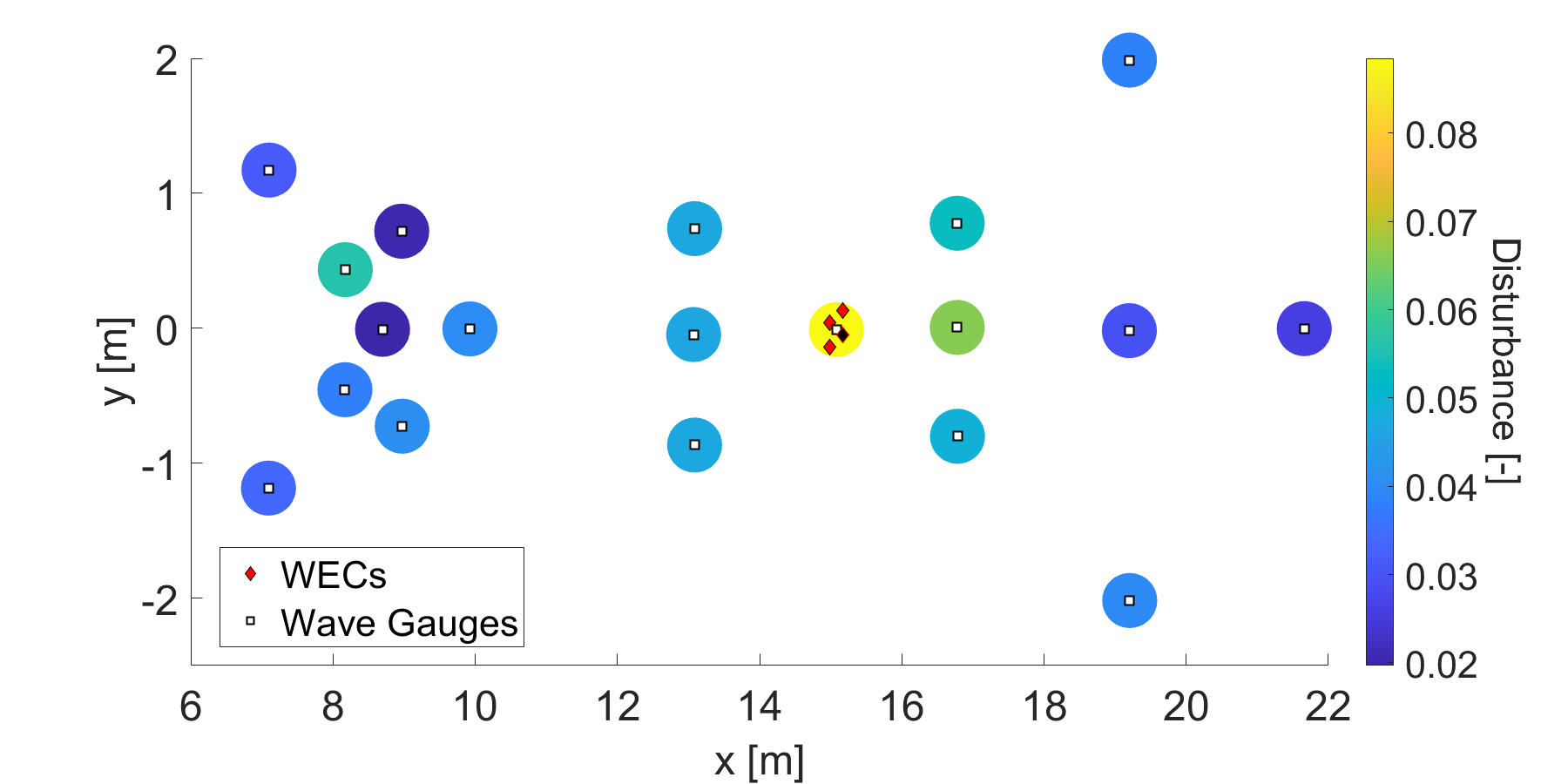}}
    \caption{Radiated Field (PAWEC3), $T$=1.33~s and $|E|$=1.93~cm\label{radPAWEC3}}
    \end{subfigure}
    \hfill
    \begin{subfigure}[b]{0.30\columnwidth}
        \centering{\includegraphics[width=1.0\linewidth]{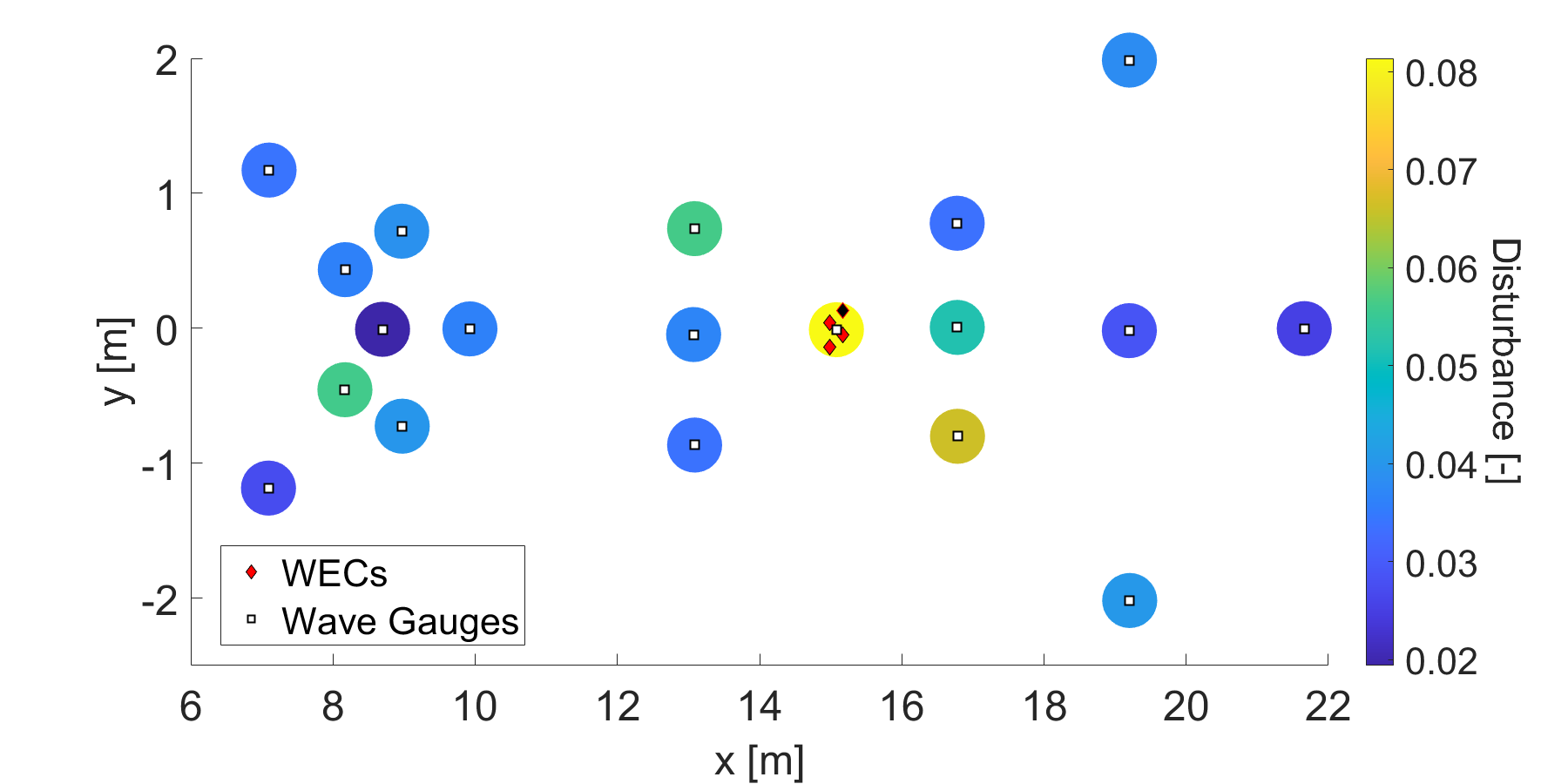}}
    \caption{Radiated Field (PAWEC4), $T$=1.35~s and $|E|$=3.54~cm\label{radPAWEC4}}
    \end{subfigure}
    \hfill
    \begin{subfigure}[b]{0.30\columnwidth}
        \centering{\includegraphics[width=1.0\linewidth]{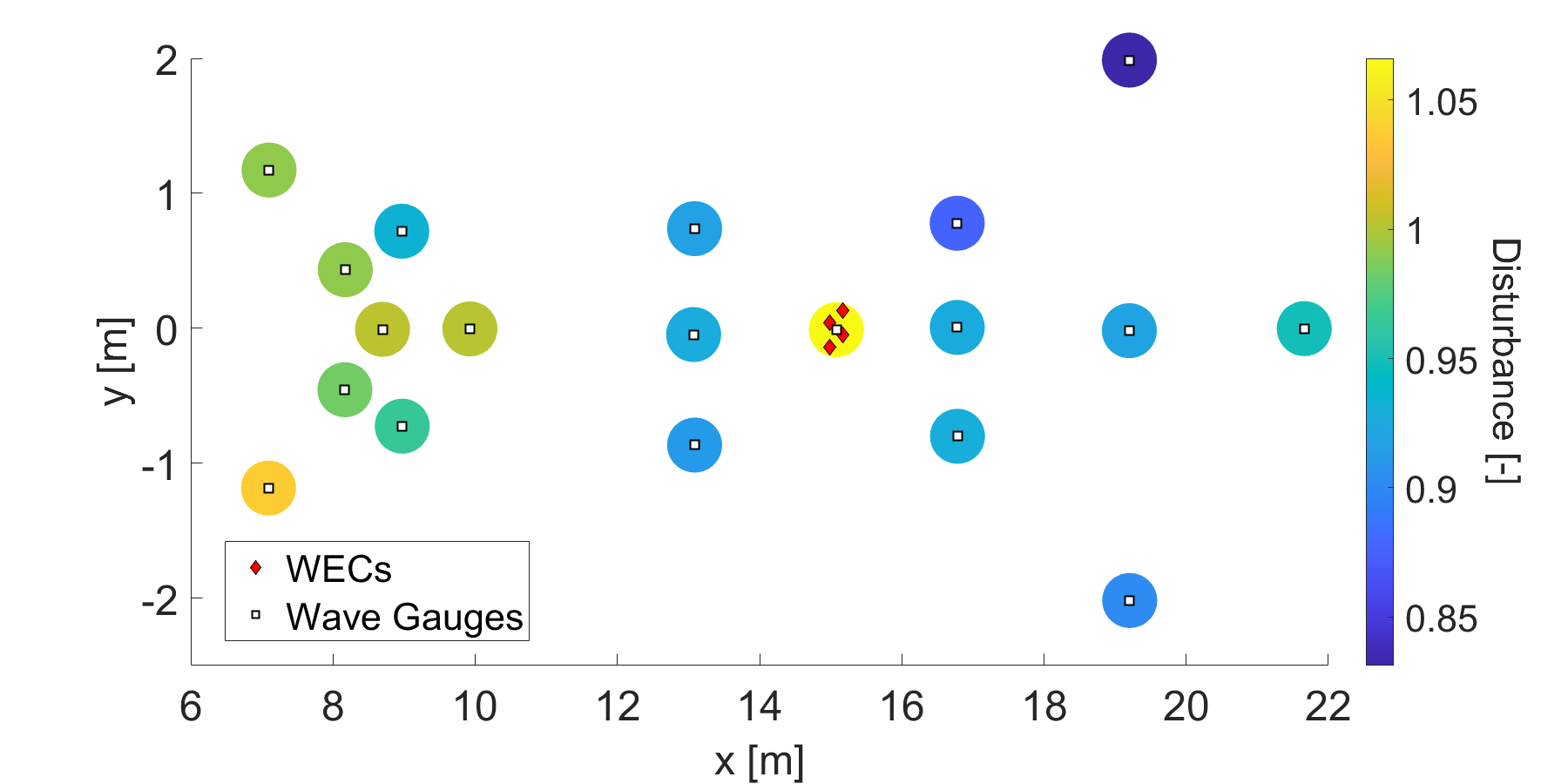}}
    \caption{Diffracted + Incident Field, $T$=1.33~s and $|A|$=3.40~cm \label{fig:diff_wavefield}}
    \end{subfigure}
    \caption{Wave field disturbance during (a)-(d) forced oscillation tests and (e) fixed wave excitation tests.}
    \label{fig:appendixwavefield}
\end{figure}

The individual, measured, radiated wave fields are shown in Figs. \ref{radoswec1} to \ref{radPAWEC4}. For the OSWECs, the oscillation amplitude in radians is divided by the wave number ($k$) to obtain the equivalent linear disturbance, consistent with the definition in Eq. \ref{OSRAO_eq}. Wave elevation measurements are reported only at the wave gauge locations and were not spatially interpolated across the basin. The combined measured diffracted and incident wave field is shown in Fig. \ref{fig:diff_wavefield}.

\end{document}